\documentclass[apj,twocolumn,numberedappendix]{openjournal}
\usepackage{amsmath}
\usepackage{booktabs}
\usepackage{array}
\usepackage{multirow}
\usepackage{color}
\usepackage{soul}
\usepackage[dvipsnames]{xcolor}
\usepackage[breaklinks,colorlinks,citecolor=blue,urlcolor=blue]{hyperref}
\usepackage{orcidlink}
\usepackage[shrink=26]{microtype}

\newcommand{\msun}{\,M_\odot}
\newcommand{\Porb}{P_{\rm orb}}

\newcommand{\oA}{BH\,41}
\newcommand{\oB}{BH\,42}
\newcommand{\oC}{BH\,43}
\newcommand{\oD}{BH\,44}
\newcommand{\oE}{BH\,45}
\newcommand{\oF}{BH\,46}
\newcommand{\oG}{BH\,47}
\newcommand{\oH}{BH\,48}
\newcommand{\oI}{BH\,49}
\newcommand{\oJ}{BH\,50}
\newcommand{\oK}{BH\,51}
\newcommand{\oL}{BH\,52}
\renewcommand{\arraystretch}{1.2}
\makeatletter
\@ifundefined{lastpage@putlabel}{}{%
  \let\LPputlastpage\lastpage@putlabel
  \def\lastpage@putlabel{\LPputlastpage\global\let\lastpage@putlabel\relax}}
\makeatother
\renewcommand{\ApjSectionpenalty}{10000}
\usepackage{etoolbox}
\makeatletter
\patchcmd{\do@startpage}{\@output@combined@page}{\@output@combined@page\global\let\@deferlist@postshipout\@empty}{}{}
\makeatother
\makeatletter
\newenvironment{summarytable}{\par\noindent\begin{minipage}{\linewidth}\def\@captype{table}}{\end{minipage}\par\medskip}
\makeatother
\renewcommand{\today}{December 24, 2026}
\begin{document}
\newcommand{\orbitA}{%
\begin{figure*}[!t]
\centering
\includegraphics[width=0.90\textwidth]{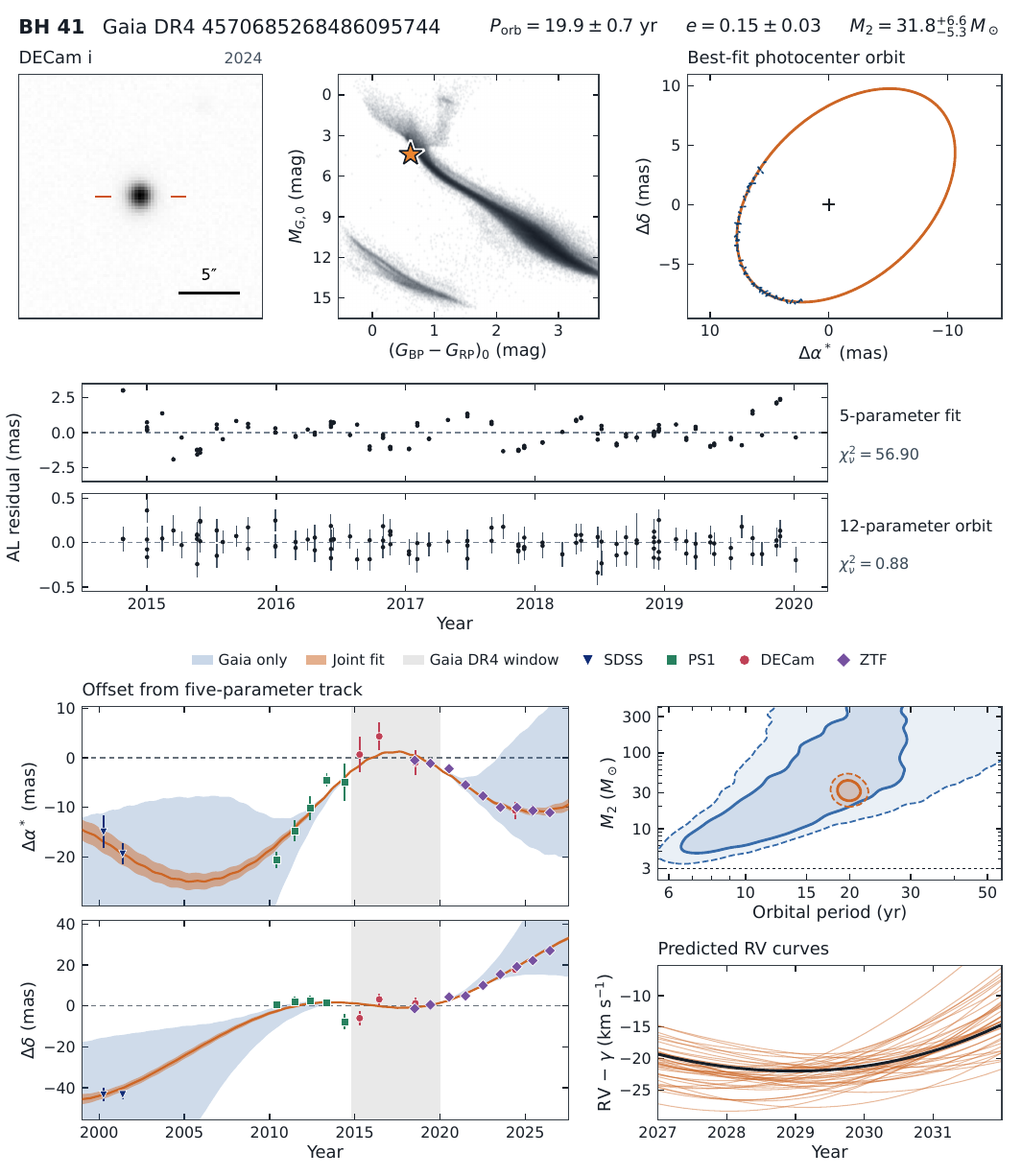}
\caption{Summary of our constraints on \oA. The header lists median and central 68\% constraints from the joint fit. The star symbol marks the dereddened position in the CMD, with the 100\,pc sample shown for comparison. Middle panels show residuals of the {\it Gaia} epoch astrometry relative to a five-parameter single-star model and a 12-parameter binary model. Lower left panels show archival positions after subtracting the five-parameter track and the survey and color corrections, averaged by survey over at most 0.6\,yr. Bars show measurement uncertainties, and bands enclose 68\% of the {\it Gaia}-only and joint-fit predictions. Solid and dashed contours enclose 68\% and 95\% of the probability in $\log\Porb$ and $\log M_2$. The lower right panel shows the star's predicted RV relative to the systemic velocity, $\gamma$, for the best-fit orbit (black) and 40 random posterior samples (orange). Astrometry does not constrain the overall sign of the RVs.}
\label{fig:4570}
\end{figure*}}
\newcommand{\orbitB}{%
\begin{figure*}[!t]
\centering
\includegraphics[width=0.90\textwidth]{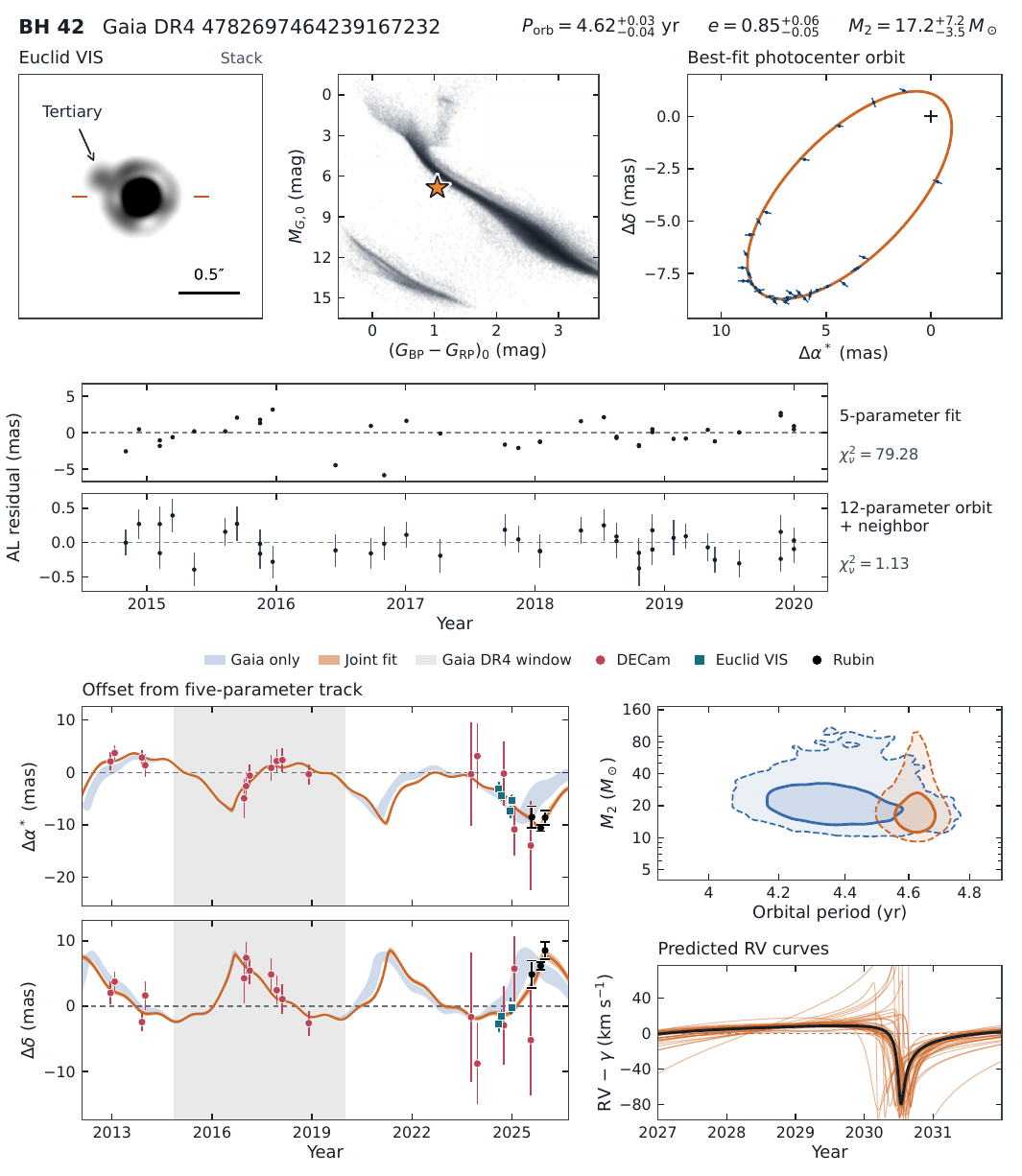}
\caption{\oB, a halo binary with a resolved tertiary (upper left) and an eccentric inner orbit. Astrometric perturbations due to this tertiary prevented the system from receiving a good fit in the \textsc{OpenOrbit} catalog; here, they are modeled self-consistently. Archival astrometry from DECam, {\it Euclid}, and Rubin follows the {\it Gaia}-predicted motion and significantly tightens our constraints. }
\label{fig:4782}
\end{figure*}}
\newcommand{\orbitC}{%
\begin{figure*}[!t]
\centering
\includegraphics[width=0.90\textwidth]{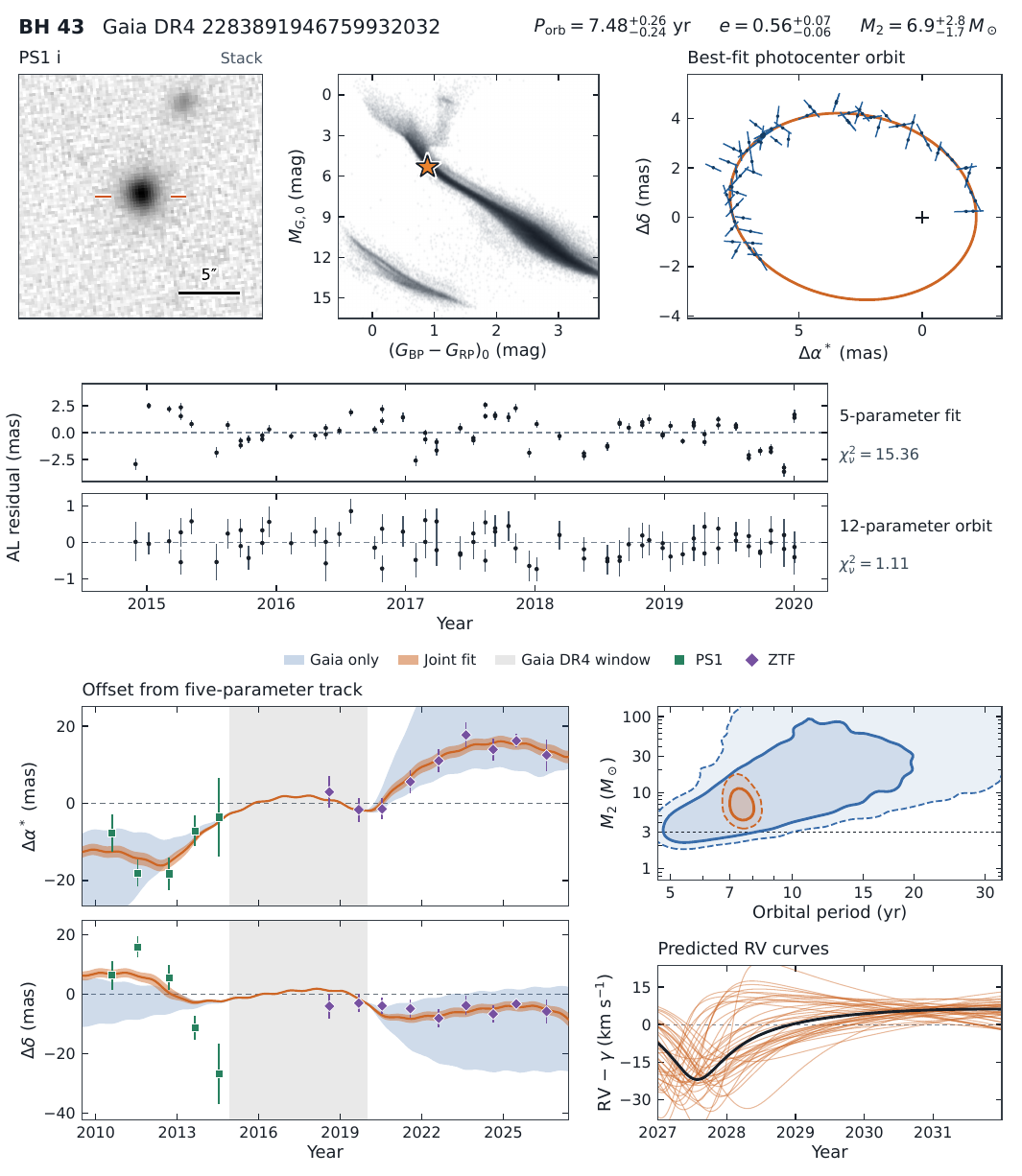}
\caption{\oC, a reddened G dwarf in the thin disk. Astrometry from PS1 and ZTF constrains the orbital period to $\approx 7.5$\,yr and the companion mass to $\approx 7\,M_\odot$.}
\label{fig:2283}
\end{figure*}}
\newcommand{\orbitD}{%
\begin{figure*}[!t]
\centering
\includegraphics[width=0.90\textwidth]{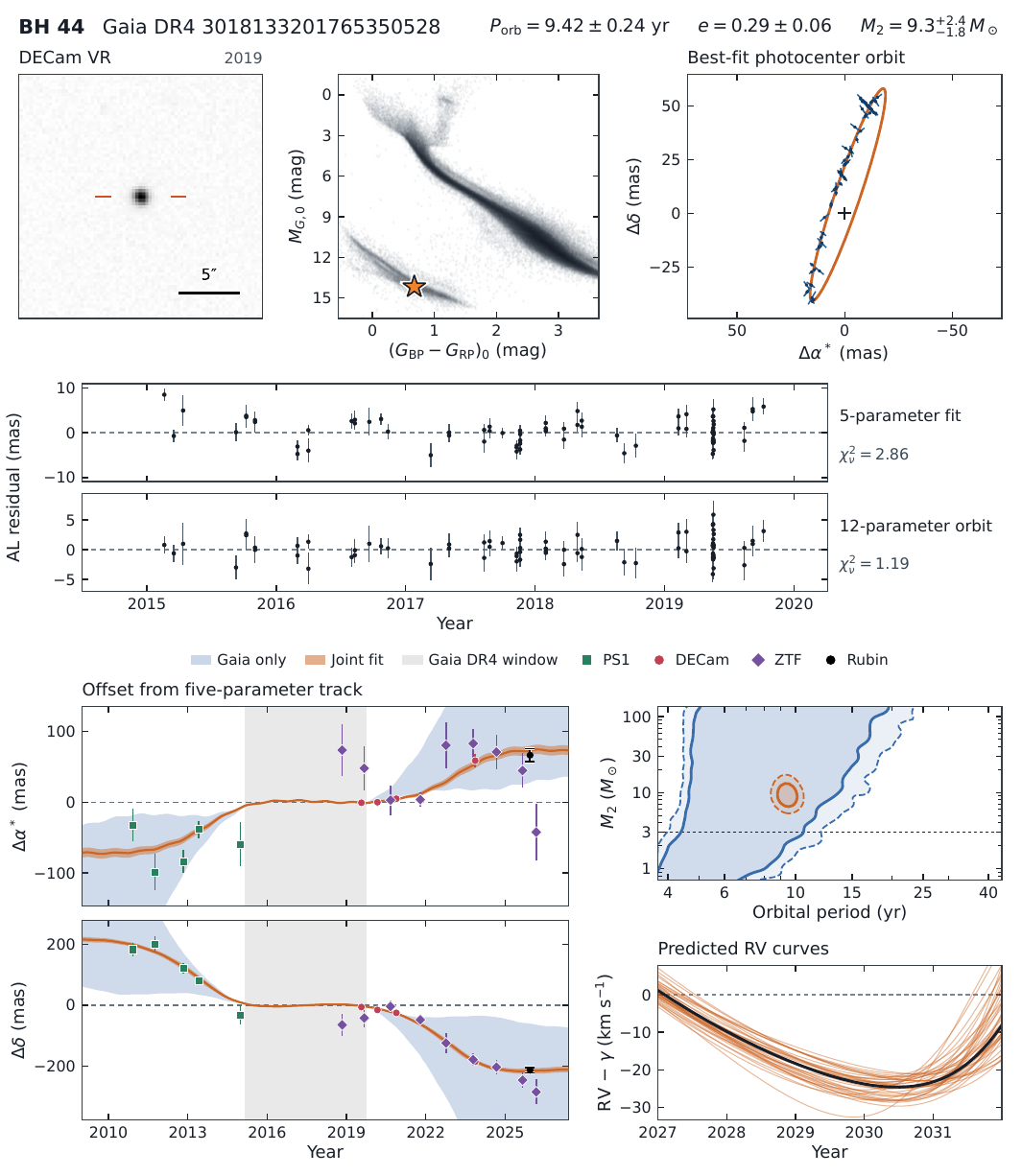}
\caption{\oD, a cool WD+BH binary at $d\approx 167$\,pc. The orbit is poorly constrained with DR4 data alone, but the addition of ground-based astrometry from several surveys yields a well-constrained orbital period of $\approx 9.4$\,yr and companion mass of $\approx 9\msun$.}
\label{fig:3018}
\end{figure*}}
\newcommand{\orbitE}{%
\begin{figure*}[!t]
\centering
\includegraphics[width=0.90\textwidth]{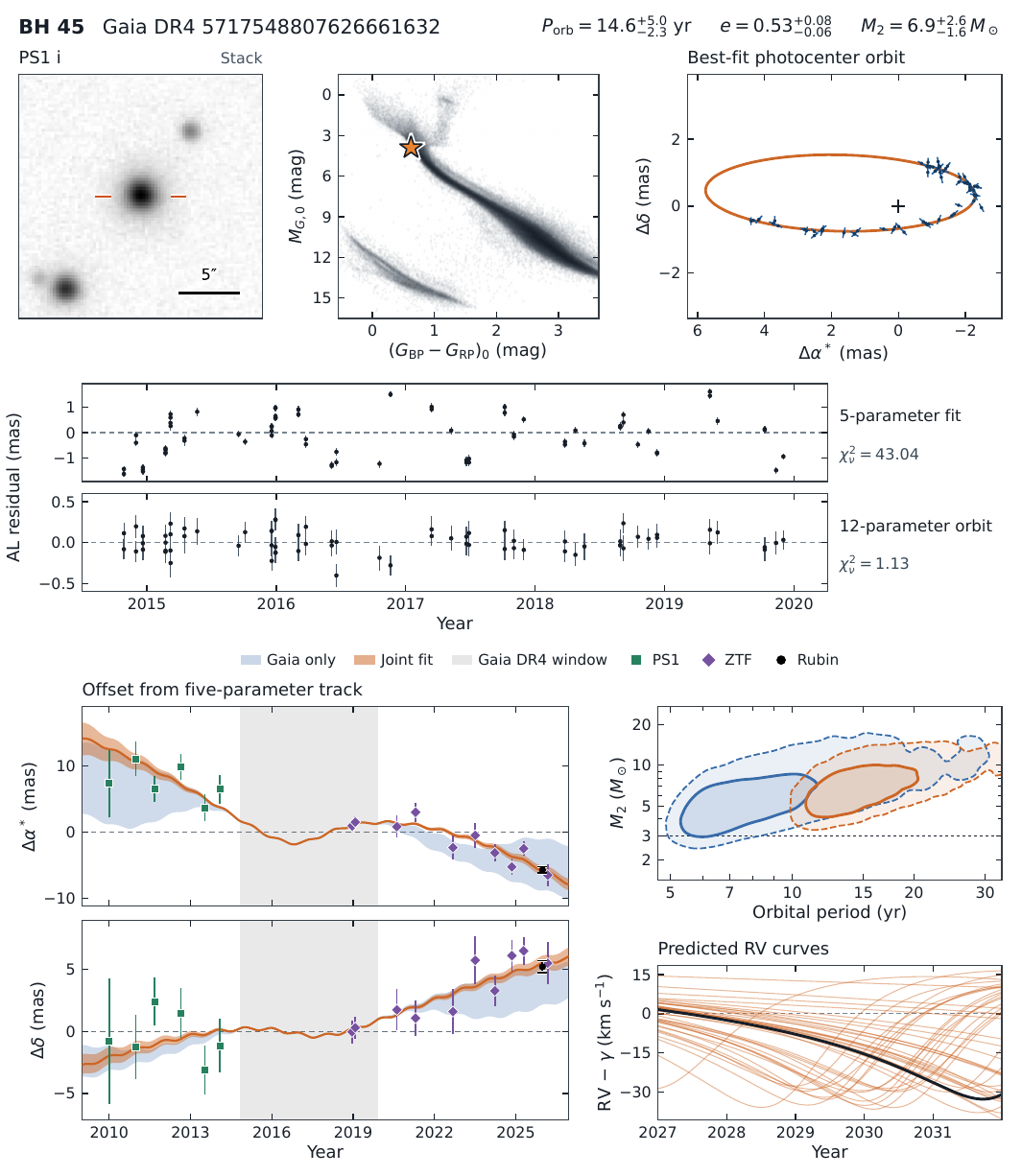}
\caption{\oE, a main-sequence F star in the Galactic disk. Fitting the {\it Gaia} data alone leads to a period of order 7\,yr, but inclusion of archival data from ZTF, PS1, and Rubin draws the fit to longer periods. The best-fit companion mass, $M_2 \approx (5$--$9)\msun$, is only weakly dependent on orbital period.}
\label{fig:5717}
\end{figure*}}
\newcommand{\orbitF}{%
\begin{figure*}[!t]
\centering
\includegraphics[width=0.90\textwidth]{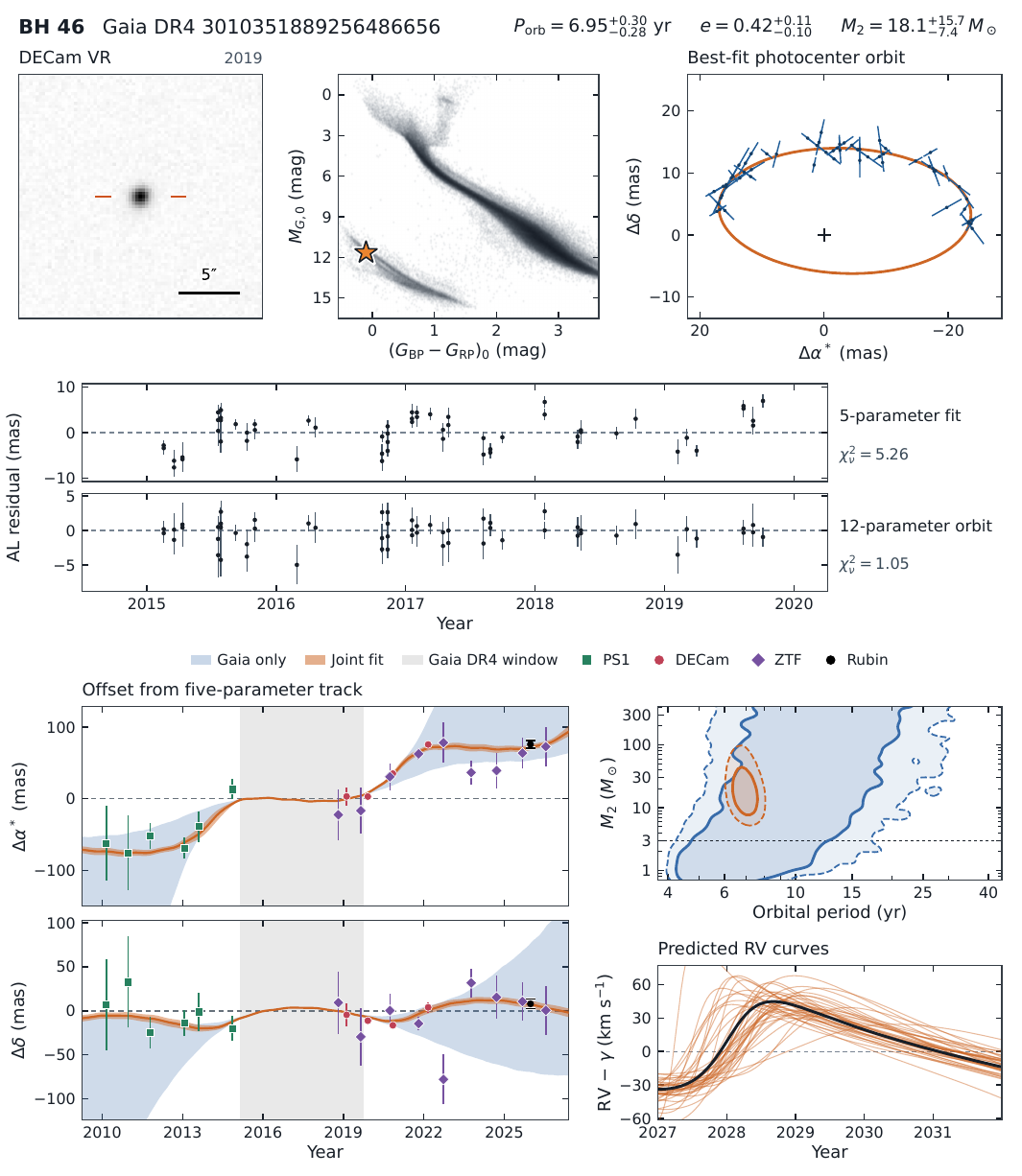}
\caption{\oF, a blue WD+BH binary at $d\approx 420$\,pc. The {\it Gaia} data alone barely constrain the orbit. Adding archival astrometry constrains the orbital period to $\approx 7$\,yr. The companion mass is less certain, but it most likely exceeds $10\msun$.}
\label{fig:3010}
\end{figure*}}
\newcommand{\orbitG}{%
\begin{figure*}[!t]
\centering
\includegraphics[width=0.90\textwidth]{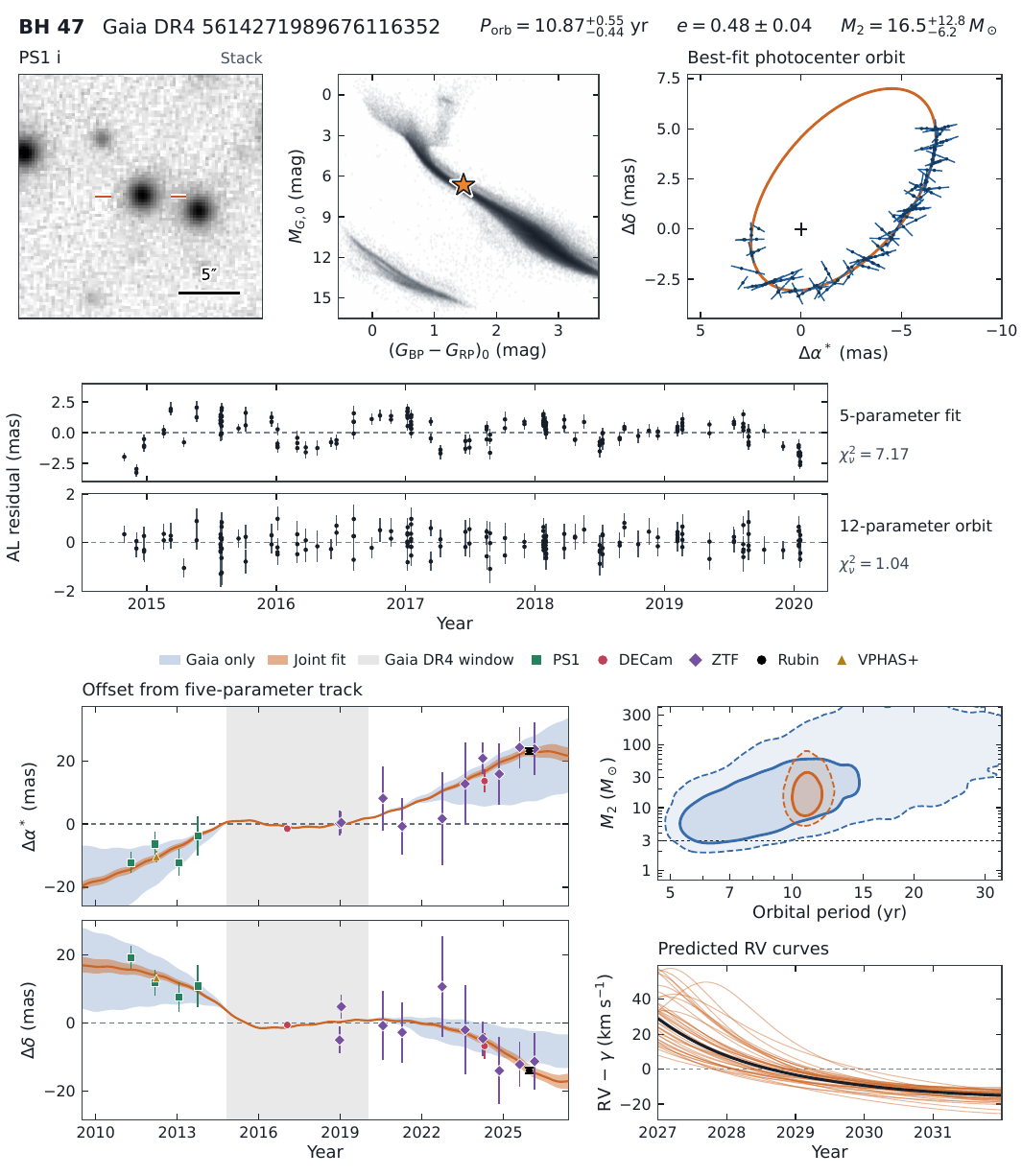}
\caption{\oG, a K dwarf in the Galactic plane. Archival astrometry from before (PS1 and VPHAS+) and after (DECam, ZTF, and Rubin) the DR4 observing window traces the star's motion from one side of its single-star track to the other, constraining the orbital period to $\approx 11$\,yr. The precision of the companion mass, $M_2\approx(10$--$30)\msun$, is limited by parallax uncertainties.}
\label{fig:5614}
\end{figure*}}
\newcommand{\orbitH}{%
\begin{figure*}[!t]
\centering
\includegraphics[width=0.90\textwidth]{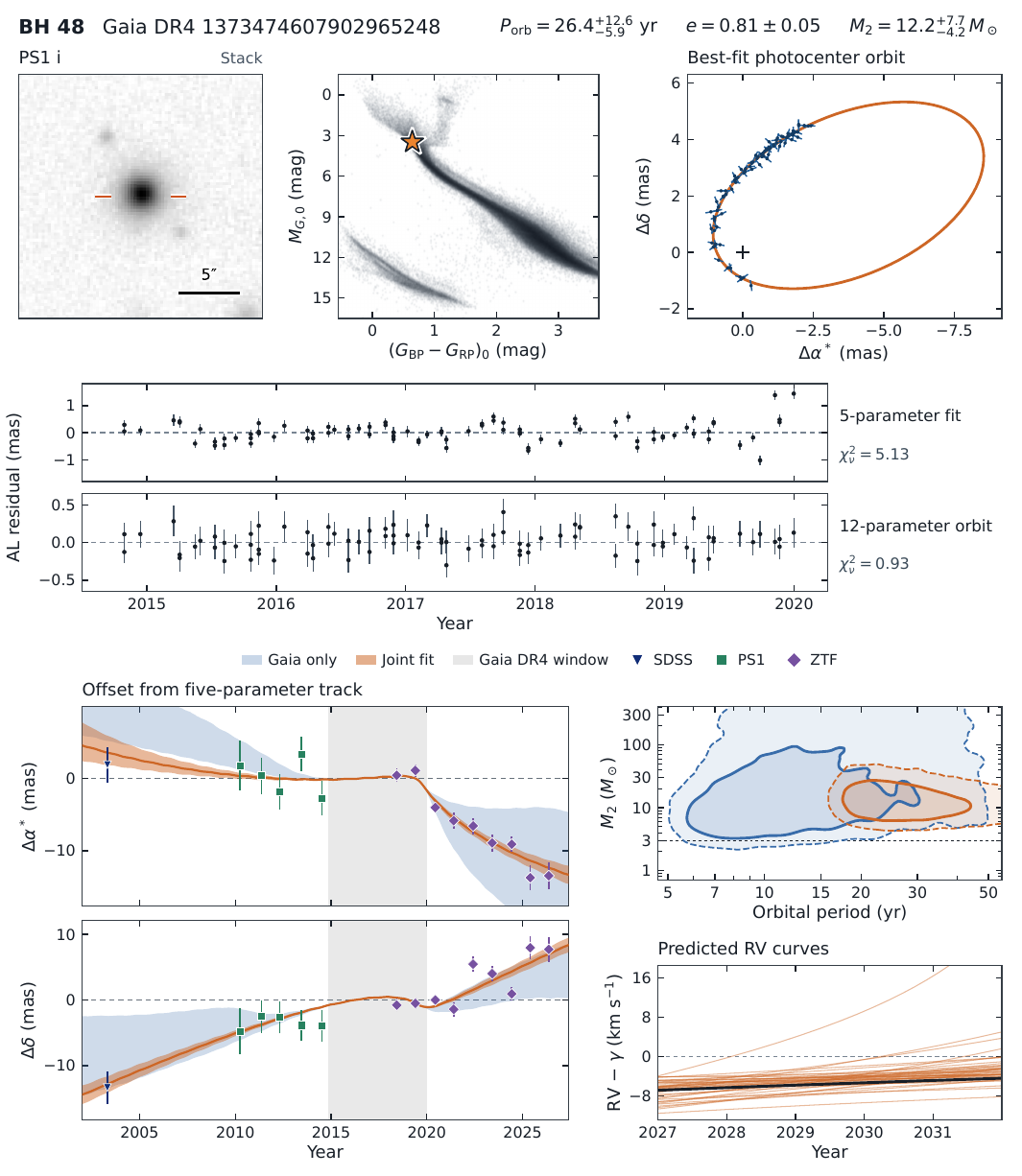}
\caption{\oH, a metal-poor turnoff star 3\,kpc above the Galactic plane. {\it Gaia} observed a fraction of the system's eccentric orbit that included a periastron passage in 2019. Archival astrometry from SDSS, PS1, and ZTF draws the fit to longer periods and rules out the highest companion masses allowed by the {\it Gaia} data alone.}
\label{fig:1373}
\end{figure*}}
\newcommand{\orbitI}{%
\begin{figure*}[!t]
\centering
\includegraphics[width=0.90\textwidth]{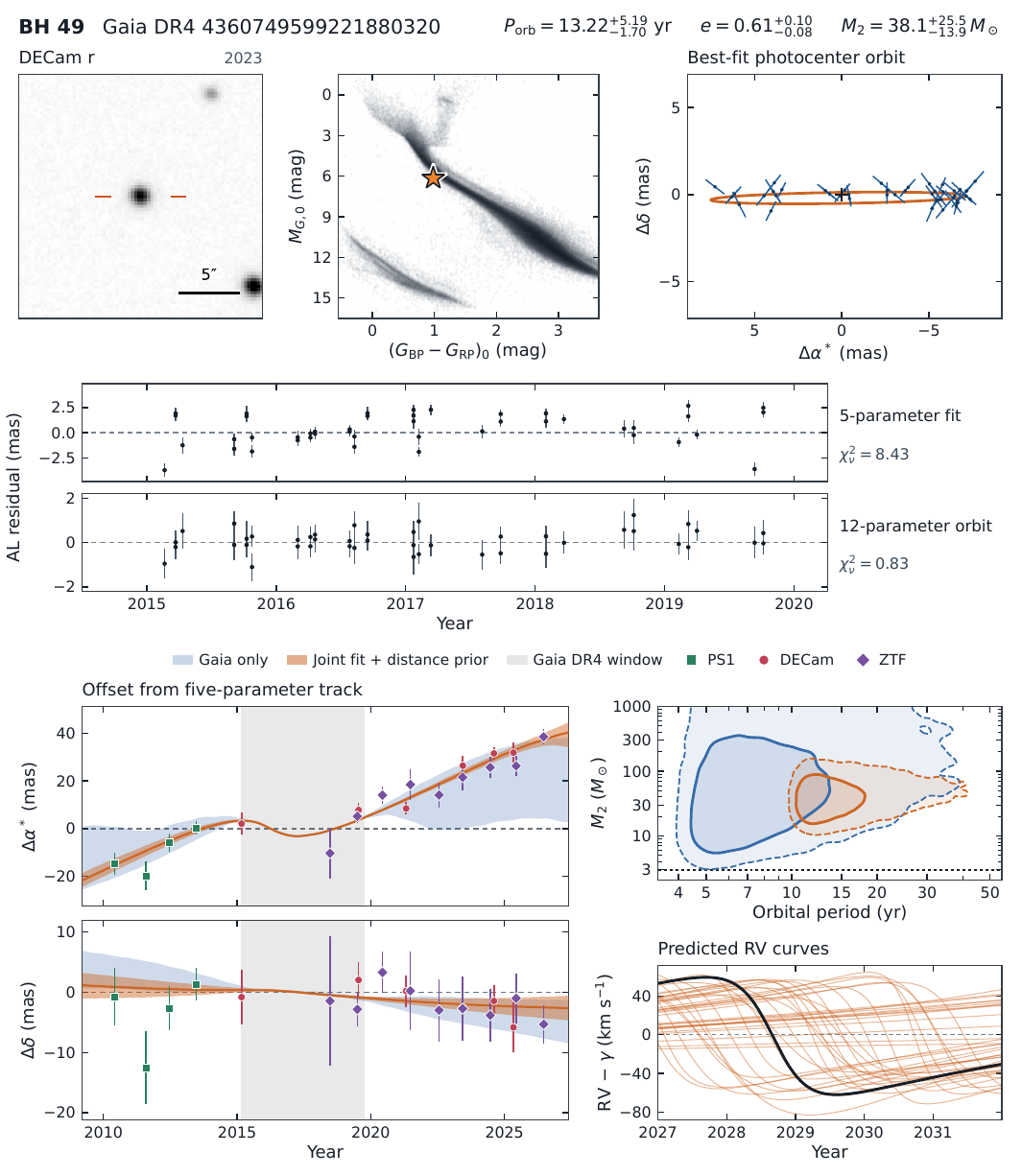}
\caption{\oI, a halo K dwarf with a nearly edge-on orbit. The joint fit favors a longer period than the {\it Gaia} data alone and yields a best-fit $M_2\approx 38\msun$. Blue contours show constraints from {\it Gaia} astrometry alone. Orange contours show constraints from {\it Gaia}, archival astrometry, and a photometric distance prior (Section~\ref{sec:photdist}).}
\label{fig:4360}
\end{figure*}}
\newcommand{\orbitJ}{%
\begin{figure*}[!t]
\centering
\includegraphics[width=0.90\textwidth]{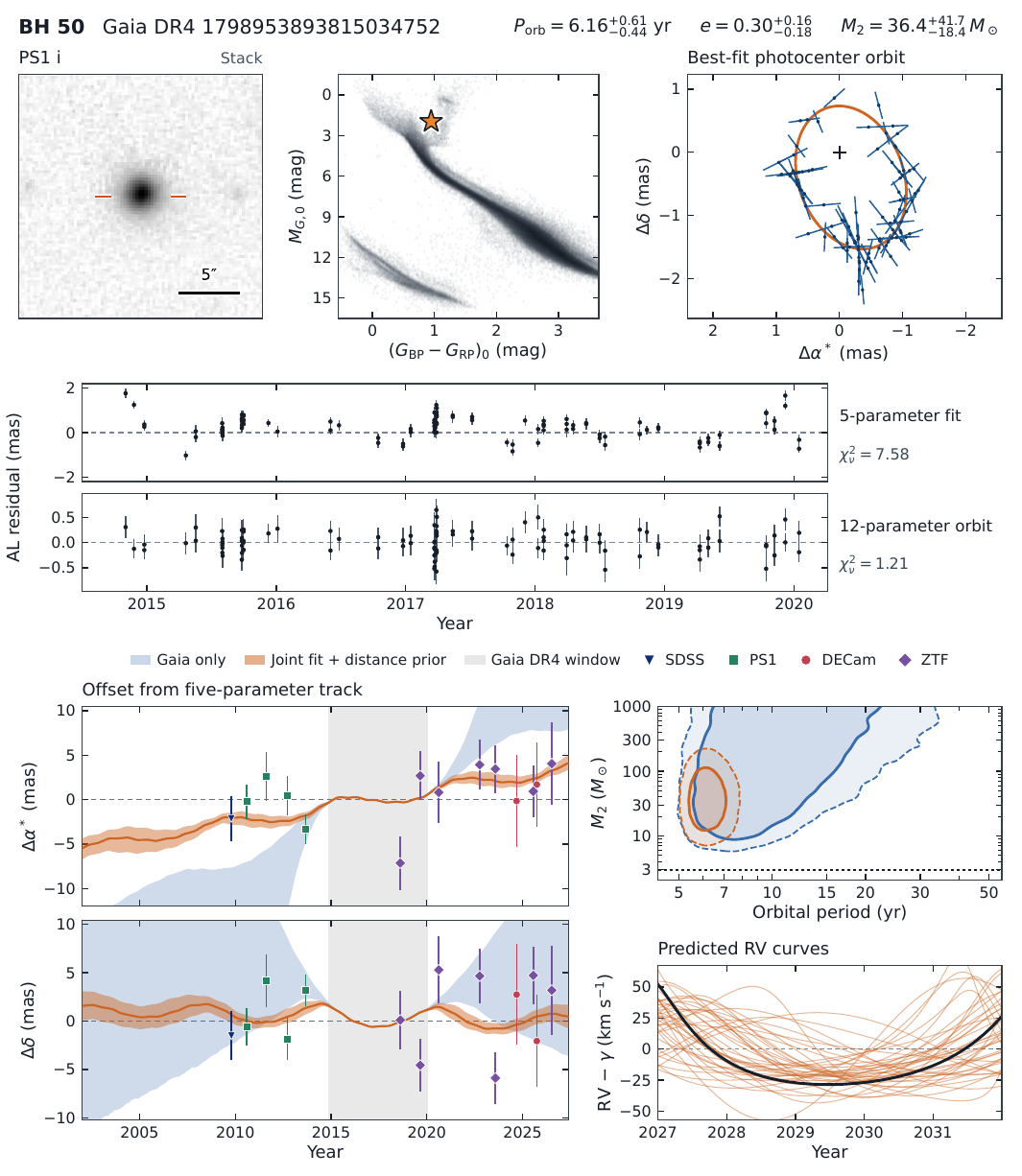}
\caption{\oJ, a metal-poor giant at $d\approx 9$\,kpc. Many of the orbits allowed by the {\it Gaia} data predict large displacements before and after the DR4 observing window. The archival positions instead remain close to the single-star track, ruling out the longest periods and highest companion masses and yielding a period of $\approx 6$\,yr. }
\label{fig:1798}
\end{figure*}}
\newcommand{\orbitK}{%
\begin{figure*}[!t]
\centering
\includegraphics[width=0.90\textwidth]{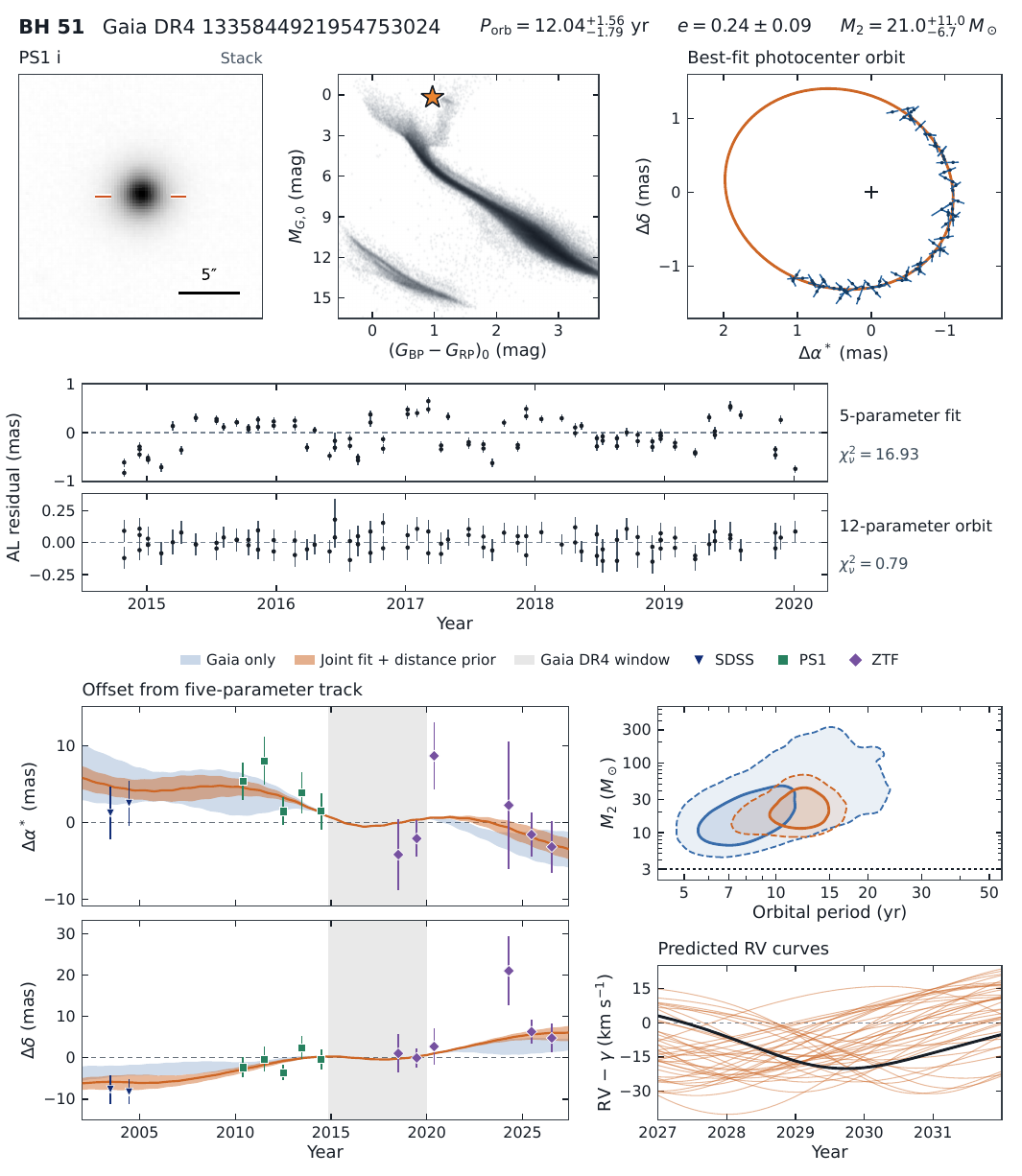}
\caption{\oK, a metal-poor giant 5\,kpc above the Galactic plane. This source was recently characterized by \citet{Mouzykantskii2026} using {\it Gaia} data alone. Early positions from SDSS and PS1 favor a longer orbital period ($\approx 12$\,yr) than the {\it Gaia} data alone ($\approx 8$\,yr). The inferred companion mass is $M_2\approx(14$--$32)\msun$.}
\label{fig:1335}
\end{figure*}}
\newcommand{\orbitL}{%
\begin{figure*}[!t]
\centering
\includegraphics[width=0.90\textwidth]{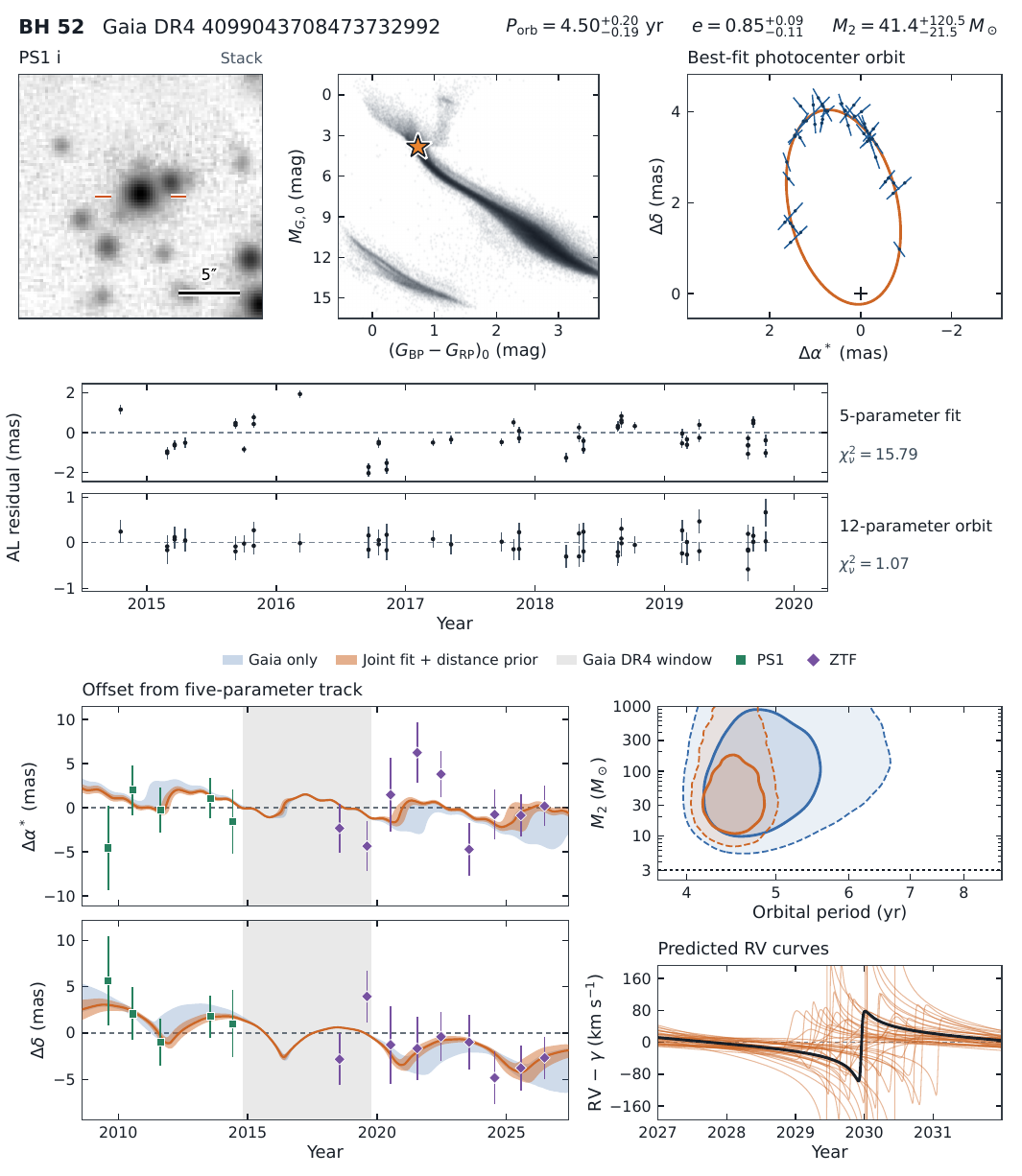}
\caption{\oL, a turnoff star in a highly eccentric orbit that {\it Gaia} observed near periastron in 2016. Archival astrometry tightens the constraint on the orbital period to $\approx 4.5$\,yr but leaves $M_2$ only weakly constrained due to parallax uncertainties.}
\label{fig:4099}
\end{figure*}}

\title{Twelve long-period black hole binaries from {\it Gaia} DR4 and archival astrometry}

\author{\vspace{0.1cm}Kareem~El-Badry\,\orcidlink{0000-0002-6871-1752}$^{1,2}$}
\author{Hans-Walter~Rix\,\orcidlink{0000-0003-4996-9069}$^{2}$}
\author{Samuel~Whitebook\,\orcidlink{0000-0002-6836-181X}$^{3}$}
\author{Cheyanne~Shariat\,\orcidlink{0000-0003-1247-9349}$^{1}$}
\author{Casey~Y.~Lam\,\orcidlink{0000-0002-6406-1924}$^{4}$}
\author{Joshua~D.~Simon\,\orcidlink{0000-0002-4733-4994}$^{5}$}
\author{Leonardo~Betancourt\,\orcidlink{0009-0008-4616-1527}$^{1}$}
\author{Kevin~B.~Burdge\,\orcidlink{0000-0002-7226-836X}$^{6,7}$}
\author{Maude~Gull\,\orcidlink{0000-0003-3747-1394}$^{1,5}$}
\author{Jessica~R.~Lu\,\orcidlink{0000-0001-9611-0009}$^{8}$}
\author{Laurent~Mahy\,\orcidlink{0000-0003-0688-7987}$^{9}$}
\author{Tsevi~Mazeh\,\orcidlink{0000-0002-3569-3391}$^{10}$}
\author{Geoffrey~Mo\,\orcidlink{0000-0001-6331-112X}$^{5,1}$}
\author{Johanna~M\"uller-Horn\,\orcidlink{0000-0001-9590-3170}$^{2,11}$}
\author{Pranav~Nagarajan\,\orcidlink{0000-0002-1386-0603}$^{1}$}
\author{Ben~Pennell\,\orcidlink{0009-0005-6342-4040}$^{2,11}$}
\author{Dominick~Rowan\,\orcidlink{0000-0003-2431-981X}$^{8}$}
\author{Sahar~Shahaf\,\orcidlink{0000-0001-9298-8068}$^{2}$}
\author{Mitchel~Stoop\,\orcidlink{0000-0003-4723-0447}$^{2}$}
\author{Natsuko~Yamaguchi\,\orcidlink{0000-0001-6970-1014}$^{1}$}

\affiliation{$^{1}$Department of Astronomy, California Institute of Technology, 1200 E. California Blvd., Pasadena, CA 91125, USA}
\affiliation{$^{2}$Max-Planck-Institut f\"ur Astronomie, K\"onigstuhl 17, 69117 Heidelberg, Germany}
\affiliation{$^{3}$Division of Physics, Mathematics, and Astronomy, California Institute of Technology, Pasadena, CA 91125, USA}
\affiliation{$^{4}$IPAC, California Institute of Technology, 1200 E. California Blvd., Pasadena, CA 91125, USA}
\affiliation{$^{5}$The Observatories of the Carnegie Institution for Science, 813 Santa Barbara Street, Pasadena, CA 91101, USA}
\affiliation{$^{6}$Department of Physics, Massachusetts Institute of Technology, Cambridge, MA 02139, USA}
\affiliation{$^{7}$Kavli Institute for Astrophysics and Space Research, Massachusetts Institute of Technology, Cambridge, MA 02139, USA}
\affiliation{$^{8}$Department of Astronomy, University of California, Berkeley, CA 94720, USA}
\affiliation{$^{9}$Royal Observatory of Belgium, Avenue Circulaire/Ringlaan 3, B-1180 Brussels, Belgium}
\affiliation{$^{10}$School of Physics and Astronomy, Tel Aviv University, Tel Aviv 69978, Israel}
\affiliation{$^{11}$Fakult\"at f\"ur Physik und Astronomie, Universit\"at Heidelberg, Im Neuenheimer Feld 226, 69120 Heidelberg, Germany}
\email{Corresponding author: kelbadry@caltech.edu}

\begin{abstract}
We combine \textit{Gaia} DR4 epoch astrometry with archival imaging to identify 12 dormant black holes (BHs) in long-period binaries, 11 of which are new discoveries. The systems' orbital periods span 4.5--26\,yr, with 10 exceeding the 5.5\,yr baseline of DR4. Using archival astrometry, mostly from ground-based surveys, we detect the motion predicted by \textit{Gaia} in nine systems at high significance and tighten orbital constraints on the remaining three. Our joint fits yield $3\sigma$ lower limits of $3.2$--$18.9\,M_\odot$ on the masses of the unseen companions. With \textit{Gaia} alone, these limits exceed $3\,M_\odot$ for only six systems. The sample includes a hierarchical triple and two red giants at $\simeq 9$\,kpc. Although we imposed no cuts on metallicity or kinematics, seven of the 10 nondegenerate companion stars have $\mathrm{[Fe/H]}\lesssim -1$ and likely belong to the stellar halo. The four highest BH mass estimates (posterior medians of $32$--$41\,M_\odot$) all come from this group, though three remain sensitive to the adopted distances. The sample includes two new white dwarf (WD) + BH binaries at distances of 167 and 418\,pc, for which archival astrometry raises the $3\sigma$ lower limits on the companion masses from below $1\,M_\odot$ to 5.1 and $4.8\,M_\odot$. The three nearest known BHs now all have WD companions. Simulations of our search suggest that WDs are $\sim 50$ times as likely as FGK stars to have a BH companion with an orbital period between 100\,d and 20\,yr, and $\gtrsim 250$ times as likely as M dwarfs. Our results demonstrate that existing ground-based imaging can extend the sensitivity of {\it Gaia} BH searches to orbital periods of decades.
\end{abstract}


\maketitle

\section{Introduction}
\label{sec:intro}

The Milky Way is expected to contain tens to hundreds of millions of black holes \citep[BHs; e.g.][]{Agol2002, Olejak2020, Lam2020, Sweeney2022, Wagg2026}: for every massive star alive today, thousands of others have already lived and died, leaving behind BHs and neutron stars (NSs). The BHs have long proved hard to find \citep[e.g.][]{Zeldovich1966, Trimble1969}. For almost 50 years, the sample of known stellar-mass BHs was limited to X-ray bright systems in which a BH accretes from a close stellar companion \citep[e.g.][]{Remillard2006, Corral-Santana2016}.

Over the last several years, wide-field spectroscopic and astrometric surveys have begun to reveal a population of ``dormant'' BHs, which are in noninteracting orbits and have normal stellar companions \citep[e.g.][]{Giesers2018, Giesers2019, Shenar2022, Mahy2022, El-Badry2023_bh1, El-Badry2023_bh2, GaiaCollaboration2024}. At least one isolated BH has also been discovered through astrometric microlensing \citep{Sahu2022, Lam2022, Mroz2022, Sahu2025, Kaczmarek2026}. The recent fourth data release of the {\it Gaia} mission \citep[DR4;][]{GaiaCollaboration2016, GaiaCollaboration2026} has revealed many new BHs \citep{Mazeh2026, Mouzykantskii2026, Tenachi2026, El-Badry2026catalog}, with the majority of the new detections coming from astrometry of binaries with au-scale orbits.

Most of the dormant BHs discovered so far have orbital periods similar to or shorter than the 5.5\,yr DR4 baseline, where {\it Gaia} data alone can constrain the orbit. Of the 26 BHs reported by \citet{Mazeh2026}, 17 have periods longer than 1,000\,d, but only five have periods longer than 5.5\,yr. At longer periods, astrometric orbits are large, but the {\it Gaia} data alone sample only a partial arc, which constrains the orbit well only if the orbit is eccentric and the data cover periastron \citep[e.g.][]{GaiaCollaboration2024}. As a result, the sensitivity of BH searches based on {\it Gaia} DR4 data alone falls off sharply at $P_{\rm orb} > 5$\,yr.

There are, however, reasons to be particularly interested in BHs in longer-period binaries. First, red supergiants reach maximum radii of order 5\,au \citep{Levesque2005, Romagnolo2023, El-Badry2024_bh3}, so companions at separations significantly wider than this are more likely to have formed through isolated binary evolution without interacting or merging \citep[e.g.][]{Kruckow2024, Wagg2026, Kiato2026}. Second, the two most massive BHs reported by \citet{Mazeh2026} -- Gaia BH\,3 and BH\,15 -- also have the two longest orbital periods of the BHs reported in that work, perhaps hinting that massive BHs are more common in long-period orbits. This might be expected, for example, if massive BHs form with weaker natal kicks, which are required for long-period binaries to survive BH formation \citep[e.g.][]{Wagg2026, Mapelli2026}.

Even when {\it Gaia} observes only a partial arc, it is sometimes possible to show that all orbits consistent with the data require a massive companion \citep[e.g.][]{Andrews2023, Kinnion2026, Cetin2026}. And because long-period orbits are physically larger at fixed distance, astrometry much less precise than that of {\it Gaia} can greatly tighten the constraints from {\it Gaia} alone. This has allowed many long-period companions to be detected by joint analyses of {\it Gaia} and {\it Hipparcos} astrometry \citep[e.g.][]{Brandt2019, Brandt2021, Zhou2026}. However, {\it Hipparcos} measured milliarcsecond-level astrometry for only about $10^5$ stars. Today, ground-based surveys such as the Sloan Digital Sky Survey \citep{York2000}, Pan-STARRS1 \citep{Chambers2016}, the Dark Energy Survey \citep{DarkEnergySurveyCollaboration2016}, the DESI Legacy Imaging Surveys \citep{Dey2019}, DECaPS \citep{Schlafly2018, Saydjari2023}, and the Zwicky Transient Facility \citep{Bellm2019, Masci2019} provide comparably precise astrometry for {\it hundreds of millions} of stars \citep{Lubow2021, Fortino2021, White2022}. The situation is about to improve further with Rubin/LSST \citep{Ivezic2019}, which will soon deliver {\it Hipparcos}-quality astrometry for about a billion stars.

Recently, \citet{El-Badry2026BH27} used a combination of {\it Gaia} DR4 astrometry and ground-based data to constrain the 16.3\,yr orbit of BH\,27, currently the nearest known BH. That system's orbit has a semimajor axis of nearly 100\,mas, which can now be easily constrained with ground-based astrometry. Here, we extend the effort that led to its discovery, systematically searching {\it Gaia} DR4 astrometry for long-period binaries with BH companions that can be confidently detected when the {\it Gaia} data are combined with archival astrometry.

The remainder of this paper is organized as follows.
Section~\ref{sec:searches} describes the {\it Gaia} data and the target selection. In Section~\ref{sec:method} we describe joint {\it Gaia} + archival data orbit fits and filtering of spurious orbits. Section~\ref{sec:objects} presents the 12 BHs and the constraints on each system. We discuss their interpretation and population properties in Section~\ref{sec:discussion} and summarize our results in Section~\ref{sec:summary}.

\section{Candidate selection}
\label{sec:searches}

\begin{figure*}[!t]
\centering
\includegraphics[width=\textwidth]{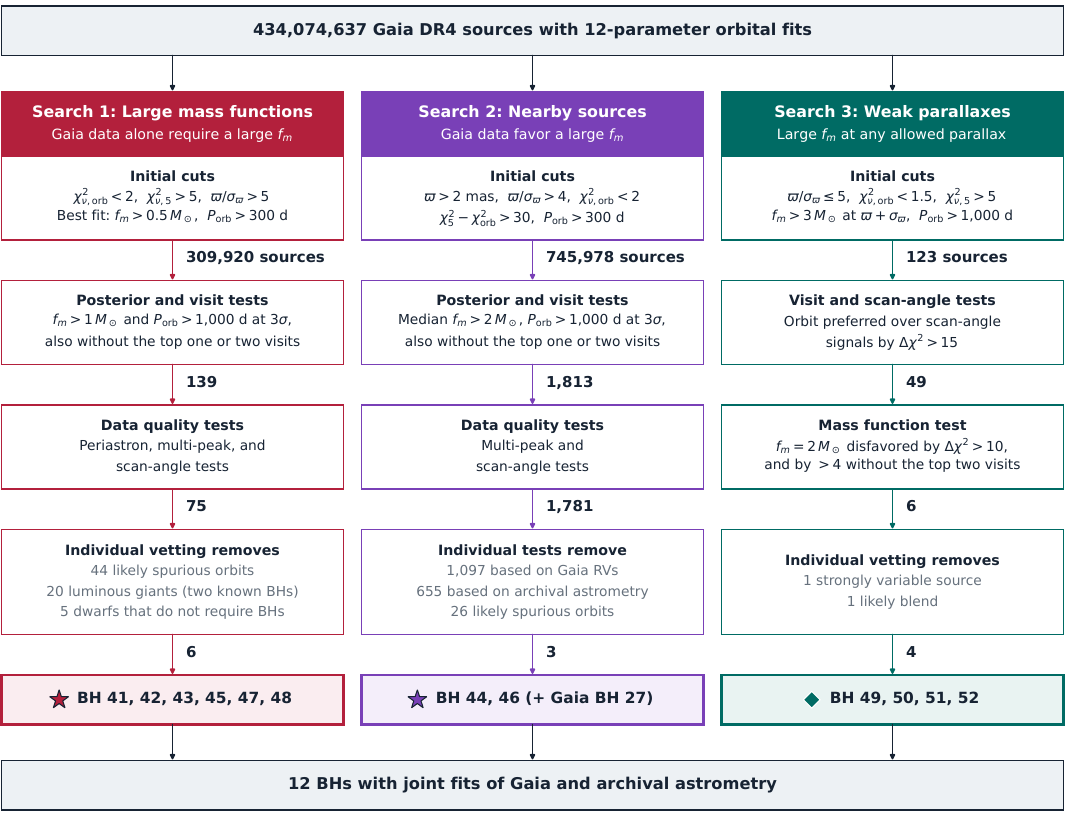}
\caption{Summary of our three searches for BH binaries. Boxes list the main cuts and tests, while the number next to each arrow is the number of sources that remain. Search~1 (Section~\ref{sec:dr4search}) selects sources for which the {\it Gaia} data alone require a large mass function. Search~2 (Section~\ref{sec:nearby}) loosens this requirement within 500\,pc, where RVs and archival astrometry can test the {\it Gaia} orbits. Search~3 (Section~\ref{sec:weak}) targets sources with uncertain parallaxes. Here $\varpi$ is the parallax from the orbital fit.}
\label{fig:flowchart}
\end{figure*}

We search for BH binaries in three complementary ways, summarized in Figure~\ref{fig:flowchart} and described below. Figure~\ref{fig:nearby} compares the candidates from the three searches.

\subsection{{\it Gaia} epoch astrometry}
\label{sec:epochs}

We use the CCD-level epoch astrometry of {\it Gaia} DR4 \citep{Hernandez2026} processed for the \textsc{OpenOrbit} catalog \citep{El-Badry2026catalog}. After excluding flagged CCDs and epochs affected by blending, we average the along-scan measurements in each transit. In the final analysis (Section~\ref{sec:objects}), we tighten the within-transit cut on outlier CCDs from $5\sigma$ to $4\sigma$. This does not affect any of our primary results, but it improves the goodness of fit for a few objects.  As in \textsc{OpenOrbit}, we scale the formal transit uncertainties by an error inflation factor $k(G,G_{\rm BP}-G_{\rm RP})$ that is calibrated on single stars, and we iteratively reject up to three  transits with residuals exceeding $4\sigma$ in the {\it Gaia}-only orbit fit.

\subsection{Search 1: Large mass functions required by Gaia}
\label{sec:dr4search}

Our first two searches use the orbital fits from \textsc{OpenOrbit}. We revisit sources that failed the catalog cuts or entered the catalog with the \texttt{long-period} or \texttt{high-$\chi^2$} flag.

\subsubsection{Initial selection}
We select sources with a good 12-parameter orbital solution, $\chi^2_{\nu,\rm orb}<2$, and a poor five-parameter single-star solution, $\chi^2_{\nu,5}>5$. Here $\chi^2_{\nu,\rm orb}$ and $\chi^2_{\nu,5}$ are the reduced $\chi^2$ of the orbital and five-parameter solutions. The cut of $\chi^2_{\nu,5}>5$ corresponds to a binned five-parameter \texttt{ruwe} above approximately 1.22 \citep[see][]{El-Badry2026catalog}. We further require $\varpi_{\rm fit}/\sigma_\varpi>5$, where $\varpi_{\rm fit}$ is the uncorrected parallax from the 12-parameter solution, a best-fit period of $\Porb>300$\,d, and a best-fit mass function $f_m>0.5\msun$. The astrometric mass function, $f_m$, is an absolute lower limit on $M_2$. We calculate $f_m$ using the parallax from the orbital fit, corrected for the DR4 zeropoint, $Z$ \citep{Lindegren2026}.\footnote{As in \textsc{OpenOrbit}, we apply the cut on parallax significance before the zeropoint correction. Using the corrected parallax would increase the number of sources that pass the initial cuts by 0.7\% and remove none. Of our twelve BHs, only \oK\ would move from Search~3 (Section~\ref{sec:weak}) to Search~1.} These cuts leave 309,920 of the 434,074,637 sources with 12-parameter fits; 264,034 of them have best-fit $\Porb>1{,}000$\,d, including all the candidates that pass the robustness checks below.

\subsubsection{Sampling}

When {\it Gaia} observes a partial orbit, the inferred orbital parameters are often strongly covariant, and the curvature of the likelihood surface near its minimum can significantly underestimate uncertainties \citep{El-Badry2026catalog}.  We therefore sample from the posterior directly using rejection sampling. For each source, we first draw a large number of trial orbits from a prior that is flat in $1/\Porb$, eccentricity (between 0 and 0.99), and periastron phase. Once these three parameters are specified, the other nine enter the model linearly, so we can solve for their best-fit values analytically. This yields a $\chi^2$ value for each sample. We then accept each sample with probability $\exp[-(\chi^2-\chi^2_{\rm min})/2]$, where $\chi^2_{\rm min}$ is the lowest value found for any sample. This approach is inspired by \texttt{The Joker} \citep{Price-Whelan2017}.

We draw prior samples and evaluate their $\chi^2$ until at least 3,000 have been accepted, up to a maximum of $6\times10^6$ initial samples. If the data constrain the orbit so tightly that fewer than 1,000 are accepted (about 20\% of sources, usually with short periods), we instead sample from the same posterior with \texttt{emcee} \citep{Foreman-Mackey2013}. After sampling, we define the $3\sigma$ lower limit on a parameter as the 0.135th percentile of its posterior samples. Because this limit is set by only a few samples, we use it here only to pare down the candidate list: we repeat the inference for the final candidates with larger samples, a wider range of periods, and random draws of the linear parameters (Section~\ref{sec:sampling}).

We next require the $3\sigma$ lower limits on $f_m$ and $\Porb$ to exceed $1\msun$ and 1,000\,d, respectively, and we reject sources whose signal is driven by one or two visits (Section~\ref{sec:visits}). This leaves 1,012 long-period, high-$f_m$ candidates.

\subsubsection{Robustness checks}
\label{sec:visits}
A few corrupted astrometric epochs can give rise to spurious orbits, often with high eccentricities and mass functions. To filter out such orbits, we test whether each candidate survives the removal of its most influential epochs. We group the {\it Gaia} epochs into ``visits'' separated by gaps of more than four days. We then remove the visit that contributes most to the $\chi^2$ of the five-parameter solution, refit that solution, and repeat once more. We reject sources for which a single visit contributes more than half of the single-star $\chi^2$, and sources for which the reduced single-star $\chi^2$ falls below 3 after either removal.

The 1,012 candidates that pass these ``visit tests'' are poorly fit by a single-star model even without their most influential visits, but their large mass functions could still depend on those visits. After each removal, we therefore repeat the posterior sampling described above using only the surviving epochs. We require the new $3\sigma$ lower limit on $f_m$ to exceed $1\msun$ after each removal, and the new lower limit on $\Porb$ to exceed 1,000\,d. This leaves 139 candidates.

In eccentric orbits, the inferred mass can depend entirely on a few epochs near periastron, and a few corrupted epochs can mimic a highly eccentric orbit. As a ``periastron test'', we therefore repeat the inference while omitting all epochs within 0.15\,yr of each periastron passage of the best sampled orbit within the DR4 baseline. The lower limit on $f_m$ then falls below $1\msun$ for 38 sources, which we remove. These sources are not necessarily all spurious, but their orbits are difficult to validate. Of these, 34 have a neighbor within 4\arcsec\ in DR4, which is usually blended with the source.

\begin{figure*}[tp]
\centering
\includegraphics[width=\textwidth]{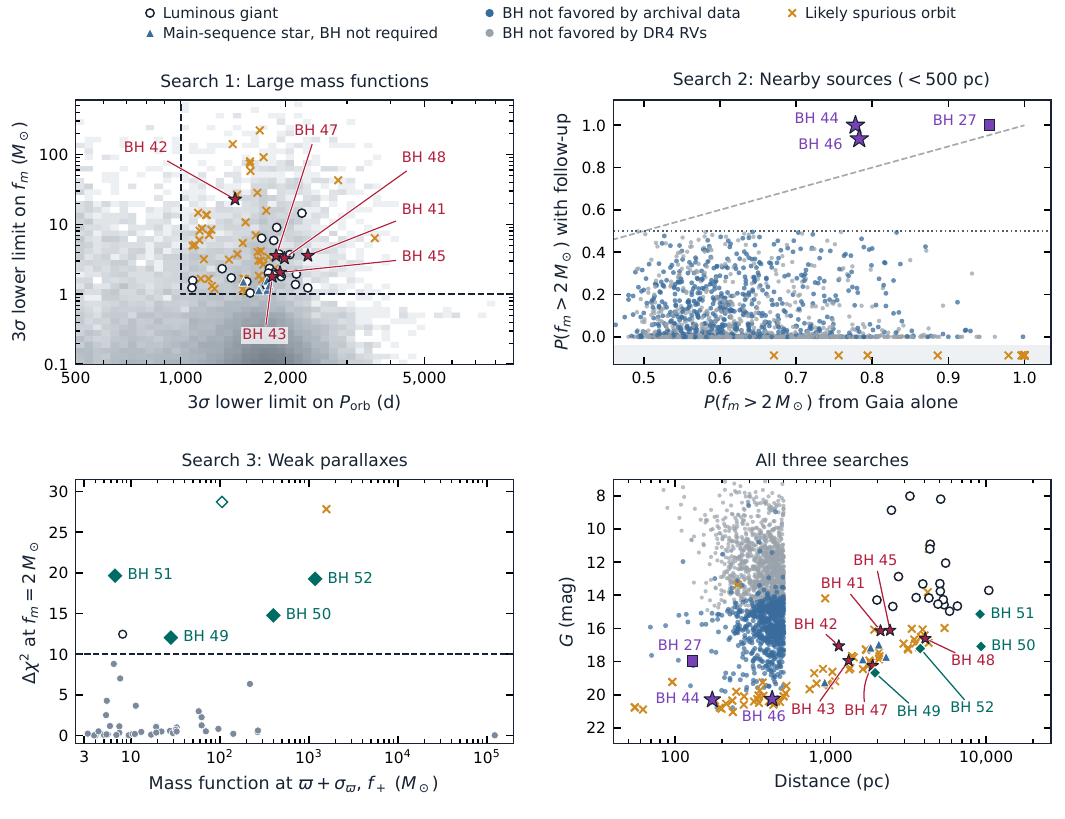}
\caption{Selection and vetting of BH candidates using three different searches. {\it Upper left:} Search~1, the mass-function search. Shading shows the logarithmic density of $\approx269{,}000$ sources with sampled posteriors, while symbols mark the 75 apparently clean candidates. Further tests showed many of these to be spurious (gold crosses). {\it Upper right:} Search~2, the nearby search, which is less strict and limited to sources within 500\,pc. We compare the inferred probability of $f_m>2\msun$ before and after including {\it Gaia} RVs and/or archival astrometry. Sources with $P(f_m>2\msun) < 0.5$ are rejected. {\it Lower left:} Search~3, the weak-parallax search, focused on objects with high mass functions but uncertain parallaxes. We show the $\chi^2$ penalty of fixing $f_m=2\msun$ and $f_+$, the mass function at the $1\sigma$ upper limit on the parallax (Section~\ref{sec:weak}). Of the surviving candidates, one is strongly variable (open diamond), and one is a likely blend (cross). The open circle marks a source that fails the cut when its two most influential visits are omitted. {\it Lower right:} apparent magnitudes and distances of candidates from all three searches.}
\label{fig:nearby}
\end{figure*}

We also remove 18 sources that have a significant fraction of multi-peaked images (\texttt{ipd\_frac\_multi\_peak} $\geq5$), which usually indicates a marginally resolved pair. This cut biases our search against triples and should be relaxed in the future. Finally, we apply the scan-angle tests of \citet{El-Badry2026catalog}, which identify spurious orbits caused by centroid biases that depend on scan angle \citep{Holl2023scan}. These tests remove eight more sources, leaving 75 apparently clean candidates (upper left panel of Figure~\ref{fig:nearby}).

\subsubsection{Vetting of the clean candidates}
We inspected the 75 apparently clean candidates in more detail. We compared the scatter of their DR4 radial velocities (RVs), where available, to the scatter predicted for a dark companion. We also considered the scan-angle dependence of the photometry and astrometry in the DR4 \texttt{spurious\_signal} table, non-single-star (NSS) solutions published in DR4, and nearby neighbors within $10\arcsec$. We divide the 75 candidates into three groups.

\begin{enumerate}
\item {\it Luminous giants:} Of the 75 candidates, 20 are luminous giants ($M_G<3$ in Table~\ref{tab:clean30}, mostly distant and reddened). Two are published BH binaries that we recover but do not analyze further, as their orbits are already well characterized: BH\,15 \citep{Mazeh2026} and BH\,40 (DR4 5853116770338187392; \citealt{Mouzykantskii2026, El-Badry2026catalog}).\footnote{Neither is in the \textsc{OpenOrbit} catalog, because their best-fit orbits have $a_0/\sigma_{a_0}<5$. The astrometry of BH15 does not constrain its period without RVs, and the best-fit orbit of BH\,40 has $e=0.985$, where $a_0$ is poorly constrained.} BH\,40 has $\Porb=5.4$\,yr and $M_2=8.6^{+1.2}_{-1.1}\msun$ \citep{El-Badry2026catalog}, and its DR4 epoch RVs confirm the astrometric orbit. Several of the other 18 have DR4 spectroscopic and/or astrometric orbits. These are primarily real binaries, but because the primaries are luminous and have uncertain masses, their mass functions are generally not high enough to rule out a luminous companion: the $3\sigma$ lower limit on $f_m$ is below $2\msun$ for 16 of them. For example, DR4 5258904024778875392 is a heavily reddened B supergiant with $M_1\approx20\msun$, and its orbit can be explained by a $\approx15\msun$ main-sequence companion that contributes only $\sim$2\% of the light.

Two of these 18 are exceptions: DR4 2011446095119052160, whose apparent motion is best explained by photometric variability in a blended source, and DR4 4053747020535962624, a very luminous star whose DR4 RVs are not well fit by a Keplerian orbit. None of the 20 giants enter our final sample.

\item {\it Likely spurious solutions:} Another 40 candidates are probably affected by blending. Of these, 39 have a {\it Gaia} neighbor within 4\arcsec, and the $G$-band flux of the remaining source varies with scan angle, suggesting an unresolved neighbor. In most cases, these sources' astrometry is better fit by models for scan-angle-dependent signals than by a Keplerian orbit (Section~\ref{sec:blends}). We consider these likely spurious and remove them from the sample.

\item {\it Surviving main-sequence stars:} The remaining 15 candidates are main-sequence stars. Inspection of their epoch-level data shows that three more are likely spurious: the signal of DR4 6707338108488995456 comes from a single transit that is affected by a bright neighbor; DR4 5869345321391933824 is a partially resolved blend; and the orbit of DR4 5766681442483347072 is driven by its first three visits. Three others have close neighbors: \oB\ (Table~\ref{tab:objects}) has a neighbor only $0\farcs35$ away, but the source's astrometry can still be modeled. DR4 4254665109603310848 and DR4 525651323558136576 have neighbors $1\farcs2$ and $0\farcs7$ away that are 4.5 and 3.8\,mag fainter, respectively, and modeling these two sources suggests that they do not contain BHs. Another candidate, DR4 4661891269871443328, is very faint ($G=21$) and lies in a crowded field of the Large Magellanic Cloud; archival astrometry suggests it is spurious. The remaining eight pass all our additional checks. Five of them are \oA, \oC, \oE, \oG, and \oH; the companions of the other three are likely not BHs (Appendix~\ref{app:notstrong}).
\end{enumerate}
Of the 12 main-sequence stars that remain after excluding the three likely spurious solutions, six are strong BH candidates (\oB\ and the five listed above; Section~\ref{sec:objects}).  Appendix~\ref{app:clean30} describes the other six sources and summarizes the {\it Gaia}-only fits for all 75 candidates.

\subsubsection{Blended sources}
\label{sec:blends}
An unresolved foreground or background source can also mimic an orbit, because it pulls the measured centroid toward itself by an amount that varies with scan angle and/or time. To explore this possibility, we fit the {\it Gaia} epochs of all 75 sources with a model in which a single star is pulled toward an unresolved background source that is either fixed or moving (Appendix~\ref{app:nearbycat}). The Bayesian information criterion (BIC) prefers this model over an orbit by more than 10 for 26 sources, which are among the likely spurious solutions discussed above. For several of these, the fitted background source lies within a few degrees in position angle of a neighboring DR4 source. In contrast, the BIC prefers a Keplerian orbit by at least 64 for all six of our final candidates from Search~1.

\subsection{Search 2: Nearby sources}
\label{sec:nearby}

Search~1 (Section~\ref{sec:dr4search}) requires the {\it Gaia} data alone to imply a large mass function. While this is a sensible requirement for distant sources, it can miss nearby binaries that do contain BHs, have orbits that can be solved with archival astrometry, and are only weakly constrained by DR4 data. For example, BH\,27 does not enter the sample from that search because removing its most influential visit lowers the $3\sigma$ lower limit on $f_m$ from 1.28 to $0.79\msun$, below our $1\,M_\odot$ threshold. Nevertheless, different orbits that fit its {\it Gaia} data predict positions that differ by hundreds of mas in archival images, so archival data can easily distinguish between them.  To identify such sources, we loosen our selection within 500\,pc (zeropoint-corrected $\varpi>2$\,mas), selecting sources for which the {\it Gaia} data favor a massive companion, even if they do not require one.

\subsubsection{Selection}
We relax three of the initial cuts described in Section~\ref{sec:dr4search}. First, we require $\varpi_{\rm fit}/\sigma_\varpi>4$ rather than 5. Second, we replace the cut of $\chi^2_{\nu,5}>5$ with a requirement that the orbital solution improve $\chi^2$ by more than 30 compared to the five-parameter solution. Third, we do not place any cut on the best-fit $f_m$. Rather than requiring a $3\sigma$ lower limit of $f_m > 1\msun$, we require a {\it median} $f_m>2\msun$, such that at least half of the posterior samples imply a dark companion with $M_2\gtrsim 3\msun$. We again require the $3\sigma$ lower limit on $\Porb$ to exceed 1,000\,d.

Finally, we modify the visit robustness tests. The tests described in Section~\ref{sec:dr4search} are based on the  single-star reduced $\chi^2$, which is less informative for sources with only moderately poor single-star fits. We instead use $\Delta\chi^2_9$, the improvement in $\chi^2$ of a model with acceleration and jerk terms over the five-parameter solution. We require $\Delta\chi^2_9\geq25$ after removing the two visits whose removal most reduces $\Delta\chi^2_9$. We also reject sources for which a single visit contributes more than half of the single-star $\chi^2$. As in Search~1, we repeat the posterior sampling after removing the worst one and two visits. We require the median $f_m$ to remain above $2\msun$ and the $3\sigma$ lower limit on $\Porb$ to remain above 1,000\,d. We use the same multi-peak and scan-angle tests as in Search~1. We omit the periastron test, which is designed to protect against unreliable masses that rest on {\it Gaia} data alone: for nearby sources, archival data can test the orbits robustly.

The initial cuts leave 745,978 sources. To reduce computational cost, we did not sample from the full posterior for all of them. For most of the sources that we had not already sampled in Search~1, we first applied the visit tests and ran a coarse version of the sampler, proceeding only if it yielded $P(f_m>2\msun)>0.3$. Of the 84,137 sources with full posteriors, 4,332 satisfy the cuts on $f_m$ and $\Porb$ and pass the visit tests. For 1,813 of these, the cuts still hold after we remove the most influential visits. The multi-peak and scan-angle tests then remove 15 and 17 sources, respectively, leaving 1,781 apparently clean candidates, including \oD, \oF, and BH\,27.

\subsubsection{Radial velocities}
Most of the 1,781 apparently clean sources are brighter than $G=15$ and have long periods that are only weakly constrained by {\it Gaia}, with astrometry permitting either a shorter-period, high-$f_m$ orbit or a longer-period, low-$f_m$ orbit. Where possible, we distinguish between these cases using {\it Gaia} RVs.

For the 1,155 sources with at least five epoch RVs published in DR4 \citep{Sartoretti2026, Blomme2026}, we predict the RV curve of the luminous star for each posterior draw, assuming a dark companion. We marginalize over the systemic velocity and over the two signs of the RV curve allowed by the astrometric orientation, and reweight the draws by the RV likelihood. In cases where the best draw has a reduced $\chi^2$ above 1, we divide the differences in $\chi^2$ by this value. This ensures that excess RV scatter due to, e.g., pulsations does not exclude orbits.

The observed RVs in most cases vary less than predicted for a massive companion: for the central 68\% of sources, the predicted semiamplitude is 19--40\,km\,s$^{-1}$, while the observed RVs have a scatter of only 3--14\,km\,s$^{-1}$. As a result, $P(f_m>2\msun)$ falls below 0.5 for 1,097 sources and below 0.05 for 833 of them. Once a source falls below $P(f_m>2\msun)=0.5$, we drop it from the sample for further analysis.

\subsubsection{Archival astrometry}
A total of 684 candidates survive the RV comparison, in most cases due to a lack of valid RVs. We reweight the {\it Gaia}-only samples for these sources using catalog positions from the Two Micron All Sky Survey \citep[2MASS;][]{Skrutskie2006}, the Sloan Digital Sky Survey \citep[SDSS;][]{York2000, Abdurrouf2022}, Pan-STARRS1 \citep[PS1;][]{Chambers2016, Flewelling2020}, and SkyMapper \citep{Onken2024}, as described in Appendix~\ref{app:nearbycat}. This lowers $P(f_m>2\msun)$ below 0.5 for 526 sources. Only two sources, \oD\ and BH\,27, favor orbits with $f_m>2\msun$ by $\Delta\chi^2>10$ (14.7 and 14.5, respectively). The catalog positions are inconclusive for the other 156: for 62, the positions do not discriminate between the allowed orbits; for 82, a neighbor within 4$\arcsec$ may bias the positions; for 12, there is no usable catalog position.

We analyzed each of the surviving 156 sources individually (Appendix~\ref{app:nearbycat}). We jointly fit the {\it Gaia} epoch astrometry and positions from several additional catalogs, photographic plates, and Dark Energy Camera \citep[DECam;][]{Flaugher2015} and Zwicky Transient Facility \citep[ZTF;][]{Bellm2019, Graham2019, Masci2019} images where needed. We disfavor a BH interpretation for 129 of them. This brings the total number of sources for which archival astrometry disfavors a BH to 655 (upper right panel of Figure~\ref{fig:nearby}). The {\it Gaia} orbits of another 26 are likely spurious for a variety of reasons. In several cases, we find that an unrelated background source passing in front of or behind the {\it Gaia} source can better explain the combination of {\it Gaia} and ground-based astrometry than a binary orbit (Section~\ref{sec:blends}).

The last of the 156 sources is \oF, whose archival data support a massive companion (Section~\ref{sec:3010}). Including \oD\ and BH\,27, which are already favored by the catalog positions, archival astrometry thus supports a BH companion for three of the 1,781 nearby candidates.

\subsection{Search 3: The weak-parallax search}
\label{sec:weak}

The cut on parallax significance in Section~\ref{sec:dr4search} can exclude binaries with orbits that require a high-mass companion at any allowed parallax, even though the mass function is not well constrained by astrometry alone. We carry out a third search to identify such objects.

From the fits used to construct \textsc{OpenOrbit}, we select 12-parameter solutions with $\varpi_{\rm fit}/\sigma_\varpi\leq5$ before the zeropoint correction. We then require a zeropoint-corrected parallax $\varpi>0.05$\,mas, $\Porb>1{,}000$\,d, $\chi^2_{\nu,5}>5$, and $\chi^2_\nu<1.5$. We retain fits at the search limits ($\Porb=10{,}000$\,d or $e=0.99$). We require $\geq40$ retained transits, $\geq20$ visibility periods, $\leq3$ clipped transits, apparent magnitude $G<19$, \texttt{ipd\_gof\_harmonic\_amplitude} $< 0.1$, and \texttt{ipd\_frac\_multi\_peak}$=0$.

Holding the angular orbit fixed, we increase the parallax by its $1\sigma$ uncertainty and require
\begin{equation}
 f_+ = \left(\frac{a_0}{\varpi+\sigma_\varpi}\right)^3
       \left(\frac{\Porb}{\rm yr}\right)^{-2}\msun > 3\msun .
\end{equation}
Of the 123 sources that pass these cuts, 52 pass the single-star visit tests (Section~\ref{sec:visits}). For 49, the orbit improves $\chi^2$ by more than 15 relative to a single-star model plus scan-angle-dependent signals.

A large $f_+$ can be misleading if a much smaller angular orbit fits the data almost equally well. We therefore refit the {\it Gaia} epochs of each of these 49 sources while fixing $f_m=2\msun$, the threshold used in Search~2. We vary the parallax and orbital elements jointly, with $a_0$ set by $\varpi$ and $\Porb$ (Equation~\ref{eq:fm}). The lower left panel of Figure~\ref{fig:nearby} shows the increase in $\chi^2$ relative to the original \textsc{OpenOrbit} fit. Many candidates can still be well fit while forcing $f_m=2\msun$; we retain only those that cannot. Of the seven sources with $\Delta\chi^2>10$, six still have $\Delta\chi^2>4$ when we omit the two visits that contribute most to the original single-star $\chi^2$. The seventh is shown with an open circle in Figure~\ref{fig:nearby}.

We reject two of the six surviving sources. For DR4 4274918045065697024, we observe $\sim1$\,mag variations in ZTF $g$ and $r$ light curves that repeat every 1,055\,d, close to the 1,061\,d astrometric period. The source also has a large IR excess. We suspect that variable illumination in a luminous binary, perhaps with a disk, may cause artificial photocenter shifts. For DR4 4658200552983264384, correcting for the predicted centroid shifts from a neighbor $0\farcs60$ away lowers $\chi^2_{\nu,5}$ from 5.07 to 1.73, suggesting a spurious orbit. We retain the remaining sources, \oI--\oL, as strong BH candidates.

\section{Orbit fits and archival astrometry}
\label{sec:method}

We now turn to joint fits of {\it Gaia} astrometry and archival data from several surveys. Section~\ref{sec:sampling} describes our orbital model and sampling strategy. Section~\ref{sec:archdata} summarizes the archival data, and Section~\ref{sec:jointmodel} describes joint fitting of these data and the {\it Gaia} epoch astrometry.

\subsection{Orbit model and posterior sampling}
\label{sec:sampling}

We model the photocenter motion of each source with a Keplerian two-body orbit. The predicted along-scan (AL) displacement in epoch $i$, observed at time $t_i$ (measured in years from J2017.5) with scan angle $\psi_i$ and AL parallax factor $f_{\varpi,i}$, is
\begin{align}
\eta_i = {} & (\Delta\alpha^*_0 + \mu_{\alpha}^* t_i + B X_i + G Y_i)\sin\psi_i \nonumber\\
& + (\Delta\delta_0 + \mu_\delta t_i + A X_i + F Y_i)\cos\psi_i + \varpi f_{\varpi,i},
\label{eq:al_model}
\end{align}
where $A$, $B$, $F$, and $G$ are the Thiele-Innes constants of the photocenter orbit \citep{Thiele1883, vandenBos1926}, while $X_i=\cos E_i - e$ and $Y_i=\sqrt{1-e^2}\sin E_i$ are the elliptical rectangular coordinates, with $e$ the eccentricity. We obtain the eccentric anomaly, $E_i$, by solving Kepler's equation, $E_i - e\sin E_i = 2\pi t_i/\Porb - \phi_p$, where $\phi_p$ is the periastron phase and $\Porb$ and $t_i$ are in the same units. At fixed $(\Porb, e, \phi_p)$, the other nine parameters enter the model linearly and thus can be solved for efficiently.

As in our candidate selection, we sample from the posterior directly. We use a prior that is flat in $1/\Porb$ between 100 and 30,000\,d, flat in $e$ between 0 and 0.99, and flat in $\phi_p$. For each trial $(\Porb, e, \phi_p)$, we use \texttt{gaiamock} \citep{El-Badry2024} to solve for the values of the nine linear parameters that maximize the likelihood, and we weight each sample by this maximum likelihood.

An alternative would be to marginalize over the linear parameters analytically. However, doing this with flat priors on the Thiele-Innes constants is equivalent to adopting a prior that scales as $a_0^3$, which strongly favors large orbits when the data cover only a fraction of a period. We tested this approach on the {\it Gaia} epochs of our candidates from Search~1; in most cases, the median accepted orbits then imply companion masses above $10^5\msun$. Maximizing over the linear parameters avoids this behavior. The choice matters much less once we include archival data, because the orbits are then better constrained. If we instead marginalize over the linear parameters in the joint fits, using a physically motivated prior, the median companion masses typically change by less than 10\% (Section~\ref{sec:jointmodel}, Table~\ref{tab:tests}).

We first draw $2\times10^6$ samples from the prior and weight them by the likelihood. If this yields an effective sample size below 1,000, we instead sample $(1/\Porb, e, T_p)$, where $T_p=\phi_p\Porb/2\pi$ is the time of periastron, from the same posterior with \texttt{emcee} \citep{Foreman-Mackey2013}. For each sample, we draw the linear parameters from their conditional Gaussian posterior, such that the uncertainties in $a_0$ and $\varpi$ at fixed $(\Porb, e, \phi_p)$ are propagated. We use $2\sigma$ and $3\sigma$ lower limits to denote the 2.275th and 0.135th percentiles of the posterior, respectively.

We correct the parallax of each posterior sample for the DR4 zeropoint, $\varpi = \varpi_{\rm fit} - Z$, where $Z$ is the \texttt{tentative\_parallax\_bias} \citep{Lindegren2026}. The published value is masked for sources that have five-parameter solutions and no effective wavenumber, including \oB. In these cases, we adopt the median zeropoint for sources within $0\fdg5$ that have similar $G$ ($\pm0.25$\,mag) and effective wavenumber ($\pm0.02\,\mu{\rm m}^{-1}$), estimating the wavenumber of the target from its color \citep{Lindegren2021}. We adopt a Gaussian uncertainty in $Z$ of $0.005$\,mas for the 10 candidates with $G<19$ and $0.015$\,mas for the two WDs at $G\simeq20.3$, where the residual spatial variations can be larger \citep{Lindegren2026,Hernandez2026}.

If the companion is dark, the photocenter traces the luminous star, whose orbit about the center of mass has a semimajor axis $a_1=a_0/\varpi$. The astrometric mass function is then
\begin{equation}
f_m \equiv \frac{M_2^3}{(M_1+M_2)^2} = \left(\frac{a_1}{\rm au}\right)^3\left(\frac{\Porb}{\rm yr}\right)^{-2}\msun ,
\label{eq:fm}
\end{equation}
where $M_1$ and $M_2$ are the masses of the luminous star and the companion. For each orbital sample, we solve Equation~\ref{eq:fm} for $M_2$ using the estimates of $M_1$ described in Section~\ref{sec:objects}. We discuss the assumption of a dark companion in Section~\ref{sec:discussion}.

\subsection{Archival data and astrometric reference frame}
\label{sec:archdata}

We used archival images and catalogs from the SDSS \citep{York2000}, PS1 \citep{Chambers2016}, the VST Photometric H$\alpha$ Survey of the Southern Galactic Plane and Bulge \citep[VPHAS+;][]{Drew2014}, DECam \citep{Flaugher2015}, ZTF \citep{Bellm2019, Graham2019, Masci2019}, and the Vera C. Rubin Observatory \citep{Ivezic2019,RubinObservatory2026,RubinDP2Paper}. For \oB, we also use {\it Euclid} images \citep{EuclidCollaboration2025, EuclidDR1, EuclidCollaboration2026}. We refer to all these data as archival astrometry, including the space-based {\it Euclid} measurements. The data we use span 2000--2009 (SDSS), 2009--2015 (PS1), 2012 (VPHAS+), 2012--2025 (DECam), 2018--2026 (ZTF), 2024--2025 ({\it Euclid}), and 2025--2026 (Rubin). The typical seeing is $\approx2\arcsec$ for ZTF and $\approx1$--$1.4\arcsec$ for the other ground-based surveys, while {\it Euclid} has a resolution of $0\farcs16$. The median uncertainty of our mean positions is $\approx5$\,mas per coordinate for the 10 main-sequence, turnoff, and giant stars, and $\approx35$\,mas for the two WDs (Table~\ref{tab:archive}).

We express the archival positions as offsets from the same J2017.5 reference point as the {\it Gaia} epoch astrometry. Appendix~\ref{app:ground} describes how we measure positions, tie them to the {\it Gaia} frame, and calibrate their uncertainties. We use the same procedure for all the targets, except where a close neighbor requires a different approach. This is the case for \oB, whose neighbor is only $0\farcs35$ away (Appendix~\ref{app:4782}), and for \oL, whose neighbor at $2\farcs6$ biases its catalog positions (Appendix~\ref{app:centroids}).

We use the residuals of nearby control stars about their DR4 trajectories to estimate the uncertainty of a position in each exposure $i$,
\begin{equation}
\sigma_i = s_i\,\sigma_{{\rm stat},i} ,
\label{eq:errmodel}
\end{equation}
where $\sigma_{{\rm stat},i}$ is the statistical uncertainty of the measurement and $s_i$ is a scale factor. We then average the positions in each band by calendar year (Appendix~\ref{app:controls}).

\subsection{Joint model}
\label{sec:jointmodel}

Our joint model predicts the {\it Gaia} AL displacements with Equation~\ref{eq:al_model}. For mean position $j$ from archival dataset $g$ (e.g., a given survey and band), it predicts
\begin{align}
\Delta\alpha^*_j &= \Delta\alpha^*_0+\mu_\alpha^* t_j+\varpi f_{\alpha,j}+B X_j+G Y_j \nonumber\\
&\quad + o_{x,g}-\ell_{x,j}d_{c,s}, \nonumber\\
\Delta\delta_j &= \Delta\delta_0+\mu_\delta t_j+\varpi f_{\delta,j}+A X_j+F Y_j \nonumber\\
&\quad + o_{y,g}-\ell_{y,j}d_{c,s}.
\label{eq:ground_model}
\end{align}
Here $f_{\alpha,j}$ and $f_{\delta,j}$ are the parallax factors in right ascension and declination. $(o_{x,g}, o_{y,g})$ is a constant offset of the target's positions in dataset $g$ from the {\it Gaia} frame. The last terms in Equation~\ref{eq:ground_model} account for chromatic effects (i.e., differential refraction and chromatic aberration): $(\ell_{x,j},\ell_{y,j})$ is the displacement per unit color, which we measure for each mean position from the color dependence of the reference star residuals, and $d_{c,s}$ is a correction to the effective color of the target in each survey $s$. A free offset can absorb orbital motion when a survey samples only a short arc. We therefore constrain the offsets and effective colors with Gaussian priors calibrated on the control stars (Appendix~\ref{app:offsets}).

We test for residual scan-angle dependence by adding $3\psi$ and $5\psi$ harmonics to each {\it Gaia} orbit fit. Only for \oB\ does the decrease in $\chi^2$ exceed the 99th percentile from simulations of the orbit alone. The faint neighbor $0\farcs35$ away, a gravitationally bound tertiary (Section~\ref{sec:4782}), biases the {\it Gaia} centroid by an amount that depends on scan angle and detector response. We model the neighbor's effect on both the {\it Gaia} and ground-based astrometry (Appendix~\ref{app:4782}). Shahaf et al.\ (in prep.) analyze \oB\ in more detail.

We fit all available surveys simultaneously, sampling from the posterior as described in Section~\ref{sec:sampling}. To assess how much each survey contributes to our constraints, we repeat the fit after removing all astrometry from each survey.

To test whether the archival data independently detect orbital motion, we compare the DR4 single-star solution to the orbits allowed by {\it Gaia} alone. We draw 10,000 orbits from the {\it Gaia}-only posterior and calculate the improvement in the $\chi^2$ of the archival data, $\Delta\chi^2$, for the orbit that fits them best. We apply the same test to the control stars (Appendix~\ref{app:detection}). For the weak-parallax sample, the {\it Gaia}-only posterior includes the photometric distance priors of Section~\ref{sec:photdist}.

We also test how well lower-mass companions fit the astrometry by fixing $M_2$ at $1.4$ or $3\msun$ and $M_1$ at its posterior median. We refit the remaining parameters from several starting points, holding $Z$ fixed and omitting the photometric distance priors. Table~\ref{tab:tests} gives $\Delta\chi^2$ relative to a fit with $M_2$ free.

To test how much our constraints depend on the prior, we reweight the joint posterior samples. Replacing our adopted prior, which is flat in $1/\Porb$, with one that is flat in $\log\Porb$ changes each median $M_2$ by less than 10\%. We also consider an alternative prior on the full orbit, which is flat in $\log\Porb$, eccentricity, and argument of periastron, assumes isotropic orbital orientations, and is flat in $\log M_2$ over $0.1<M_2/M_\odot<100$. In this case, we marginalize over the linear parameters rather than maximizing the likelihood over them. This changes most of the median masses by less than 10\% (Table~\ref{tab:tests}). The largest change is for \oL, whose median $M_2$ falls from 41 to $27\msun$. The $3\sigma$ lower limits on $M_2$ are less sensitive to the prior, and remain above $3\msun$ for all 12 objects.

\section{Twelve long-period BHs}
\label{sec:objects}

Twelve of the candidates pass all our tests. From here on we refer to them as BHs and designate them \oA--\oL, continuing the sequence of \citet{Mazeh2026} and \citet{El-Badry2026catalog}.\footnote{\citet{Tenachi2026} recently reported eleven BH candidates which they also name Gaia BH NN, beginning with ``BH\,27''. Eight of these are already in the \textsc{OpenOrbit} sample \citep{El-Badry2026catalog}, in most cases with different numbers. We discuss the other three in Appendix~\ref{app:othercands}.} Six come from Search~1 (the mass-function search), two from Search~2 (the nearby search), and four from Search~3 (the weak-parallax search). Tables~\ref{tab:objects} and~\ref{tab:solutions} give their identifiers and joint orbital solutions. Figures~\ref{fig:4570}--\ref{fig:4099} show how the archival data constrain each orbit and companion mass.

None of the 12 sources has an orbital, acceleration, or spectroscopic binary solution in DR4 \citep{Arenou2026, Damerdji2026}, and only \oB\ is in the \textsc{OpenOrbit} catalog. For all but \oB, the \texttt{gaia\_source} astrometric solution comes from the standard single-star solution, with {\tt ruwe} ranging from 1.09 to 2.49 (Table~\ref{tab:objects}). For \oB, DR4 instead reports a solution from the source environment analysis pipeline \citep[SEAPipe;][]{Harrison2023, Harrison2026}, due to the presence of a close neighbor. Only six of the 12 sources have ${\tt ruwe}>1.4$, a threshold that has often been adopted to identify candidate binaries \citep[e.g.][]{Kervella2022, Halbwachs2023, Castro-Ginard2024}. The lack of acceleration solutions is expected, because DR4 only includes those with $\varpi/\sigma_\varpi>20$ \citep{Arenou2026}.

The archival data detect the predicted motion of \oA--\oI\ with high significance: for each of them, the best-fitting orbit allowed by {\it Gaia} alone improves the $\chi^2$ of the archival data by $\Delta\chi^2=120$--2,196 relative to the DR4 single-star solution (Table~\ref{tab:tests}). No control star in the same field yields as large an improvement. For \oJ--\oL, the predicted displacements are only a few mas. The motion of \oK\ is detected more weakly ($\Delta\chi^2=33$, larger than for any of its 85 controls), and those of \oJ\ and \oL\ are not detected. The archival data still constrain the periods and masses by excluding orbits that predict larger displacements.

\begin{table*}[p]
\centering
\caption{Basic properties of the 12 BHs. The {\tt ruwe} values are from the standard DR4 single-star solutions (table \texttt{all\_source\_astrometry}) and are not used in our selection. We compute both reduced $\chi^2$ values from {\it Gaia} residuals alone, using the five-parameter fit and the best-fitting joint orbit (Figures~\ref{fig:4570}--\ref{fig:4099}). The last column identifies the search (Section~\ref{sec:searches}).}
\label{tab:objects}
\small
\setlength{\tabcolsep}{3.5pt}
\begin{tabular}{@{}llllcccccccl@{}}
\toprule
Name & {\it Gaia} DR4 source\_id & RA & Dec & $G$ & $G_{\rm BP}-G_{\rm RP}$ & $l$ ($^\circ$) & $b$ ($^\circ$) & {\tt ruwe} & $\chi^2_{\nu,5}$ & $\chi^2_{\nu,\rm orb}$ & Search \\
\midrule
\oA & 4570685268486095744 & 17:24:11.07 & $+$25:18:46.1 & 16.14 & 0.68 & 48.1 & $+29.6$ & 2.49 & 56.90 & 0.88 & high $f_m$ \\
\oB & 4782697464239167232 & 04:20:05.06 & $-$49:18:35.1 & 17.06 & 1.08 & 256.7 & $-44.6$ & 3.06 & 79.28 & 1.13 & high $f_m$ \\
\oC & 2283891946759932032 & 22:02:30.65 & $+$77:01:28.9 & 17.94 & 2.09 & 113.8 & $+17.2$ & 1.53 & 15.36 & 1.11 & high $f_m$ \\
\oD & 3018133201765350528 & 06:07:52.52 & $-$07:35:58.7 & 20.30 & 0.69 & 214.8 & $-13.1$ & 1.09 & 2.86 & 1.19 & nearby \\
\oE & 5717548807626661632 & 07:53:07.93 & $-$18:19:19.1 & 16.11 & 0.78 & 236.3 & $+4.7$ & 2.27 & 43.04 & 1.13 & high $f_m$ \\
\oF & 3010351889256486656 & 05:41:12.47 & $-$10:31:01.9 & 20.26 & 0.19 & 214.6 & $-20.3$ & 1.15 & 5.26 & 1.05 & nearby \\
\oG & 5614271989676116352 & 07:41:32.46 & $-$25:02:55.6 & 18.24 & 1.52 & 240.7 & $-1.0$ & 1.26 & 7.17 & 1.04 & high $f_m$ \\
\oH & 1373474607902965248 & 15:56:57.25 & $+$37:41:59.6 & 16.61 & 0.68 & 60.2 & $+49.9$ & 1.22 & 5.13 & 0.93 & high $f_m$ \\
\oI & 4360749599221880320 & 17:09:39.83 & $-$07:15:30.6 & 18.67 & 1.61 & 14.0 & $+18.8$ & 1.26 & 8.43 & 0.83 & weak parallax \\
\oJ & 1798953893815034752 & 21:33:17.56 & $+$25:55:33.3 & 17.09 & 1.11 & 76.7 & $-18.7$ & 1.28 & 7.58 & 1.21 & weak parallax \\
\oK & 1335844921954753024 & 17:24:49.72 & $+$35:17:13.2 & 15.14 & 1.06 & 59.3 & $+32.1$ & 1.62 & 16.93 & 0.79 & weak parallax \\
\oL & 4099043708473732992 & 18:55:24.47 & $-$16:49:34.2 & 17.21 & 1.01 & 18.3 & $-8.4$ & 1.52 & 15.79 & 1.07 & weak parallax \\
\bottomrule
\end{tabular}
\end{table*}

\begin{table*}[p]
\centering
\caption{Constraints from joint fits of the {\it Gaia} and archival astrometry. We report medians and 16th--84th percentiles. Uncertainties in $M_2$ include the uncertainties in $M_1$, the orbital parameters, and the parallax zeropoint. $K_1$ is the RV semiamplitude predicted from the astrometric orbit. $\chi^2_{\rm best}$ is the total $\chi^2$ of the joint {\it Gaia} + archival astrometry fit. $N$ is the number of data points included in that fit, including {\it Gaia} epochs and two coordinates per archival position.}
\label{tab:solutions}
\scriptsize
\renewcommand{\arraystretch}{1.06}
\setlength{\tabcolsep}{4pt}
\begin{tabular}{@{}lcccccc@{}}
\toprule
 & \oA & \oB & \oC & \oD & \oE & \oF \\
\midrule
Archival data & SDSS, PS1, & DECam, VIS, & PS1, ZTF & PS1, DECam, & PS1, ZTF, & PS1, DECam, \\
 & DECam, ZTF & Rubin &  & ZTF, Rubin & Rubin & ZTF, Rubin \\
 &  &  &  &  &  &  \\
{\it Gaia} scan model & --- & neighbor pull & --- & --- & --- & --- \\
$\Porb$ (d) & $7{,}260^{+266}_{-238}$ & $1{,}689^{+11}_{-13}$ & $2{,}732^{+95}_{-87}$ & $3{,}442^{+89}_{-87}$ & $5{,}346^{+1{,}820}_{-852}$ & $2{,}537^{+111}_{-104}$ \\
$\Porb$ (yr) & $19.9\pm0.7$ & $4.62^{+0.03}_{-0.04}$ & $7.48^{+0.26}_{-0.24}$ & $9.42\pm0.24$ & $14.6^{+5.0}_{-2.3}$ & $6.95^{+0.30}_{-0.28}$ \\
$e$ & $0.15\pm0.03$ & $0.85^{+0.06}_{-0.05}$ & $0.56^{+0.07}_{-0.06}$ & $0.29\pm0.06$ & $0.53^{+0.08}_{-0.06}$ & $0.42^{+0.11}_{-0.10}$ \\
$i$ ($^\circ$) & $49\pm2$ & $35^{+7}_{-8}$ & $148^{+9}_{-8}$ & $96.3\pm1.2$ & $107\pm2$ & $117.1^{+3.2}_{-3.0}$ \\
$a_0$ (mas) & $10.82^{+0.41}_{-0.40}$ & $6.50^{+0.75}_{-0.34}$ & $5.14^{+0.45}_{-0.33}$ & $53.7^{+2.7}_{-2.4}$ & $4.21^{+1.36}_{-0.69}$ & $22.2^{+2.3}_{-1.8}$ \\
$\varpi$ (mas) & $0.473\pm0.026$ & $0.938\pm0.061$ & $0.769^{+0.067}_{-0.068}$ & $6.01^{+0.46}_{-0.45}$ & $0.412\pm0.035$ & $2.39^{+0.44}_{-0.45}$ \\
$d$ (kpc) & $2.12^{+0.12}_{-0.11}$ & $1.07^{+0.07}_{-0.06}$ & $1.30^{+0.13}_{-0.10}$ & $0.167^{+0.014}_{-0.012}$ & $2.43^{+0.22}_{-0.19}$ & $0.418^{+0.096}_{-0.065}$ \\
$a_1$ (au) & $22.9^{+1.6}_{-1.5}$ & $7.0^{+0.9}_{-0.6}$ & $6.7^{+0.9}_{-0.8}$ & $8.9^{+0.8}_{-0.7}$ & $10.3^{+3.6}_{-1.9}$ & $9.4^{+2.2}_{-1.6}$ \\
$f_m$ ($M_\odot$) & $30.2^{+6.6}_{-5.3}$ & $16.0^{+7.2}_{-3.5}$ & $5.4^{+2.7}_{-1.7}$ & $8.1^{+2.4}_{-1.8}$ & $5.1^{+2.5}_{-1.5}$ & $17.2^{+15.8}_{-7.4}$ \\
$M_1$ ($M_\odot$) & $0.79^{+0.08}_{-0.04}$ & $0.58\pm0.01$ & $0.92\pm0.06$ & $0.66\pm0.07$ & $1.11^{+0.08}_{-0.10}$ & $0.50\pm0.07$ \\
$M_2$ ($M_\odot$) & $31.8^{+6.6}_{-5.3}$ & $17.2^{+7.2}_{-3.5}$ & $6.9^{+2.8}_{-1.7}$ & $9.3^{+2.4}_{-1.8}$ & $6.9^{+2.6}_{-1.6}$ & $18.1^{+15.7}_{-7.4}$ \\
$M_2$ ($2\sigma$/$3\sigma$) ($M_\odot$) & 22.2 / 18.9 & 11.2 / 9.4 & 4.0 / 3.2 & 6.1 / 5.1 & 4.1 / 3.4 & 6.9 / 4.8 \\
$K_1$ (km\,s$^{-1}$) & $26\pm2$ & $48^{+14}_{-8}$ & $17^{+5}_{-4}$ & $29\pm3$ & $23^{+3}_{-2}$ & $40^{+12}_{-8}$ \\
$v_\perp$ (km\,s$^{-1}$) & $154^{+9}_{-8}$ & $290^{+20}_{-18}$ & $22\pm2$ & $18.2^{+1.6}_{-1.4}$ & $41^{+5}_{-4}$ & $2.5^{+1.1}_{-0.9}$ \\
$\chi^2_{\rm best}$ ($N$) & 230 (234) & 113 (213) & 174 (151) & 158 (154) & 154 (155) & 126 (145) \\
\midrule
 & \oG & \oH & \oI & \oJ & \oK & \oL \\
\midrule
Archival data & PS1, VPHAS+, & SDSS, PS1, & PS1, DECam, & SDSS, PS1, & SDSS, PS1, & PS1, ZTF \\
 & DECam, ZTF, & ZTF & ZTF & DECam, ZTF & ZTF &  \\
 & Rubin &  &  &  &  &  \\
{\it Gaia} scan model & --- & --- & --- & --- & --- & --- \\
$\Porb$ (d) & $3{,}969^{+201}_{-161}$ & $9{,}659^{+4{,}603}_{-2{,}162}$ & $4{,}828^{+1{,}895}_{-622}$ & $2{,}249^{+224}_{-162}$ & $4{,}396^{+570}_{-655}$ & $1{,}643^{+75}_{-68}$ \\
$\Porb$ (yr) & $10.87^{+0.55}_{-0.44}$ & $26.4^{+12.6}_{-5.9}$ & $13.22^{+5.19}_{-1.70}$ & $6.16^{+0.61}_{-0.44}$ & $12.04^{+1.56}_{-1.79}$ & $4.50^{+0.20}_{-0.19}$ \\
$e$ & $0.48\pm0.04$ & $0.81\pm0.05$ & $0.61^{+0.10}_{-0.08}$ & $0.30^{+0.16}_{-0.18}$ & $0.24\pm0.09$ & $0.85^{+0.09}_{-0.11}$ \\
$i$ ($^\circ$) & $52\pm3$ & $39^{+7}_{-9}$ & $92.2\pm2.5$ & $46^{+8}_{-10}$ & $147^{+9}_{-8}$ & $139^{+12}_{-17}$ \\
$a_0$ (mas) & $6.08^{+0.47}_{-0.41}$ & $4.81^{+1.27}_{-0.76}$ & $9.52^{+2.84}_{-0.96}$ & $1.18^{+0.15}_{-0.12}$ & $1.55^{+0.23}_{-0.24}$ & $2.44^{+1.47}_{-0.44}$ \\
$\varpi$ (mas) & $0.503^{+0.090}_{-0.088}$ & $0.244\pm0.032$ & $0.518^{+0.081}_{-0.079}$ & $0.108^{+0.030}_{-0.023}$ & $0.109^{+0.013}_{-0.012}$ & $0.265^{+0.050}_{-0.032}$ \\
$d$ (kpc) & $1.99^{+0.42}_{-0.30}$ & $4.09^{+0.62}_{-0.48}$ & $1.93^{+0.35}_{-0.26}$ & $9.28^{+2.56}_{-2.00}$ & $9.15^{+1.15}_{-0.97}$ & $3.77^{+0.52}_{-0.60}$ \\
$a_1$ (au) & $12.1^{+2.8}_{-2.0}$ & $20.0^{+6.3}_{-4.1}$ & $19.1^{+6.5}_{-3.6}$ & $11.0^{+3.4}_{-2.5}$ & $14.2^{+2.8}_{-2.5}$ & $9.3^{+5.6}_{-2.1}$ \\
$f_m$ ($M_\odot$) & $15.1^{+12.7}_{-6.2}$ & $10.7^{+7.6}_{-4.1}$ & $36.9^{+25.4}_{-13.9}$ & $34.8^{+41.6}_{-18.4}$ & $19.4^{+11.0}_{-6.7}$ & $39.8^{+120.5}_{-21.4}$ \\
$M_1$ ($M_\odot$) & $0.77^{+0.10}_{-0.06}$ & $0.84^{+0.13}_{-0.05}$ & $0.64^{+0.07}_{-0.04}$ & $0.81\pm0.04$ & $0.83\pm0.03$ & $0.81\pm0.04$ \\
$M_2$ ($M_\odot$) & $16.5^{+12.8}_{-6.2}$ & $12.2^{+7.7}_{-4.2}$ & $38.1^{+25.5}_{-13.9}$ & $36.4^{+41.7}_{-18.4}$ & $21.0^{+11.0}_{-6.7}$ & $41.4^{+120.5}_{-21.5}$ \\
$M_2$ ($2\sigma$/$3\sigma$) ($M_\odot$) & 6.8 / 4.9 & 5.5 / 3.9 & 15.7 / 10.6 & 9.8 / 6.4 & 10.2 / 7.5 & 10.7 / 6.2 \\
$K_1$ (km\,s$^{-1}$) & $30^{+7}_{-5}$ & $23^{+9}_{-7}$ & $52^{+10}_{-8}$ & $39^{+15}_{-11}$ & $20\pm5$ & $70^{+181}_{-33}$ \\
$v_\perp$ (km\,s$^{-1}$) & $22^{+5}_{-3}$ & $88^{+14}_{-10}$ & $435^{+79}_{-60}$ & $211^{+59}_{-45}$ & $70^{+10}_{-8}$ & $213^{+30}_{-34}$ \\
$\chi^2_{\rm best}$ ($N$) & 207 (247) & 175 (182) & 112 (134) & 224 (191) & 135 (177) & 94 (127) \\
\bottomrule
\end{tabular}
\end{table*}

\begin{table*}[tp]
\centering
\caption{Companion mass constraints and predicted RV changes.  For the archival data, we give the improvement in $\chi^2$ for the best orbit allowed by {\it Gaia} alone relative to the DR4 single-star solution, and the fraction of controls with at least as large an improvement. $\Delta\chi^2_{Gaia}$ is the increase in the $\chi^2$ of the {\it Gaia} data from the best {\it Gaia}-only fit to the best joint fit (Appendix~\ref{app:detection}). The range of $3\sigma$ lower limits on $M_2$ comes from omitting one survey at a time in the fits (Table~\ref{tab:archive}). We give joint-fit constraints on $M_2$ for two different priors: our adopted prior, which is flat in $1/\Porb$, and an alternative prior, which is flat in $\log\Porb$ and $\log M_2$ and assumes isotropic orbital orientations (Section~\ref{sec:jointmodel}). The last column gives the absolute predicted RV change of the luminous star between 2027 January 1 and 2029 January 1 (median and central 68\% interval).}
\label{tab:tests}
\scriptsize
\setlength{\tabcolsep}{2.8pt}
\begin{tabular}{@{}lrrrcrcrrrrrrc@{}}
\toprule
 & & & & & & & & & \multicolumn{4}{c}{Joint-fit $M_2$ ($M_\odot$) for two priors} & \\
\cmidrule(lr){10-13}
 & \multicolumn{2}{c}{{\it Gaia}-only $M_2$ ($M_\odot$)} & \multicolumn{3}{c}{Archival motion} & Omit one survey & \multicolumn{2}{c}{$\Delta\chi^2$ at fixed $M_2$} & \multicolumn{2}{c}{Flat in $1/\Porb$} & \multicolumn{2}{c}{Flat in $\log\Porb$} & $|\Delta v_{\rm RV}|$ \\
\cmidrule(lr){2-3}\cmidrule(lr){4-6}\cmidrule(lr){7-7}\cmidrule(lr){8-9}\cmidrule(lr){10-11}\cmidrule(lr){12-13}
Object & Median & $3\sigma$ limit & $\Delta\chi^2$ & Controls & $\Delta\chi^2_{Gaia}$ & $3\sigma$ limit ($M_\odot$) & $1.4\msun$ & $3\msun$ & Median & $3\sigma$ limit & Median & $3\sigma$ limit & (km\,s$^{-1}$) \\
\midrule
\oA & 46.3 & 4.60 & 2{,}196 & 0/106 & 3.3 & 16.37--21.40 & 733.0 & 314.0 & 31.8 & 18.9 & 31.7 & 18.9 & 2.5 (1.0--3.9) \\
\oB & 20.8 & 10.10 & 120 & 0/111 & 3.4 & 9.20--10.18 & 316.2 & 118.0 & 17.2 & 9.4 & 16.8 & 9.5 & 10.3 (6.2--18.2) \\
\oC & 12.2 & 2.36 & 144 & 0/157 & 2.5 & 2.92--3.84 & 60.8 & 10.5 & 6.9 & 3.2 & 7.0 & 3.2 & 13.7 (4.1--28.3) \\
\oD & 189 & 0.39 & 1{,}255 & 0/302 & 8.0 & 4.60--5.32 & 130.9 & 35.0 & 9.3 & 5.1 & 9.2 & 5.0 & 19.7 (17.9--21.9) \\
\oE & 5.4 & 2.65 & 140 & 0/300 & 1.4 & 3.14--3.48 & 91.4 & 13.7 & 6.9 & 3.4 & 7.1 & 3.4 & 9.5 (3.8--19.8) \\
\oF & 816 & 0.64 & 495 & 0/231 & 0.9 & 3.04--5.03 & 48.1 & 17.5 & 18.1 & 4.8 & 17.1 & 4.7 & 70.2 (55.2--88.3) \\
\oG & 13.6 & 2.46 & 360 & 0/305 & 1.2 & 4.07--5.08 & 64.8 & 21.1 & 16.5 & 4.9 & 16.3 & 4.8 & 31.2 (21.9--42.1) \\
\oH & 15.0 & 2.61 & 214 & 0/70 & 1.4 & 2.83--4.18 & 51.0 & 12.9 & 12.2 & 3.9 & 10.1 & 3.6 & 1.6 (0.8--2.8) \\
\oI & 27.5 & 5.66 & 314 & 0/383 & 0.9 & 9.60--11.10 & 62.7 & 25.2 & 38.1 & 10.6 & 38.1 & 10.6 & 21.1 (7.8--92.8) \\
\oJ & 2{,}888 & 9.86 & 2.9 & 48/274 & 1.3 & 6.28--7.26 & 36.4 & 13.6 & 36.4 & 6.4 & 33.9 & 6.4 & 41.5 (14.2--71.7) \\
\oK & 18.0 & 5.83 & 33 & 0/85 & 2.0 & 6.62--7.39 & 121.8 & 39.6 & 21.0 & 7.5 & 21.6 & 8.0 & 14.8 (5.2--24.5) \\
\oL & 56.0 & 6.81 & 6.4 & 38/300 & 0.9 & 6.25--6.64 & 53.9 & 19.2 & 41.4 & 6.2 & 27.0 & 5.9 & 33.5 (11.0--84.0) \\
\bottomrule
\end{tabular}
\end{table*}

We begin with the BHs from Searches~1 and~2. We estimate the masses $M_1$ of the six main-sequence and turnoff stars by fitting MIST isochrones \citep{Dotter2016,Choi2016} to {\it Gaia} $G$, $G_{\rm BP}$, $G_{\rm RP}$, and 2MASS $JHK_s$ photometry. We take the parallax prior from the joint astrometric fit and, north of $\delta=-30^\circ$, the reddening prior from Bayestar19 scaled by 0.884 \citep{Green2019}. We use a Gaussian prior on [M/H], centered on the mean of the estimates from the {\it Gaia} XP spectra by \citet{Andrae2023} and DR4 GSP-Phot (\texttt{ap\_xp} table, \citealt{Creevey2026}), which uses the DR4 XP spectra \citep{DeAngeli2026}. Its standard deviation is the larger of half the difference between them and 0.3\,dex. \oC\ and \oG\ only have GSP-Phot estimates. For \oB, both estimates are inconsistent with the star's luminosity and velocity, so we adopt a flat prior (Section~\ref{sec:4782}). These fits also yield $T_{\rm eff}$, constrained mainly by the dereddened colors, and $\log g$, constrained mainly by the luminosity.

\orbitA\orbitB\orbitC\orbitD

\subsection{\oA, a metal-poor turnoff star}
\label{sec:4570}

\oA\ ($G=16.14$; Figure~\ref{fig:4570}) is an F star near the main-sequence turnoff at $d = 2.1$\,kpc ($T_{\rm eff}=6{,}350\pm90$\,K, $\log g=4.39^{+0.07}_{-0.05}$). Its height above the plane (1.0\,kpc) and tangential velocity ($\simeq154$\,km\,s$^{-1}$) suggest halo or thick-disk membership. The estimates from its XP spectra, [M/H]$=-2.65$ \citep{Andrae2023} and $-1.63$ (GSP-Phot), differ but are both low. The fit yields [M/H]$=-1.31^{+0.40}_{-0.39}$ and $M_1=0.79^{+0.08}_{-0.04}\msun$.

With {\it Gaia} data alone, the central 68\% period interval spans 11--32\,yr and the companion mass is poorly constrained. Adding astrometry from SDSS, PS1, DECam, and ZTF spanning 26 years yields a well-constrained orbit with $\Porb=19.9\pm0.7$\,yr, $e=0.15\pm0.03$, and $M_2=31.8^{+6.6}_{-5.3}\msun$ (Figure~\ref{fig:4570}). The $3\sigma$ lower limit on $M_2$ remains above $16\msun$ when we omit any one survey. The luminous star falls below the main sequence at the best-fit distance, most likely a consequence of low metallicity. The system is reminiscent of BH\,3 \citep{GaiaCollaboration2024}, which contains a similarly massive BH and a slightly more evolved luminous star, with a somewhat shorter orbital period. Although $K_1\simeq26$\,km\,s$^{-1}$, Figure~\ref{fig:4570} shows only slow predicted RV change over the next several years, because the next periastron passage is near 2037.

At periastron, the star and BH are separated by $\approx 19$\,au, which is large enough to accommodate a red supergiant even at its maximum radial extent. \oA\ may thus be the first clean example of a BH+star binary that could have formed through isolated binary evolution without any interaction between the BH progenitor and companion \citep[e.g.][]{Breivik2017, Chawla2022}.

\subsection{\oB, a triple system in the halo}
\label{sec:4782}

\oB\ ($G=17.06$, Figure~\ref{fig:4782}) is a K dwarf ($T_{\rm eff}=5{,}060\pm50$\,K, $\log g=4.80\pm0.02$) at $d=1.07$\,kpc, 0.75\,kpc below the Galactic plane. With $v_\perp=290^{+20}_{-18}$\,km\,s$^{-1}$, it is almost certainly a halo star. At the astrometric distance, \oB\ falls about a magnitude below the local main sequence. Its low luminosity and high velocity suggest a lower metallicity than inferred from the BP/RP spectra by \citet{Andrae2023} ([M/H]$=-0.40$) and DR4 GSP-Phot ($-0.51$). We therefore adopt a flat prior on [M/H] from $-2.5$ to 0. We infer [M/H]$\approx-2.0$ and $M_1=0.58\pm0.01\msun$.

{\it Gaia} observed a full orbit of \oB, constraining the period to within 3\% and setting a $3\sigma$ lower limit of $10\msun$ on $M_2$. The \textsc{OpenOrbit} catalog lists \oB\ with the high-$\chi^2$ flag ($\chi^2_\nu=1.65$), which excluded it from the BH search of \citet{El-Badry2026catalog}. A second {\it Gaia} source, {\it Gaia} DR4 4782697464239167104 with magnitude $G=20.7$, is only $0\farcs35$ from the primary. Astrometric perturbations due to this source are likely responsible for the high $\chi^2$ of \oB\ in the \textsc{OpenOrbit} catalog. A detailed analysis by Shahaf et al.\ (in prep.) shows that this source is a gravitationally bound, comoving tertiary.

Fortunately, \oB\ is in the {\it Euclid} Deep Field South (EDF-S), which is also one of the Deep Drilling Fields of Rubin's LSST survey. Multiple images from both surveys provide precise astrometry in 2024--2026, and the {\it Euclid} VIS images constrain the location of the tertiary independently of the {\it Gaia} data  (Figure~\ref{fig:stamps4782}). Even before correcting for perturbations from the tertiary, the orbital signal is much stronger than spurious signals present in other marginally resolved pairs (Appendix~\ref{app:4782}). The tertiary adds astrometric noise if left uncorrected, but it does not qualitatively change the inferred orbit.

Archival astrometry from DECam, {\it Euclid}, and Rubin detects the motion predicted by the {\it Gaia}-only orbit ($\Delta\chi^2=120$; Table~\ref{tab:tests}). Including archival astrometry increases the best-fit period from $1{,}594^{+50}_{-42}$\,d to $1{,}689^{+11}_{-13}$\,d (Figure~\ref{fig:4782}). The joint fit yields $e=0.85^{+0.06}_{-0.05}$ and $M_2=17.2^{+7.2}_{-3.5}\msun$. The $3\sigma$ lower limit on $M_2$ exceeds $9\msun$ even when any archival survey is omitted.

Rubin detected the star's rapid motion near periastron in late 2025, when the separation between the K dwarf and the BH was only $\sim 1$\,au. The joint best-fit orbit predicts most of the RV variation ($K_1=48^{+14}_{-8}$\,km\,s$^{-1}$) to occur within a few months of periastron. The next passage, near 2030.5, produces a sharp spike in the predicted RV curve in Figure~\ref{fig:4782}.

At the tertiary's projected separation of $\approx380$\,au, the escape speed from the inner binary is only $\approx9$\,km\,s$^{-1}$. If the tertiary was already bound when the BH formed, the BH must thus have received a weak natal kick, as has been inferred for the triple V404~Cyg \citep{Burdge2024, Shariat2025}. The tertiary may also have excited the high eccentricity of the inner orbit through eccentric Kozai-Lidov oscillations \citep{Naoz2016}.

\subsection{\oC, a reddened G dwarf}
\label{sec:2283}

\oC\ ($G=17.94$, Figure~\ref{fig:2283}) is a G dwarf at $d=1.3$\,kpc. The source is red ($G_{\rm BP}-G_{\rm RP}=2.09$), largely due to extinction. Correcting for $E(B-V)=0.89\pm0.06$ places it near the main sequence at $(G_{\rm BP}-G_{\rm RP})_0=0.89$. We find $T_{\rm eff}=5{,}440\pm220$\,K, $\log g=4.55\pm0.04$, [M/H]$=+0.04\pm0.23$, and $M_1=0.92\pm0.06\msun$. The source's tangential velocity ($22\pm2$\,km\,s$^{-1}$) and height above the plane (0.39\,kpc) are typical of a thin-disk orbit.

With {\it Gaia} data alone, the central 68\% period interval spans 6.7--18.4\,yr. Adding astrometry from PS1 and ZTF constrains the period to within 4\%. We find $\Porb=7.48^{+0.26}_{-0.24}$\,yr, $e=0.56^{+0.07}_{-0.06}$, and $M_2=6.9^{+2.8}_{-1.7}\msun$. The next periastron passage is expected at $2027.6\pm0.3$. Figure~\ref{fig:2283} shows that the star's RV is predicted to vary by $\approx 20\,{\rm km\,s^{-1}}$ during 2027. Multi-epoch RVs during this period will tighten constraints further.

\subsection{\oD, a cool white dwarf at 167\,pc}
\label{sec:3018}

\oD\ ($G=20.30$, Figure~\ref{fig:3018}) is a cool WD at a distance of only $167^{+14}_{-12}$\,pc. This makes it the second-nearest known BH, after BH\,27. The source falls near the middle of the WD cooling sequence ($M_G\simeq14.2$). We fit its {\it Gaia} $G$, $G_{\rm BP}$, $G_{\rm RP}$, PS1 $grizy$, and VHS $J$ photometry (Appendix~\ref{app:wdphot}) with La Plata hydrogen-atmosphere WD models \citep{Althaus2013,Camisassa2016,Camisassa2019}. We infer $T_{\rm eff}=6{,}080\pm120$\,K and $M_1=0.66\pm0.07\msun$, corresponding to a cooling age of $\approx 3$\,Gyr. The parallax uncertainty dominates the uncertainty in $M_1$. Neglecting possible effects of binary evolution, this implies a progenitor mass of $2$--$4\msun$ \citep{El-Badry2018}.

With {\it Gaia} data alone, the orbital period and companion mass are both poorly constrained. However, combining archival astrometry spanning 16 years with the DR4 data, we find a nearly edge-on orbit with $\Porb=9.42\pm0.24$\,yr, $e=0.29\pm0.06$, and $i=96.3\pm1.2^\circ$ (Figure~\ref{fig:3018}). With $a_0=53.7^{+2.7}_{-2.4}$\,mas, \oD\ has the largest angular orbit in our sample. We infer $M_2=9.3^{+2.4}_{-1.8}\msun$. The $3\sigma$ lower limit on $M_2$ is $5.1\msun$, and it remains above $4.5\msun$ when we omit any one survey.

The best-fit orbit predicts an RV change of $20\pm2$\,km\,s$^{-1}$ over the next two years (Figure~\ref{fig:3018}). However, given the faintness and uncertain spectral type of the WD, precise RV measurements are likely to be challenging, and continued astrometric monitoring (including from Rubin) may be most valuable.

\orbitE\orbitF\orbitG\orbitH

\subsection{\oE, an F star in the Galactic disk}
\label{sec:5717}

\oE\ ($G=16.11$, Figure~\ref{fig:5717}) is a main-sequence F star at $d=2.43$\,kpc, close to the Galactic plane ($b=+4.7^\circ$). It has nearly the same intrinsic color as \oA\ but is about half a magnitude brighter, suggesting a higher metallicity. The XP spectra yield [M/H]$=-0.29$ \citep{Andrae2023} and $-0.62$ (GSP-Phot). We infer $T_{\rm eff}=6{,}340^{+120}_{-140}$\,K, [M/H]$=-0.21^{+0.21}_{-0.27}$, and $M_1=1.11^{+0.08}_{-0.10}\msun$.

The {\it Gaia} data favor a period near 7\,yr. Adding PS1, ZTF, and Rubin astrometry favors a period nearly twice as long (Figure~\ref{fig:5717}). The companion mass is relatively insensitive to the period. We find $\Porb=14.6^{+5.0}_{-2.3}$\,yr, $e=0.53^{+0.08}_{-0.06}$, and $M_2=6.9^{+2.6}_{-1.6}\msun$. The $3\sigma$ lower limit on $M_2$ is $2.7\msun$ without the archival surveys. We predict a gradual RV change, with a median of 10\,km\,s$^{-1}$ in the next two years (Figure~\ref{fig:5717}).

\subsection{\oF, a blue white dwarf at 420\,pc}
\label{sec:3010}

\oF\ ($G=20.26$, Figure~\ref{fig:3010}) is nearly as faint as \oD\ but bluer ($G_{\rm BP}-G_{\rm RP}=0.19$) and more distant ($d=418^{+96}_{-65}$\,pc). Using the same photometric fitting method as for \oD\ (Section~\ref{sec:3018}), we infer $T_{\rm eff}=10{,}900^{+2{,}500}_{-1{,}800}$\,K and $M_1=0.50\pm0.07\msun$, corresponding to a cooling age of $\approx 0.5$\,Gyr. Neglecting possible effects of binary evolution, this suggests a progenitor mass of $\lesssim 2\msun$ \citep{El-Badry2018}.

With {\it Gaia} data alone, the orbital period and companion mass are both poorly constrained. Adding astrometry from PS1, DECam, ZTF, and Rubin, we find $\Porb=6.95^{+0.30}_{-0.28}$\,yr, $e=0.42^{+0.11}_{-0.10}$, and $M_2=18^{+16}_{-7}\msun$ (Figure~\ref{fig:3010}). The long tail toward high masses reflects in part the uncertainty in the parallax, $\varpi=2.39^{+0.44}_{-0.45}$\,mas. The $3\sigma$ lower limit on $M_2$ is $4.8\msun$. It ranges from 4.0 to $5.0\msun$ when we omit any one survey other than DECam, and falls to $3.0\msun$ without DECam.

The next periastron passage is expected at $2028.1\pm0.4$. As a result, \oF\ has the largest predicted RV change in our sample over the next two years, $70^{+18}_{-15}$\,km\,s$^{-1}$ (Figure~\ref{fig:3010}). This makes it a potentially promising target for RV monitoring, although only a few spectrographs in the world currently have the resolution and throughput required to measure useful RVs for the source. To our knowledge, no archival spectra exist.

\subsection{\oG, a K dwarf in the Galactic plane}
\label{sec:5614}

\oG\ ($G=18.24$, Figure~\ref{fig:5614}) is a K dwarf at $d=2.0$\,kpc, close to the Galactic plane ($b=-1.0^\circ$). Its tangential velocity ($22^{+5}_{-3}$\,km\,s$^{-1}$) is typical of a thin-disk orbit. With $E(B-V)=0.04^{+0.21}_{-0.03}$ from the 3D dust map, we infer $T_{\rm eff}=4{,}340^{+480}_{-80}$\,K, $\log g=4.61\pm0.04$, and $M_1=0.77^{+0.10}_{-0.06}\msun$. The extinction is uncertain because the line of sight reaches the edge of a dust cloud near the distance of the star. However, adopting the higher GSP-Phot temperature of 4,660\,K, which implies $E(B-V)=0.17\pm0.09$, yields essentially the same $M_1$.

With {\it Gaia} data alone, the central 68\% period interval spans 6.8--16.0\,yr. Fortunately, archival images detect the star's motion on both sides of the DR4 observing window. \oG\ lies northwest of its single-star track in PS1 and VPHAS+ images taken before 2014, and on the opposite side of the track in the most recent DECam and Rubin images (Figure~\ref{fig:5614}). The joint fit yields $\Porb=10.87^{+0.55}_{-0.44}$\,yr, $e=0.48\pm0.04$, and $M_2=16.5^{+12.8}_{-6.2}\msun$. The $3\sigma$ lower limit on $M_2$ is $4.9\msun$, and it falls to $4.1\msun$ when we omit Rubin. The parallax uncertainty dominates the uncertainty in $M_2$.

The fit implies that the star likely passed periastron near $2026.2^{+0.6}_{-0.5}$, and the joint fit predicts its RV to change by $\approx 30$\,km\,s$^{-1}$ over the next two years (Figure~\ref{fig:5614}). Measuring the RV semiamplitude, which we predict to be $K_1=30^{+7}_{-5}$\,km\,s$^{-1}$, would constrain the distance and companion mass independently of the parallax.

\subsection{\oH, a metal-poor turnoff star far above the plane}
\label{sec:1373}

\oH\ ($G=16.61$, Figure~\ref{fig:1373}) is a turnoff star at $d=4.1$\,kpc. Its height above the plane (3.1\,kpc) and tangential velocity ($\simeq88$\,km\,s$^{-1}$) suggest it is a member of the halo or thick disk. The source has nearly the same intrinsic color as \oA\ but is about a magnitude more luminous, suggesting that it is slightly more evolved. The estimates from its XP spectra, [M/H]$=-2.77$ \citep{Andrae2023} and $-1.40$ (GSP-Phot), are both low, and the SDSS $u-g$ color implies an intermediate value of $-1.6$ \citep{Ivezic2008}. We infer $T_{\rm eff}=6{,}190\pm90$\,K, $\log g=4.0\pm0.2$, and $M_1=0.84^{+0.13}_{-0.05}\msun$, with an age of $\approx 11$\,Gyr.

With {\it Gaia} data alone, the central 68\% period interval spans 8--22\,yr, and very large companion masses are allowed. Adding astrometry from SDSS, PS1, and ZTF spanning 23 years favors a longer, eccentric orbit with $\Porb=26.4^{+12.6}_{-5.9}$\,yr, $e=0.81\pm0.05$, and $M_2=12.2^{+7.7}_{-4.2}\msun$ (Figure~\ref{fig:1373}). As for \oG, the parallax uncertainty dominates the uncertainty in $M_2$. ZTF provides the only astrometry after the DR4 observing window; the $3\sigma$ lower limit on $M_2$ falls from 3.9 to $2.8\msun$ when it is omitted.

Most of the RV variation occurs near periastron, which the star passed in 2019.\footnote{The next passage is expected around 2046, with a $1\sigma$ range of 2040--2059. Our follow-up priorities may change by then.} Despite $K_1\simeq23$\,km\,s$^{-1}$, the predicted RV change over the next two years is only $\approx 2$\,km\,s$^{-1}$ (Figure~\ref{fig:1373}).

\orbitI\orbitJ\orbitK\orbitL

\subsection{Weak parallaxes and photometric distance priors}
\label{sec:photdist}

For the four BHs from Search~3, the weak-parallax search (Section~\ref{sec:weak}), the astrometry only sets a lower limit on the distance and companion mass. To obtain plausible estimates of $M_2$ for these sources, we add a photometric distance prior based on the spectral energy distribution and metallicity of the luminous star. This constraint is important because $f_m\propto\varpi^{-3}$ for a fixed orbit, so $f_m$ diverges in the limit of $\varpi\to 0$.

We use empirical calibrations from globular clusters to estimate $M_G$ from each star's intrinsic $G_{\rm BP}-G_{\rm RP}$ color and metallicity (Figure~\ref{fig:distcal}, Appendix~\ref{app:weak}). Comparing $M_G$ with the dereddened apparent $G$ magnitude then yields a parallax prior that accounts for uncertainties in reddening and metallicity. These priors are useful mainly because they exclude very small parallaxes and correspondingly enormous mass functions. Table~\ref{tab:distprior} shows how the prior changes the inferred parallaxes. The prior primarily affects $M_2$ and has little effect on the orbital periods. Multi-epoch RV follow-up in the coming years will make it possible to directly measure distances to these objects by comparing the physical scale of the orbits implied by RVs to the angular scale measured with astrometry \citep[e.g.][]{El-Badry2026_zeropoint}. On a shorter timescale, metallicities from high-resolution spectroscopy will tighten the photometric distance priors.

\begin{summarytable}
\centering
\caption{Parallaxes (mas) for the BHs from the weak-parallax sample. We compare the photometric prior, the joint astrometric fit before applying it, and the adopted posterior. Intervals enclose the central 68\%.}
\label{tab:distprior}
\footnotesize
\setlength{\tabcolsep}{3pt}
\begin{tabular}{@{}lccc@{}}
\toprule
 & Photometry & Astrometry & Combined \\
\midrule
\oI & $0.545^{+0.101}_{-0.092}$ & $0.436\pm0.165$ & $0.518^{+0.081}_{-0.079}$ \\
\oJ & $0.118^{+0.037}_{-0.029}$ & $0.086\pm0.052$ & $0.108^{+0.030}_{-0.023}$ \\
\oK & $0.107^{+0.021}_{-0.018}$ & $0.112\pm0.016$ & $0.109^{+0.013}_{-0.012}$ \\
\oL & $0.293^{+0.118}_{-0.054}$ & $0.254^{+0.074}_{-0.073}$ & $0.265^{+0.050}_{-0.032}$ \\
\bottomrule
\end{tabular}
\end{summarytable}

\subsubsection{\oI, a halo K dwarf}
\label{sec:4360}

\oI\ ($G=18.67$, Figure~\ref{fig:4360}) is a K dwarf at $d=1.9$\,kpc. It has the largest tangential velocity in our sample, $435^{+79}_{-60}$\,km\,s$^{-1}$, and is almost certainly a halo star on a retrograde orbit. At the adopted distance, it falls below the main sequence, as expected for a metal-poor star. Comparing its luminosity to MIST models, we infer $M_1=0.64^{+0.07}_{-0.04}\msun$.

With {\it Gaia} data alone, the central 68\% period interval spans 5.5--12.3\,yr. Adding astrometry from PS1, DECam, and ZTF -- as well as the photometric distance prior -- favors a longer, nearly edge-on orbit with $\Porb=13.2^{+5.2}_{-1.7}$\,yr, $e=0.61^{+0.10}_{-0.08}$, $i=92\fdg2\pm2\fdg5$, and $M_2=38^{+26}_{-14}\msun$ (Figure~\ref{fig:4360}). The $3\sigma$ lower limit on $M_2$ remains above $9\msun$ even when we omit any one survey. The inferred mass depends on the assumed luminosity of the K dwarf, and hence on its metallicity, which spectroscopy will constrain.

Despite the large predicted RV semiamplitude ($K_1=52^{+10}_{-8}$\,km\,s$^{-1}$), the timing of the next periastron passage is uncertain. This leads to a wide range of predicted RV curves over the next several years (Figure~\ref{fig:4360}).

\subsubsection{\oJ, a giant below the Galactic plane}
\label{sec:1798}

\oJ\ ($G=17.09$, Figure~\ref{fig:1798}) is a red giant at $d=9.3^{+2.6}_{-2.0}$\,kpc, about 3\,kpc below the Galactic plane. Its low metallicity ($\mathrm{[Fe/H]}=-1.56\pm0.25$, Appendix~\ref{app:weak}) and high tangential velocity ($211^{+59}_{-45}$\,km\,s$^{-1}$) suggest halo membership. We infer $M_1=0.81\pm0.04\msun$ from MIST models with ages $\gtrsim10$\,Gyr. The astrometric parallax has a low significance, so the distance is constrained mainly by the photometric prior (Table~\ref{tab:distprior}).

With {\it Gaia} data alone, the central 68\% period interval spans 8.5--31\,yr. Many of the allowed orbits predict large displacements in the SDSS and PS1 images, but the observed positions remain close to the single-star track (Figure~\ref{fig:1798}). Including the archival astrometry yields a shorter period, with $\Porb=6.16^{+0.61}_{-0.44}$\,yr, $e=0.30^{+0.16}_{-0.18}$, and $M_2=36^{+42}_{-18}\msun$. The broad range of allowed companion masses largely reflects the uncertain distance, but the $3\sigma$ lower limit on $M_2$ remains above $6\msun$ when we omit any one survey. We predict a large RV change over the next two years (median 41\,km\,s$^{-1}$), which offers an independent test of the orbit.

\subsubsection{\oK, a very metal-poor giant}
\label{sec:1335}

\oK\ ($G=15.14$, Figure~\ref{fig:1335}) is the brightest star in our sample. It is a red giant at nearly the same distance as \oJ\ ($d=9.1^{+1.2}_{-1.0}$\,kpc) but almost two magnitudes more luminous, about 5\,kpc above the Galactic plane. The XP spectra suggest a very low metallicity ($\mathrm{[Fe/H]}=-2.50\pm0.34$, Appendix~\ref{app:weak}), and the mean DR4 RV of $-188.0\pm6.2$\,km\,s$^{-1}$ is also consistent with halo membership. Using the same models as for \oJ, we infer $M_1=0.83\pm0.03\msun$. The astrometric parallax agrees closely with the photometric estimate (Table~\ref{tab:distprior}).

\oK\ was recently discovered by \citet{Mouzykantskii2026} using {\it Gaia} data alone.\footnote{\citet{Mouzykantskii2026} give the source the nickname ``Titanosaurus'' but in most cases refer to it as ``1335'', the first four digits of its source ID. We like Titanosaurus but suggest \oK\ for official recordkeeping,  as we may find more Gaia BHs than there are available dinosaur names.} We retain the object in our sample since the ground-based data add constraints. \citet{Mouzykantskii2026} inferred $\Porb=9.7^{+6.2}_{-2.2}$\,yr and $M_2=27^{+57}_{-14}\msun$, consistent with our constraints. Their metallicity estimate, $\mathrm{[Fe/H]}=-3.0\pm0.3$, is also consistent with ours. They note that the metallicity and Galactic orbit of \oK\ resemble those of the LMS-1/Wukong debris, but conclude that it is not a member of the LMS-1 stream. With {\it Gaia} data alone, we find a median period of 8.4\,yr. Adding astrometry from SDSS, PS1, and ZTF favors a somewhat longer period. We find $\Porb=12.0^{+1.6}_{-1.8}$\,yr, $e=0.24\pm0.09$, and $M_2=21.0^{+11.0}_{-6.7}\msun$ (Figure~\ref{fig:1335}). The $3\sigma$ lower limit on $M_2$ remains above $6\msun$ when we omit any one survey.

DR4 does not report epoch RVs for \oK, and the source's RVS spectra have too low a signal-to-noise ratio to yield reliable constraints. We predict a median RV change of 15\,km\,s$^{-1}$ over the next two years (Figure~\ref{fig:1335}).

\subsubsection{\oL, a turnoff star in an eccentric orbit}
\label{sec:4099}

\oL\ ($G=17.21$, Figure~\ref{fig:4099}) lies near the main-sequence turnoff at $d=3.8^{+0.5}_{-0.6}$\,kpc. Its tangential velocity ($213^{+30}_{-34}$\,km\,s$^{-1}$) again suggests a halo orbit. Its intrinsic color, $(G_{\rm BP}-G_{\rm RP})_0=0.74$, allows solutions on either side of the turnoff (Figure~\ref{fig:distcal}), which contributes to the uncertainty in its distance. Comparing its luminosity to MIST models, we infer $M_1=0.81\pm0.04\msun$.

With {\it Gaia} data alone, the period is constrained to $4.8^{+0.6}_{-0.4}$\,yr. Nevertheless, \oL\ is not in the \textsc{OpenOrbit} catalog, because its best-fit eccentricity there is at the edge of the search range ($e=0.99$) and its parallax significance ($\varpi_{\rm fit}/\sigma_\varpi=2.4$) falls below the catalog's threshold of 5. Adding astrometry from PS1 and ZTF narrows the period to $4.50^{+0.20}_{-0.19}$\,yr. The joint fit favors a highly eccentric orbit ($e=0.85^{+0.09}_{-0.11}$) and yields $M_2=41^{+121}_{-21}\msun$, with a long tail toward high masses that is sensitive to the priors (Table~\ref{tab:tests}). The $3\sigma$ lower limit on $M_2$ remains above $6\msun$ when we omit any one archival survey. However, the mass constraint depends on five {\it Gaia} transits, obtained in three visits bracketing periastron in 2016. These transits fall outside the window excluded in the periastron test of Section~\ref{sec:dr4search}.

There appears to be no problem with the source's epoch astrometry, so we regard it as a relatively robust BH candidate. However, current constraints on the BH's mass are weak, and the archival astrometry does not independently detect the orbital motion, so RV follow-up is important. The next periastron passage is predicted in late 2029, when the best-fit orbit predicts a rapid change in RV (Figure~\ref{fig:4099}). RVs measured near this time will test the high eccentricity and tighten constraints on the companion mass.

\section{Discussion}
\label{sec:discussion}

\subsection{Nature of the companions}
\label{sec:nature}

Assuming the {\it Gaia} epoch astrometry is not spurious, there is no plausible way for the companions to be luminous stars. All 12 of the observed stars have CMD positions consistent with single stars or WDs (Figures~\ref{fig:4570}--\ref{fig:4099}), and in every case, a normal star or inner binary as massive as the companion would outshine the observed star. If a companion did contribute some of the light, the photocenter would trace a smaller orbit than the observed star, and the companion mass required to explain the astrometry would only increase. The companions are also generally too massive to be NSs, with $3\sigma$ lower limits on $M_2$ ranging from 3.2 to $18.9\msun$. While it is not possible to completely rule out spurious {\it Gaia} astrometry in every case, we consider this unlikely. Spurious {\it Gaia} astrometry is in most cases due to blending in marginally resolved pairs, and only \oB\ has a neighbor close enough to matter (Appendix~\ref{app:neighbors}). In addition, archival astrometry detects the motion predicted by the {\it Gaia} orbit with high significance in nine of the 12 systems, and more weakly in \oK\ (Table~\ref{tab:tests}). Except for \oB, where we model the effect of a faint neighbor, we do not detect any evidence for neighbor-driven spurious signals in either the {\it Gaia} data or ground-based images (Sections~\ref{sec:blends} and~\ref{sec:jointmodel}). We therefore conclude that the companions are BHs.

We cannot rule out that some of the companions, particularly the most massive ones, are close BH+BH binaries. An inner binary would perturb the orbit of the luminous star. High-precision RVs can test for such perturbations \citep[e.g.][]{Nagarajan2024}. Various other classes of inner binaries that include at least one BH are also consistent with the data.

\begin{figure*}[!t]
\centering
\includegraphics[width=\textwidth]{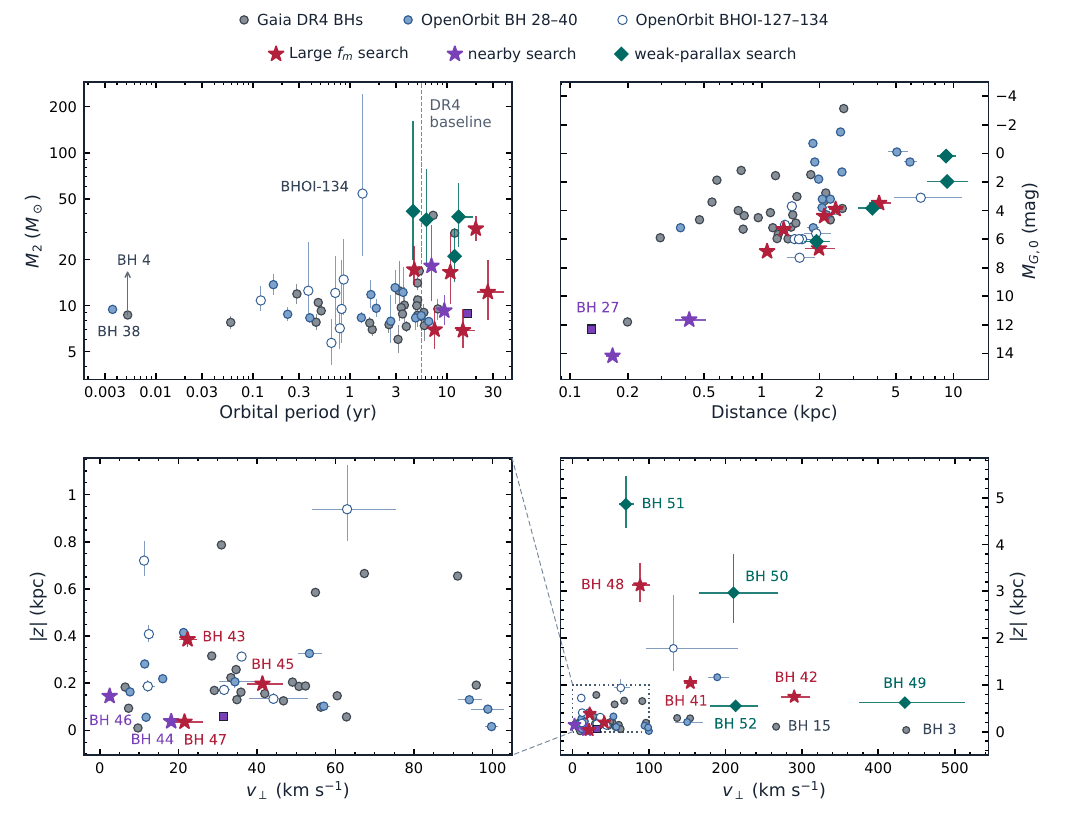}
\caption{Our 12 systems (colors as in Figure~\ref{fig:nearby}) compared with the DR4 BHs \citep{Mazeh2026}, BH\,27 \citep{El-Badry2026BH27}, and the additional BHs from \textsc{OpenOrbit} \citep{El-Badry2026catalog}. Open circles mark BHOI-127--134 from \citet{El-Badry2026catalog}, whose nature is more uncertain. {\it Upper left:} Companion mass and orbital period. Dashed line marks the 5.5\,yr DR4 baseline. {\it Upper right:} Absolute magnitude and distance. {\it Lower panels:} Tangential speed $v_\perp$ and distance from the Galactic plane, $|z|=d|\sin b|$. The high velocities and distances from the midplane of several systems suggest halo orbits.}
\label{fig:population}
\end{figure*}

\subsection{Comparison to other Galactic BHs}
\label{sec:population}

Figure~\ref{fig:population} compares our sample to other BH binaries from {\it Gaia}. The new systems are most clearly distinguished by their long periods: 10 of the 12 have median periods longer than the 5.5\,yr DR4 baseline, compared to seven of the 48 other {\it Gaia} BHs and candidates. \oH\ ($\Porb\approx26$\,yr) and \oA\ ($\approx20$\,yr) are the longest-period {\it Gaia} BHs discovered to date, surpassing BH\,27 (16.3\,yr, discovered through a similar search). The two systems with periods shorter than the DR4 baseline, \oB\ and \oL, both have highly eccentric orbits ($e\approx0.85$).

There is a clear correlation between distance and absolute magnitude, likely owing mainly to selection effects: faint sources can only be detected at small distances, while luminous sources are rare. There are also hints of a trend in BH mass with orbital period, where nearly all of the most massive BHs ($M_2\gtrsim20\msun$) are found at $\Porb\gtrsim 4.5$\,yr.

\subsubsection{An excess of metal-poor halo stars}
\label{sec:metalpoor}

Compared to other {\it Gaia} BHs, massive BHs orbited by metal-poor stars also seem to be overrepresented in our sample. Of the 10 luminous stars that are not WDs, seven (\oA, \oB, and \oH--\oL) have inferred metallicities $\mathrm{[Fe/H]}\lesssim-1$ and positions or velocities suggestive of halo or thick-disk membership (lower right panel of Figure~\ref{fig:population}). We did not explicitly select on metallicity or kinematics in any of our searches. Search~3 favors distant stars, a larger fraction of which are likely in the halo, but \oA, \oB, and \oI\ are all within $\approx2$\,kpc. For comparison, only 0.3\% of the 1.35 million unflagged \textsc{OpenOrbit} binaries with distances of 1--2.5\,kpc and $3<M_G<8.5$ have $v_\perp>250$\,km\,s$^{-1}$, while two of the six systems from our sample in this range do (\oB\ and \oI). Even if we include all 29 {\it Gaia} BHs and candidates in this range, the probability of finding at least two such systems by chance is only $\approx0.4\%$. High-velocity stars are thus overrepresented by a factor of $\sim20$ among all {\it Gaia} BHs in this range, and by a factor of $\sim100$ among the systems in our sample. The two most massive BHs in the sample of \citet{Mazeh2026}, BH\,3 and BH\,15, also have metal-poor companions on halo-like orbits \citep{GaiaCollaboration2024, Wagg2026BH15}.

\citet{El-Badry2024_bh3} proposed, based on BH\,3 alone, that wide BH binaries are more common at low metallicity. Metal-poor stars are predicted to form more massive BHs on average due to their weaker winds \citep[e.g.][]{Belczynski2010, Groh2019, Vink2021, Telford2024}; they may also remain more compact during their late-stage evolution, making them less likely to engulf their low-mass companions \citep[e.g.][]{Klencki2020, Ou2026}.
Massive BH progenitors may also be more likely to retain companions in wide orbits when the BH forms, e.g., due to weaker kicks \citep{Fryer2012, Burrows2024, Janka2024}. Some of these binaries may also have formed dynamically in star clusters. BH\,3 belongs to the ED-2 stream, the remnant of a disrupted cluster \citep{Balbinot2024}, and simulations predict that globular clusters form many star + BH binaries, most of which are ejected \citep[][see also \citealt{MarinPina2026}]{MarinPina2024}. Low-mass clusters may also contribute \citep{MarinPina2026sim}, while \citet{SchiebelbeinZwack2026} predict that {\it Gaia} will detect few of the binaries released by disrupted dense clusters. Both in our sample and in the sample of \citet{Mazeh2026}, low-metallicity systems appear to be overrepresented primarily at long periods, $P_{\rm orb} \gtrsim 5$\,yr.

A natural concern is that the parallaxes of objects in the weak-parallax sample might be systematically underestimated by virtue of the way they were selected, which would lead us to systematically overestimate their BHs' masses. At this stage, we cannot entirely rule out such a bias, but we consider it unlikely. The sources' distances are set in large part by photometric distance priors, which agree with the astrometric parallaxes (Table~\ref{tab:distprior}). If their distances were overestimated, we would expect the stars to fall above the main sequence in the CMD, yet the only one that has clearly not evolved off the main sequence, \oI, falls below it. Nevertheless, we should obtain more reliable distances and metallicities for the BHs in the long-period sample before overinterpreting their masses.\footnote{We overinterpret them in Section~\ref{sec:cencus}.}

\subsubsection{WD+BH binaries}
\label{sec:wdbh}

Our search yields two new WD+BH binaries, \oD\ ($d=167^{+14}_{-12}$\,pc) and \oF\ ($d=418^{+96}_{-65}$\,pc). This doubles the {\it Gaia} sample of such systems, which previously consisted of BH\,21 \citep{Mazeh2026} and BH\,27 \citep{El-Badry2026BH27}.\footnote{\citet{Nelemans2026} searched the DR4 orbital solutions of WDs within 500\,pc and recovered only BH\,21, noting that the number of known WD+BH binaries is lower than predicted by their population models. \oD\ and \oF\ are likely in the same volume, but their periods exceed the DR4 baseline and they have no DR4 orbital solutions.}  \oD\ is now the second-nearest known BH.
Both \oD\ ($e=0.29\pm0.06$) and \oF\ ($e=0.42^{+0.11}_{-0.10}$) have significantly eccentric orbits: tides did not circularize their orbits when their progenitors were AGB stars, which likely filled their Roche lobes. In contrast, BH\,21 has a nearly circular orbit, as expected if its WD is the core of a low-mass star that transferred its envelope to the BH \citep{Tanikawa2026}.

Remarkably, the three nearest known BHs -- BH\,27, \oD, and BH\,21 -- all have WD companions. All three are within 200\,pc, implying a minimum observed space density of
\begin{equation}
n_{\rm WD+BH}=\frac{3}{\left(4\pi/3\right)\left(200\,{\rm pc}\right)^{3}}\approx9\times10^{-8}\,{\rm pc^{-3}},
\end{equation}
without any correction for incompleteness. In contrast, only two BHs with FGK star companions in au-scale orbits are known within 500\,pc (BH\,1 and BH\,26), even though FGK stars at 500\,pc are bright enough for precise epoch astrometry, while most WDs are too faint for {\it Gaia} to detect. The corresponding space density of FGK+BH binaries is $4\times10^{-9}\,{\rm pc^{-3}}$, more than 20 times lower. Yet the local space density of WDs is about 3.5 times lower than that of FGK stars \citep{GentileFusillo2021, Reyle2021}. If BH companions were equally common around WDs and FGK stars, we would thus expect only $\approx0.04$ WD+BH binaries within 200\,pc, while three are observed.

To quantify this more carefully, we use \texttt{gaiamock} \citep{El-Badry2024} to simulate DR4 epoch astrometry for both types of binaries. We consider a simulated binary detected if it passes  the \textsc{OpenOrbit} BH selection \citep{El-Badry2026catalog}, which requires a well-constrained {\it Gaia}-only orbit, or Search~1 or Search~2 (Sections~\ref{sec:dr4search} and~\ref{sec:nearby}).\footnote{These simulations model only the {\it Gaia} selection, and assume that archival astrometry confirms all BHs that pass it. We do not model Search~3, which targets sources with uncertain parallaxes and did not yield any of the binaries we compare to here.} We assume $10\msun$ BHs in randomly oriented orbits, with log-uniform periods between 100\,d and 20\,yr and uniform eccentricities between 0 and 0.9. We use the observed luminosity functions of nearby WDs and FGK stars \citep[e.g.][]{GaiaCollaboration2021GCNS}. Comparing the predicted detection rates to the four known WD+BH binaries and the 14 known FGK+BH binaries within 1.5\,kpc in this period range, we infer that the space density of WD+BH binaries is $\sim15$ times higher than that of FGK+BH binaries. BH companions are thus $\sim50$ times more common per WD than per FGK star. Both ratios are uncertain by a factor of $\sim 2$, primarily because only four WD+BH binaries are known. The excess of WD+BH binaries is largest at long periods. Below 5.5\,yr, where one WD and 12 FGK companions are known, we infer a space density ratio of $\sim7$ (68\% range 2--16). At longer periods, where three and two are known, the ratio is $\sim50$ (22--125). The overall ratio thus depends on the assumed period distribution. Of the simulated WD+BH detections, $\approx60\%$ pass the \textsc{OpenOrbit} selection, as BH\,21 does. Another $\approx20\%$ pass Search~1, and the remaining $\approx20\%$ pass only Search~2, for which archival data are essential. For FGK+BH binaries, these fractions are $\approx80\%$, 20\%, and 1\%. If archival astrometry could confirm only half of the binaries that do not pass the \textsc{OpenOrbit} selection, the inferred ratio would thus change by less than 20\%.

The same simulations also yield the absolute space density of WD+BH binaries.  We infer a local midplane density of $1.2^{+0.7}_{-0.5}\times10^{-7}$\,pc$^{-3}$ for periods between 100\,d and 20\,yr, meaning that about one in 40,000 WDs has a BH companion in this period range. This is consistent with the uncorrected density of $9\times10^{-8}$\,pc$^{-3}$ within 200\,pc. Assuming a scale height of 300\,pc, this corresponds to a surface density of $\approx70$\,kpc$^{-2}$. Scaling this by the ratio of the Milky Way's total stellar mass, $5\times10^{10}\msun$ \citep{Bland2016}, to the local stellar surface density, $33\msun$\,pc$^{-2}$ \citep{McKee2015}, we estimate that the Milky Way contains $\sim10^5$ such binaries. This number is uncertain by a factor of 2--3.

There are no known M dwarf companions to {\it Gaia} BHs, even though M dwarfs outnumber both FGK stars and WDs \citep{Reyle2021} and most are more luminous than typical WDs. If BH companions were as common per M dwarf as they are per FGK star, our simulations predict that $\sim5$ would have been found. This suggests that BH companions are $\gtrsim5$ times less common per M dwarf than per FGK star, and thus $\gtrsim250$ times less common than per WD. These limits are uncertain because no such binaries are known: at 95\% confidence, the deficit relative to FGK stars is only a factor of $\gtrsim2$.

One possible explanation for the decreasing occurrence rate of BH companions at low (initial) masses is that most WDs formed from more massive A and B-type stars, and that A and B stars are more common companions to BHs than F, G, K, or M stars. Indeed, the known BHs with A and B star companions (e.g., BH\,14, BH\,29, and BH\,37; \citealt{Mazeh2026, El-Badry2026catalog}) imply that BH companions are several times more common per star around A and B stars than around FGK stars.

Such a trend is expected if BHs form in isolated binaries with a roughly uniform mass ratio distribution. Most field stars form with low masses, while companions drawn uniformly in mass ratio would mostly be more massive. For a constant star formation rate, the fraction of stars with BH companions would then be $\sim20$ times higher for WDs than for FGK stars, and $\sim8$ times lower for M dwarfs than for FGK stars, roughly consistent with our estimates. Companions to O and B stars at these periods are observed to favor mass ratios of $0.2$--$0.3$ \citep{Moe2017}, but the distribution at the lower mass ratios most relevant here ($q\lesssim0.1$) is poorly constrained. \citet{Rowan2026} recently fit a power-law mass ratio distribution, $p(q)\propto q^{\gamma}$, to the companions of 21 BHs from \citet{Mazeh2026}. They find $\gamma=-1.46^{+0.42}_{-0.40}$ for a constant star formation rate, but a flat distribution ($\gamma=0$) is also consistent with the data if most of the binaries are older than $\sim8$\,Gyr. As they point out, WD companions can distinguish between these scenarios, since the latter predicts $\sim4$ times more WD+BH binaries per FGK+BH binary. Our inferred space densities favor a flat distribution: $\gamma=-1.46$ would predict similar space densities of WD+BH and FGK+BH binaries, while we infer that WD+BH binaries are $\sim15$ times more common. However, the binaries cannot all be old: \oD\ has a total age of only 3--4\,Gyr, and several {\it Gaia} BHs have A or B star companions.

Dynamical formation also favors more massive companions, since exchange interactions tend to eject the least massive star \citep{Sigurdsson1993}. However, this preference is weaker in current models: in the star cluster simulations of \citet{DiCarlo2024}, most BHs in binaries with stellar companions have M dwarf companions. If these simulations are representative, the lack of M dwarf companions favors isolated binary evolution for most {\it Gaia} BHs.

\subsubsection{The emerging population of stellar-mass BHs}
\label{sec:cencus}

\begin{figure*}[!t]
\centering
\includegraphics[width=\textwidth]{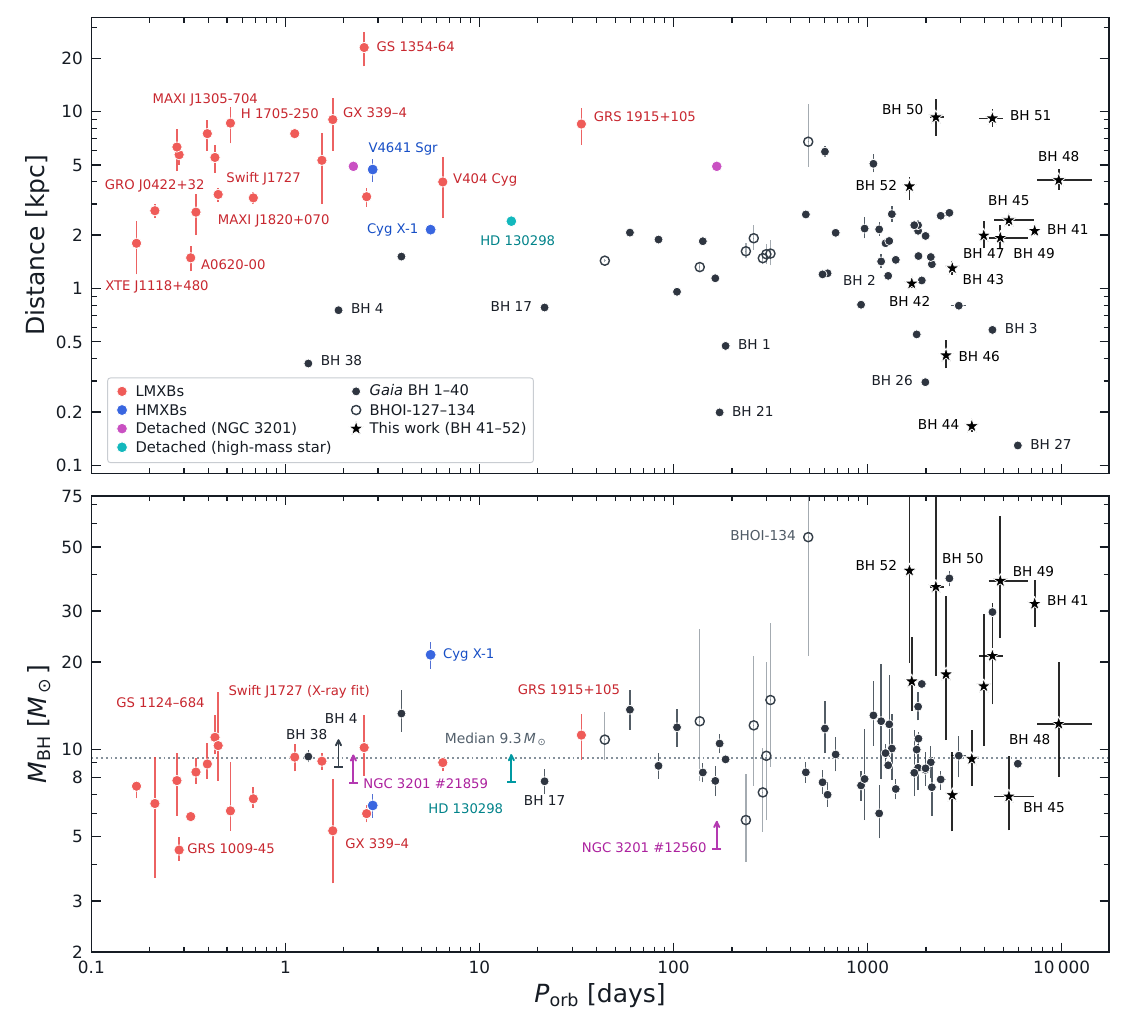}
\caption{Distance (top) and BH mass (bottom) versus orbital period for Galactic BH binaries and candidates with dynamical mass constraints. Stars mark the 12 systems studied here. Arrows mark lower limits and the dotted line marks the median of the 80 mass estimates. We use the {\it Gaia} sample from Figure~\ref{fig:population}, with the addition of {\it Gaia} DR4 4072369144058313216 at $\Porb=3.96$\,d \citep[][see Appendix~\ref{app:othercands}]{Tenachi2026}. The non-{\it Gaia} sample is taken from \citet{El-Badry2024Review}, with the addition of Swift~J1727.8$-$1613. }
\label{fig:perioddistance}
\end{figure*}

Figure~\ref{fig:perioddistance} compares the periods, distances, and masses of our systems to those of other Galactic BH binaries with dynamical mass constraints.\footnote{Masses of the non-{\it Gaia} systems are from \citet{Khargharia2010,Ozel2010,Wu2016,GonzalezHernandez2017,Giesers2019,MillerJones2021,Mahy2022,Mikolajewska2022,Yakut2026}. For five X-ray binaries, we compute medians and central 68\% intervals from \citet{Kreidberg2012,deSa2023}. For Swift~J1727.8$-$1613, the donor RVs give only a lower limit \citep{MataSanchez2025}, so we show the mass constraints from an X-ray spectral fit \citep{Chand2026}.} For most of the last 50 years, X-ray bright systems have made up the bulk of the known BH population, because they can be detected throughout the Galaxy. This is no longer the case. Of the 64 dormant BHs and candidates in Figure~\ref{fig:perioddistance}, only six were known before {\it Gaia} DR4: BH\,1, BH\,2, and BH\,3 \citep{El-Badry2023_bh1, El-Badry2023_bh2, GaiaCollaboration2024}, two binaries in the globular cluster NGC\,3201 \citep{Giesers2018, Giesers2019}, and HD\,130298 \citep{Mahy2022}. Dormant BHs were then outnumbered by the $\sim$20 X-ray binaries with dynamical masses; they now outnumber them by a factor of three.\footnote{X-ray binaries retain a comfortable lead in X-rays.}

The long-period regime has filled out most dramatically. Before DR4, BH\,2 and BH\,3 were the only systems in Figure~\ref{fig:perioddistance} with periods longer than a year. Now there are 43, including eight with periods longer than 10\,yr. In contrast, all of the X-ray binaries except GRS~1915$+$105 ($\Porb=33.5$\,d) have periods shorter than 10\,d, because only evolved stars can fill their Roche lobes in wider orbits. Only six systems have periods between 10 and 100\,d. This at least partly reflects selection effects: most stars in such orbits do not fill their Roche lobes, and the orbits are too small for {\it Gaia} to detect at distances much larger than 1\,kpc \citep{El-Badry2026catalog}.

Figure~\ref{fig:perioddistance} shows that dormant BH binaries must be intrinsically more common than X-ray bright BHs. Although X-ray binaries can be detected at much larger distances, the nearest known X-ray binary, A0620$-$00, is at a distance of 1.5\,kpc, and 27 of the dormant BHs in Figure~\ref{fig:perioddistance} are closer. Seven are within 500\,pc.  Most of the known dormant BHs are within 3\,kpc, since astrometric orbits become smaller at large distances, but \oJ\ and \oK, at $d\approx9$\,kpc, show that {\it Gaia} can also detect astrometric BH binaries at large distances if they have giant companions and long periods.

The two populations have similar BH masses (bottom panel of Figure~\ref{fig:perioddistance}). Both have a pronounced peak at 8--$9\msun$. Several recent analyses of the DR4 BHs have found a similar concentration at 8--$10\msun$, close to the main peak in the mass distribution of merging BHs detected via gravitational waves \citep{LVK2026, Shariat2026BH, Vijaykumar2026, Chattopadhyay2026, Rinaldi2026}. Since X-ray binaries, au-scale binaries, and merging BHs have very different evolutionary histories, this similarity suggests that BH masses are set primarily by the structure of massive stars at core collapse, and only weakly affected by binary evolution \citep{Shariat2026BH, Vijaykumar2026}. At lower masses, \citet{Shui2026} find a dearth of companions between $\approx2.3$ and $6.4\msun$ in {\it Gaia} DR4 binaries with main-sequence primaries, which was already hinted at before DR4 \citep{Fishbach2026}. All 12 of our systems have median BH masses of at least $6.9\msun$, consistent with this result, though our search is less sensitive to low-mass BHs.

There is also a hint of a second peak near $30\msun$. This was first suggested by BH\,3 and BH\,15, with masses of $\approx30$ and $39\msun$, and would be reminiscent of the ``feature'' at $\sim35\msun$ in the mass distribution of merging BHs \citep{Shariat2026BH, Vijaykumar2026}. Four of our systems (\oA, \oI, \oJ, and \oL) have median masses between 32 and $41\msun$. All six of these BHs appear to have metal-poor companions (Section~\ref{sec:metalpoor}), as expected if massive BHs form primarily at low metallicity, where winds are weak \citep[e.g.][]{Chattopadhyay2026, Gholamhoseinian2026}. A few systems lie between the two peaks: BH\,18 has a mass of $16.8\pm0.6\msun$ \citep{Mazeh2026}, and four of our BHs (\oB, \oF, \oG, and \oK) have median masses of 16.5--$21.0\msun$, though with large uncertainties.

\subsection{Future prospects}
\label{sec:prospects}

Spectroscopic follow-up will be important to tighten constraints on the orbits and masses of most of the binaries in our sample via multi-epoch RV measurements. Spectra will also provide more accurate metallicities and more reliable photometric distance priors for distant systems. In the longer term, wide-field imaging surveys will make searches like this one significantly more powerful. Most of the archival data we used here were not optimized for astrometry,\footnote{Neither were most of the authors.} and most surveys provide only a few yearly mean positions, with a precision of $\approx5$--10\,mas. The Rubin Observatory's LSST survey \citep{Ivezic2019} will observe 18,000\,deg$^2$ of the southern sky about 800 times over 10 years, with an expected astrometric precision of better than $10$\,mas per visit for well-exposed stars. If errors average down across visits, this will yield annual positions with a precision of $\approx1$\,mas.

In the north, the Argus Array \citep{Law2022} will image about half of the sky every clear night, continuing and perhaps improving the already robust astrometric baseline enabled by ZTF. Because it consists of many small telescopes, Argus -- like ZTF -- will also provide astrometry of stars brighter than the LSST saturation limit of $G\approx15$. With the combination of existing data, these upcoming facilities, and {\it Gaia} DR5, it seems likely that we will constrain the orbits of BHs in binaries with orbital periods up to $\sim$50\,yr within the next five years. In cases where the {\it Gaia} data fortuitously cover a periastron passage, even longer periods may be accessible \citep[e.g.][]{Whitaker2026}. The orbits of several of the binaries studied here will likely be tightly constrained by {\it Gaia} DR5 data alone. However, wide-field ground- and space-based surveys will continue collecting increasingly precise astrometry in the coming decade, such that the combination of {\it Gaia} DR5 and other surveys will again constrain many longer-period binaries inaccessible to {\it Gaia} alone.

In this work, we used archival astrometry mainly to test and refine orbits that were first identified with {\it Gaia}. In the future, it will be possible to jointly fit {\it Gaia} and ground-based astrometry of all sources from the outset, extending the search to binaries with periods of several decades, whose orbits produce only weak curvature in the {\it Gaia} data. The gains are likely to be largest for nearby WDs, which have large angular orbits but are faint enough that the {\it Gaia} astrometric uncertainties are large. The orbit of \oD, for example, has $a_0=54$\,mas, five times the expected precision of a single LSST visit. LSST will also detect WDs several magnitudes fainter than the {\it Gaia} limit. Given that the three nearest known BHs all have WD companions, many similar systems likely await discovery.

\section{Summary}
\label{sec:summary}

We have searched {\it Gaia} DR4 epoch astrometry for BHs in long-period binaries and used archival astrometry to constrain their orbits. This yields 12 BHs with orbital periods of 4.5--26\,yr. Our main results are as follows:
\begin{enumerate}
\item {\it Search strategy:} We carried out three complementary searches (Section~\ref{sec:searches}; Figures~\ref{fig:flowchart} and~\ref{fig:nearby}). Six of the 12 BHs come from sources whose {\it Gaia} data alone require a large mass function, even after we remove the most influential visits (Search~1; Section~\ref{sec:dr4search}). Two more were selected in Search~2, among sources within 500\,pc whose {\it Gaia} data favor a massive companion but do not require one. DR4 RVs and archival astrometry disfavor such a companion for most of these sources, and the {\it Gaia} orbits of several others are likely spurious, leaving only BH\,27 and the WDs \oD\ and \oF\ (Section~\ref{sec:nearby}). The last four, from Search~3, have weakly constrained parallaxes, but their orbits require a massive companion at any plausible distance (Section~\ref{sec:weak}).
\item {\it Archival astrometry:} We tied positions from wide-field imaging surveys, taken between 2000 and 2026, to the {\it Gaia} reference frame and fit them jointly with the {\it Gaia} data (Section~\ref{sec:method}; Appendix~\ref{app:ground}). The archival data detect the motion predicted by {\it Gaia} with high significance for nine of the 12 systems ($\Delta\chi^2\geq120$). For the other three, they mainly exclude orbits that predict larger displacements (Table~\ref{tab:tests}). With {\it Gaia} data alone, the $3\sigma$ lower limit on the companion mass exceeds $3\msun$ for only six systems; in the joint fits, it does so for all 12. The improvement is most dramatic for the two WDs, whose period uncertainties shrink by a factor of $\approx45$ (Figure~\ref{fig:archival}).
\item {\it The BH sample:} The 12 systems have distances of 0.17--9\,kpc and contain eight main-sequence or turnoff stars, two red giants, and two WDs (Section~\ref{sec:objects}; Tables~\ref{tab:objects} and~\ref{tab:solutions}; Figures~\ref{fig:4570}--\ref{fig:4099}). None has an orbital, acceleration, or spectroscopic binary solution in DR4, and only \oB\ is in the \textsc{OpenOrbit} catalog. The $3\sigma$ lower limits on the companion masses range from 3.2 to $18.9\msun$. For the four systems with weak parallaxes, the masses also depend on photometric distance priors (Section~\ref{sec:photdist}; Table~\ref{tab:distprior}; Figure~\ref{fig:distcal}).
\item {\it Nature of the companions:} The CMD positions of all 12 stars are consistent with single stars or WDs, and there is no plausible way for the companions to be luminous stars (Section~\ref{sec:nature}). They also appear too massive to be neutron stars: fixing $M_2=3\msun$ worsens the fit by $\Delta\chi^2\geq10.5$ for every system (Table~\ref{tab:tests}). We find no evidence that the {\it Gaia} orbits are caused by blending artifacts (Sections~\ref{sec:blends} and~\ref{sec:jointmodel}). The one source with a close neighbor, \oB, still requires a BH when we model the neighbor's effect on the astrometry (Appendix~\ref{app:4782}; Figure~\ref{fig:stamps4782}). We conclude that the companions are BHs.
\item {\it Long orbital periods:} Ten of the 12 systems have periods longer than the 5.5\,yr DR4 baseline, compared to seven of the 48 other {\it Gaia} BHs and candidates (Section~\ref{sec:population}; Figure~\ref{fig:population}). \oH\ and \oA, with periods of about 26 and 20\,yr, are the longest-period {\it Gaia} BHs discovered to date. There are also hints that the most massive BHs are found preferentially at long periods.
\item {\it Metal-poor stars:} Of the 10 luminous stars that are not WDs, seven have $\mathrm{[Fe/H]}\lesssim-1$ and likely belong to the halo, even though we did not explicitly select on metallicity or kinematics (Section~\ref{sec:metalpoor}; Figure~\ref{fig:population}). Together with BH\,3 and BH\,15, they suggest both that massive BHs in wide binaries are more common at low metallicity, presumably because metal-poor stars lose less mass to winds and thus form more massive BHs, and that au-scale BH binaries are much more common (by a factor of $\sim 20$--100) among halo stars.
\item {\it WD+BH binaries:} \oD\ and \oF\ double the {\it Gaia} sample of WD+BH binaries (Section~\ref{sec:wdbh}; Figures~\ref{fig:3018} and~\ref{fig:3010}). At a distance of 167\,pc, \oD\ is the second-nearest known BH, and the three nearest known BHs all have WD companions (Figure~\ref{fig:perioddistance}). Within 500\,pc, four known BHs have WD companions and only two have FGK companions in au-scale orbits, even though WDs have a 3.5 times lower space density than FGK stars and much less precise {\it Gaia} astrometry. This implies that BH companions are $\sim 50$ times more common around WDs than around FGK stars at the periods to which {\it Gaia} is sensitive. Since WDs can only be detected nearby, many similar systems likely remain undiscovered.
\item {\it Follow-up:} RVs can test our predicted orbits within a few years. Between January 2027 and January 2029, the RVs of the 10 nondegenerate stars are predicted to change by 2--41\,km\,s$^{-1}$ (Section~\ref{sec:objects}; Table~\ref{tab:tests}; lower right panels of Figures~\ref{fig:4570}--\ref{fig:4099}). Beyond confirming orbits, RV follow-up will improve the constraints on distances, and thus BH masses, and provide more reliable spectroscopic metallicities for the companion stars.
\end{enumerate}

Our results show that archival imaging data, most of which were not optimized for astrometry, can already extend the sensitivity of {\it Gaia} to BH binaries with periods of decades. {\it Gaia} DR5, and ongoing imaging surveys such as ZTF, LSST, and the Argus Array, will provide a much longer baseline of precise astrometry for a large fraction of all {\it Gaia} sources. Fitting these data jointly from the outset, rather than using ground-based astrometry only to follow up candidates identified by {\it Gaia}, will reveal many binaries that are currently out of reach.

\section*{Acknowledgments}
We are grateful to the organizers and participants of the Pasadena Gaia DR4 hackathon, hosted at the Carnegie Observatories, and the 2026 Gaia Relay in Santa Barbara, hosted at the Kavli Institute for Theoretical Physics, for discussions that facilitated this work. We thank the {\it Gaia} Data Processing and Analysis Consortium for working to produce the {\it Gaia} data over the last two decades. This research was supported by NSF Grant AST-2540180, a Research Fellowship from the Alfred P. Sloan Foundation, and a Packard Fellowship for Science and Engineering from the David and Lucile Packard Foundation, as well as by Scialog grant \#SA-LSST2024-084a from the Research Corporation for Science Advancement, the Heising-Simons Foundation and by the European Research Council (ERC Advanced Grant 101054731).

We used AI models, primarily Anthropic's Claude Opus 5.5 and 5.6, and OpenAI's Astra 6.3, extensively in this project for data analysis and figure preparation.

This work has made use of data from the European Space Agency (ESA) mission {\it Gaia} (\url{https://www.cosmos.esa.int/gaia}), processed by the {\it Gaia} Data Processing and Analysis Consortium (DPAC, \url{https://www.cosmos.esa.int/web/gaia/dpac/consortium}). Funding for the DPAC has been provided by national institutions, in particular the institutions participating in the {\it Gaia} Multilateral Agreement.

We thank the survey teams and archives that made the SDSS, Pan-STARRS1, SkyMapper, DECam, ZTF, 2MASS, DENIS, VPHAS+, VISTA, {\it Euclid}, Rubin, UKIDSS, and photographic plate measurements available.

Some of the data presented herein were obtained at the W. M. Keck Observatory, which is operated as a scientific partnership among the California Institute of Technology, the University of California, and NASA; the observatory was made possible by the generous financial support of the W. M. Keck Foundation.

This work used computing resources and data services provided by the Flatiron Institute, including the Gaia DR4 mirror and computing infrastructure supported by the Scientific Computing Core at the Flatiron Institute, a division of the Simons Foundation. The computations presented here were conducted in the Resnick High Performance Computing Center, a facility supported by the Resnick Sustainability Institute at the California Institute of Technology.

\bibliography{manuscript}
\bibliographystyle{mnras}

\appendix

\section{Common methods for archival astrometry}
\label{app:ground}

Here we describe how we measure archival positions and calibrate their uncertainties. Our approach closely follows the analysis of BH\,27 by \citet{El-Badry2026BH27}. We use the same procedure for all the targets, with two exceptions for systems with close neighbors. \oB\ is blended with a star $0\farcs35$ away in all the ground-based data, so we model the light of both stars (Appendix~\ref{app:4782}). \oL\ has a neighbor $2\farcs6$ away that affects its catalog positions, particularly in ZTF data, so we measure its positions from images instead (Appendix~\ref{app:centroids}). Table~\ref{tab:archive} summarizes the measurements and the effect of each survey on the inferred companion mass for each object.

\subsection{Data}
\label{app:archdata}

We searched for observations of each target in SDSS, PS1, VPHAS+, DECam, ZTF, and Rubin, and we use every survey that observed a given target at least once outside the {\it Gaia} DR4 window (2014.6--2020.1).

\subsection{Centroids}
\label{app:centroids}

For SDSS, VPHAS+, and DECam, we measure positions from the calibrated images. We follow \citet{El-Badry2026BH27} in fitting each star with an elliptical Gaussian of fixed shape and a planar background, simultaneously with any other {\it Gaia} source in the fitting region. Because the measurement is differential, centroid biases that are common to the target and the reference stars cancel. We exclude images in which the target is within 40 pixels of a detector edge, or in which more than 10\% of the surrounding pixels are missing.

For PS1, ZTF, and Rubin, we use the positions of individual detections in the DR2 catalog \citep{Chambers2016,Magnier2020,Flewelling2020}, the PSF-fit light curves and single-exposure catalogs \citep{Masci2019}, and the DP2 \texttt{Source} catalog \citep{RubinObservatory2026}, respectively. For PS1, we require $\texttt{psfQfPerfect}>0.85$ and reject detections flagged for processing failures, extended profiles, saturation, defects, cosmic rays, diffraction spikes, or chip edges. For ZTF, we require $\texttt{infobits}=0$, $\texttt{catflags}=0$ or 4096, $|\texttt{sharp}|<0.6$, $\texttt{chi}<5$, and a signal-to-noise ratio above 5. We estimate the uncertainty of each ZTF centroid as $\sqrt{2}\,({\rm FWHM}/2.355)\,(\sigma_m/1.0857)$, where $\sigma_m$ is the magnitude uncertainty and FWHM is the seeing. For Rubin, we require a signal-to-noise ratio above 10 and no pixel flags.

\oL\ has a $G=19.05$ neighbor at a separation of $2\farcs6$, which shifts the ZTF catalog positions toward it by 35--60\,mas. For this object, we fit both stars simultaneously in the PS1 and ZTF images, using the same methods as for the other imaging surveys.

\subsection{Reference frame}
\label{app:frame}

We tie each exposure to {\it Gaia} DR4 using reference stars near the target, with the tangent point at the target's DR4 position at epoch J2017.5. We propagate each reference star to the epoch of observation using its own DR4 proper motion and parallax. The reference stars are selected to have $14.5<G<20.5$ ($13.5<G<20$ for ZTF), ${\tt ruwe}<1.4$, no DR4 non-single-star solution, and no {\it Gaia} neighbor within $3\arcsec$ that is less than 2.5\,mag fainter. We weight them by the inverse variance of their centroids and propagated positions, with a floor of 5\,mas. For DECam, we first correct the $griz$ centroids for instrumental distortion using the DES Y6A1 astrometric maps, as implemented in \texttt{pixmappy} \citep[see also][]{Fortino2021}. The maps do not cover other filters.

We fit a linear transformation between measured and {\it Gaia} coordinates that includes a term linear in $G_{\rm BP}-G_{\rm RP}$, which accounts for differential refraction and transverse chromatic aberration. For the ZTF catalogs, we also include a term linear in magnitude. We determine these two terms from all the reference stars on the image. We then hold them fixed and refit the transformation around each measured star, weighting the reference stars by $\exp(-d^2/2L^2)$, where $d$ is their distance from that star. The best choice of $L$ is a compromise between the number of reference stars and the validity of a linear transformation. For each target and survey, we choose the value among 60, 90, and $150\arcsec$ that minimizes the scatter of the control stars. We always omit a star from the fits when measuring its own position.

\subsection{Control stars and uncertainties}
\label{app:controls}

We use nearby ``control stars'' to calibrate the uncertainties and offsets of each survey. Control stars are stars within 1.5\,mag of the target that satisfy the same quality and isolation cuts as the reference stars and are detected in the same exposures. If fewer than 20 stars satisfy these criteria, we widen the magnitude range to 2\,mag. If there are more than 300, we use the nearest 300.

Each position has a statistical uncertainty, $\sigma_{{\rm stat},i}$, which combines the uncertainty of the centroid with that of the transformation to the {\it Gaia} frame. These uncertainties are too small in some exposures and too large in others. We therefore multiply them by a scale factor, $s_i$ (Equation~\ref{eq:errmodel}), which we measure from the controls separately for each exposure. We first subtract each control's DR4 proper motion and parallax from its measured positions. The positions that remain should be constant within a given band, except for measurement errors. We thus calculate the deviation of each position from the star's median position in that band, and divide it by $\sigma_{{\rm stat},i}$. We set $s_i$ to the rms of this ratio for all the controls in exposure $i$, excluding $>4\sigma$ outliers.

We average the positions of each star by band and calendar year, weighting them by their inverse variances. We exclude measurements that fall more than $4\sigma$ from the weighted mean of other measurements in the same band and year. If the yearly averages of the controls scatter by more than their uncertainties, we add an error floor in quadrature that brings the median $\chi^2$ of the controls to its expected value. We use one floor per band. Finally, we discard mean positions of the target whose uncertainty is more than 2.5 times the median for that survey. We then combine the bands of each survey in each year, and discard years whose combined uncertainty is more than 2.5 times the median. Most of the discarded positions come from only one to three short exposures.

\subsection{Offsets and chromatic terms}
\label{app:offsets}

Positions from a given survey can be offset from the {\it Gaia} frame by a few mas, and the size of this offset can depend on color. If we left the offsets free when fitting orbits, they could absorb some of the orbital motion, particularly for surveys with few epochs. We thus calibrate offsets using the controls. We use a separate offset for each survey and band, because in several fields the offsets of individual control stars differ between the bands of one survey by 1--4\,mas more than their uncertainties imply.

For each survey, we fit the mean offsets of the controls from their own DR4 five-parameter motions, excluding stars whose offsets are $>5\sigma$ outliers. We model the offset in each band as a linear function of $G_{\rm BP}-G_{\rm RP}$ with an intrinsic star-to-star scatter.

We also account for the fact that $G_{\rm BP}-G_{\rm RP}$ does not fully determine how much a star is displaced by chromatic effects. Differential refraction depends on the shape of a star's spectrum within the observed band, and stars with the same $G_{\rm BP}-G_{\rm RP}$ can have different spectra there because of differences in metallicity, surface gravity, or extinction. We therefore assign each star an effective color in each survey: the value of $G_{\rm BP}-G_{\rm RP}$ at which the mean relation of the reference stars (Appendix~\ref{app:frame}) reproduces the star's displacement. This matters most in blue bands, where the displacement is typically 15--60\,mas per magnitude of color in $g$, compared to 3--6\,mas in $i$. The effective colors of the controls typically differ from their $G_{\rm BP}-G_{\rm RP}$ by $\approx0.1$\,mag, which corresponds to shifts of up to $\approx6$\,mas in $g$. Unlike a constant offset, these shifts depend on airmass and parallactic angle. They can thus vary from year to year and be mistaken for orbital motion.

We fit for the difference between the effective color and $G_{\rm BP}-G_{\rm RP}$ of each control simultaneously with the offsets, assuming that these differences follow a Gaussian distribution in each survey. If a survey observed a field only once, the mean of this distribution cannot be distinguished from a constant offset. We therefore impose a prior of $0\pm0.3$\,mag on the mean. Finally, we adopt Gaussian priors on the target's offsets and on its own color difference, $d_{c,s}$. For the offsets, the prior is centered on the linear relation at the target's color. For $d_{c,s}$, it is centered on the mean of the controls. In both cases, the width combines the intrinsic scatter with the uncertainty of the fit.

\subsection{Goodness of fit}
\label{app:gof}

The 567 archival positions include 1,134 coordinates. Four of these have residuals above $3\sigma$, compared to about three expected for Gaussian errors. This suggests that our calibrated uncertainties are, overall, reliable. The largest residual is $4.2\sigma$, for \oJ\ in the PS1 $i$ band in 2011. We do not exclude any mean positions because of their residuals. Omitting PS1 entirely changes the $3\sigma$ lower limit on $M_2$ for \oJ\ from 6.4 to $7.3\msun$ (Table~\ref{tab:archive}). Across all 12 systems, the archival data contribute $\chi^2=950$ to the joint fits, compared to an expectation of 968 after accounting for the fitted parameters and calibration priors.

\subsection{Neighbors and the {\it Gaia} data}
\label{app:neighbors}

Only \oB, \oG, and \oL\ have DR4 neighbors within $5\arcsec$. We model the effect of the neighbor of \oB\ on the {\it Gaia} epoch astrometry in Appendix~\ref{app:4782_neighbor}. The neighbor of \oG, DR4 5614271985364080768, is at least 4.3 window half-widths from the target in every {\it Gaia} transit. Even if the {\it Gaia} line spread function \citep{Rowell2021} had broad Moffat wings, light from this neighbor would shift the along-scan centroid by at most 0.04\,mas, much less than the median epoch uncertainty of 0.42\,mas. The nearest neighbor of \oL, DR4 4099043708448492672, is at least 2.3 window half-widths away, and the same calculation gives a shift of at most 0.13\,mas, compared to a median epoch uncertainty of 0.22\,mas. Including this shift with a free amplitude improves the {\it Gaia}-only $\chi^2$ by only 2.4, so we do not attempt to model the shift.

\subsection{Detection test}
\label{app:detection}

In Section~\ref{sec:jointmodel}, we test whether the archival data detect the motion predicted by {\it Gaia}. We first calculate the $\chi^2$ of the archival positions relative to the DR4 single-star solution, which assumes no orbital motion. We then draw 10,000 orbits from the {\it Gaia}-only posterior, calculate the $\chi^2$ of the archival positions for each one, and take the minimum. In both cases, we fit for the offsets and color corrections with the priors from Appendix~\ref{app:offsets}. Table~\ref{tab:tests} lists the difference between the two, $\Delta\chi^2$. Because the 10,000 orbits are drawn without using the archival data, a large $\Delta\chi^2$ is independent evidence for the predicted motion.

Since we choose the best of many orbits, $\Delta\chi^2$ can be positive by chance. It can also be large if the archival positions are biased, for example, by blending. To account for both effects, we fit the same orbits to the controls, evaluating the predicted departure from the DR4 single-star solution at the epochs of each control. Table~\ref{tab:tests} lists the fraction of controls with at least as large a $\Delta\chi^2$ as the target. A few controls have $\Delta\chi^2>100$, most likely because they are blended or have incorrect DR4 proper motions.

We also test whether the archival and {\it Gaia} data are consistent with the same orbit. To do this, we compare the $\chi^2$ of the {\it Gaia} data for the best joint fit to that for the best {\it Gaia}-only fit. The joint fit is worse by at most $\Delta\chi^2_{Gaia}=8.0$, for \oD, and by less than 4 for the other 11 objects. Orbits that fit the archival data thus also fit the {\it Gaia} data well.

\begin{table*}[tp]
\centering
\caption{Archival astrometry used for each of the 12 BHs. $N_{\rm exp}$ and $N_{\rm pos}$ correspond to the number of detections and mean positions, respectively. $\sigma$ is the median uncertainty per coordinate. $\chi^2$ is the contribution of the $2N_{\rm pos}$ coordinates to the joint fit, excluding calibration penalties. The last column gives the $3\sigma$ lower limit on $M_2$ {\it after omitting} that survey. }
\label{tab:archive}
\scriptsize
\setlength{\tabcolsep}{6pt}
\renewcommand{\arraystretch}{1.01}
\begin{tabular}{@{}llcrrrrr@{}}
\toprule
Object & Survey & Years & $N_{\rm exp}$ & $N_{\rm pos}$ & $\sigma$ (mas) & $\chi^2$ & $M_{2,\rm low}$ ($M_\odot$) \\
\midrule
\oA & SDSS & 2000--2001 & 12 & 8 & 5.5 & 8.6 & 21.40 \\
 & PS1 & 2010--2014 & 76 & 21 & 4.6 & 56.4 & 16.37 \\
 & DECam & 2015--2024 & 13 & 7 & 4.0 & 12.5 & 19.04 \\
 & ZTF & 2018--2026 & 4,372 & 24 & 1.2 & 40.5 & 21.28 \\
\addlinespace[1.5pt]
\oB & DECam & 2012--2025 & 72 & 68 & 4.9 & 62.6 & 9.20 \\
 & {\it Euclid} VIS & 2024--2025 & 7 & 5 & 1.3 & 6.1 & 9.28 \\
 & Rubin & 2025--2026 & 34 & 15 & 2.3 & 11.3 & 10.18 \\
\addlinespace[1.5pt]
\oC & PS1 & 2010--2014 & 56 & 17 & 8.5 & 52.4 & 2.92 \\
 & ZTF & 2018--2026 & 1,458 & 21 & 9.9 & 47.2 & 3.84 \\
\addlinespace[1.5pt]
\oD & PS1 & 2010--2014 & 56 & 15 & 37.9 & 24.8 & 4.60 \\
 & ZTF & 2018--2026 & 507 & 17 & 39.0 & 45.5 & 5.03 \\
 & DECam & 2019--2023 & 10 & 4 & 5.7 & 3.0 & 4.76 \\
 & Rubin & 2025 & 2 & 2 & 13.2 & 1.1 & 5.32 \\
\addlinespace[1.5pt]
\oE & PS1 & 2009--2014 & 54 & 18 & 4.6 & 40.6 & 3.34 \\
 & ZTF & 2018--2026 & 2,134 & 20 & 2.4 & 34.4 & 3.14 \\
 & Rubin & 2025--2026 & 5 & 4 & 1.6 & 7.6 & 3.48 \\
\addlinespace[1.5pt]
\oF & PS1 & 2010--2015 & 52 & 16 & 47.3 & 32.8 & 4.71 \\
 & ZTF & 2018--2026 & 646 & 18 & 35.8 & 29.5 & 5.03 \\
 & DECam & 2019--2022 & 16 & 5 & 5.5 & 5.4 & 3.04 \\
 & Rubin & 2025--2026 & 6 & 4 & 12.0 & 4.3 & 4.04 \\
\addlinespace[1.5pt]
\oG & PS1 & 2011--2013 & 51 & 14 & 8.7 & 17.1 & 4.93 \\
 & VPHAS+ & 2012 & 10 & 4 & 3.6 & 1.4 & 5.08 \\
 & DECam & 2017--2024 & 21 & 6 & 2.3 & 7.0 & 4.95 \\
 & ZTF & 2018--2026 & 1,727 & 15 & 11.6 & 15.0 & 4.65 \\
 & Rubin & 2025--2026 & 4 & 2 & 1.3 & 1.2 & 4.07 \\
\addlinespace[1.5pt]
\oH & SDSS & 2003 & 5 & 5 & 4.9 & 4.6 & 4.18 \\
 & PS1 & 2010--2014 & 62 & 18 & 5.9 & 31.6 & 3.91 \\
 & ZTF & 2018--2026 & 3,324 & 24 & 2.0 & 52.3 & 2.83 \\
\addlinespace[1.5pt]
\oI & PS1 & 2010--2013 & 61 & 18 & 13.9 & 24.5 & 10.52 \\
 & DECam & 2015--2025 & 18 & 7 & 3.9 & 12.8 & 9.60 \\
 & ZTF & 2018--2026 & 1,539 & 20 & 10.8 & 43.6 & 11.10 \\
\addlinespace[1.5pt]
\oJ & SDSS & 2009 & 4 & 4 & 4.8 & 3.1 & 6.36 \\
 & PS1 & 2010--2013 & 71 & 18 & 4.7 & 52.9 & 7.26 \\
 & ZTF & 2018--2026 & 370 & 19 & 5.3 & 35.6 & 6.28 \\
 & DECam & 2024--2025 & 2 & 2 & 5.0 & 0.9 & 6.39 \\
\addlinespace[1.5pt]
\oK & SDSS & 2003--2004 & 10 & 10 & 7.1 & 9.8 & 7.39 \\
 & PS1 & 2010--2014 & 84 & 17 & 4.4 & 36.5 & 6.62 \\
 & ZTF & 2018--2026 & 174 & 16 & 7.1 & 23.7 & 6.63 \\
\addlinespace[1.5pt]
\oL & PS1 & 2009--2014 & 58 & 19 & 5.9 & 27.3 & 6.25 \\
 & ZTF & 2018--2026 & 1,793 & 20 & 5.0 & 22.8 & 6.64 \\
\bottomrule
\end{tabular}
\end{table*}

\subsection{Constraints with and without archival astrometry}
\label{app:withwithout}

\begin{figure*}[!t]
\centering
\includegraphics[width=\textwidth]{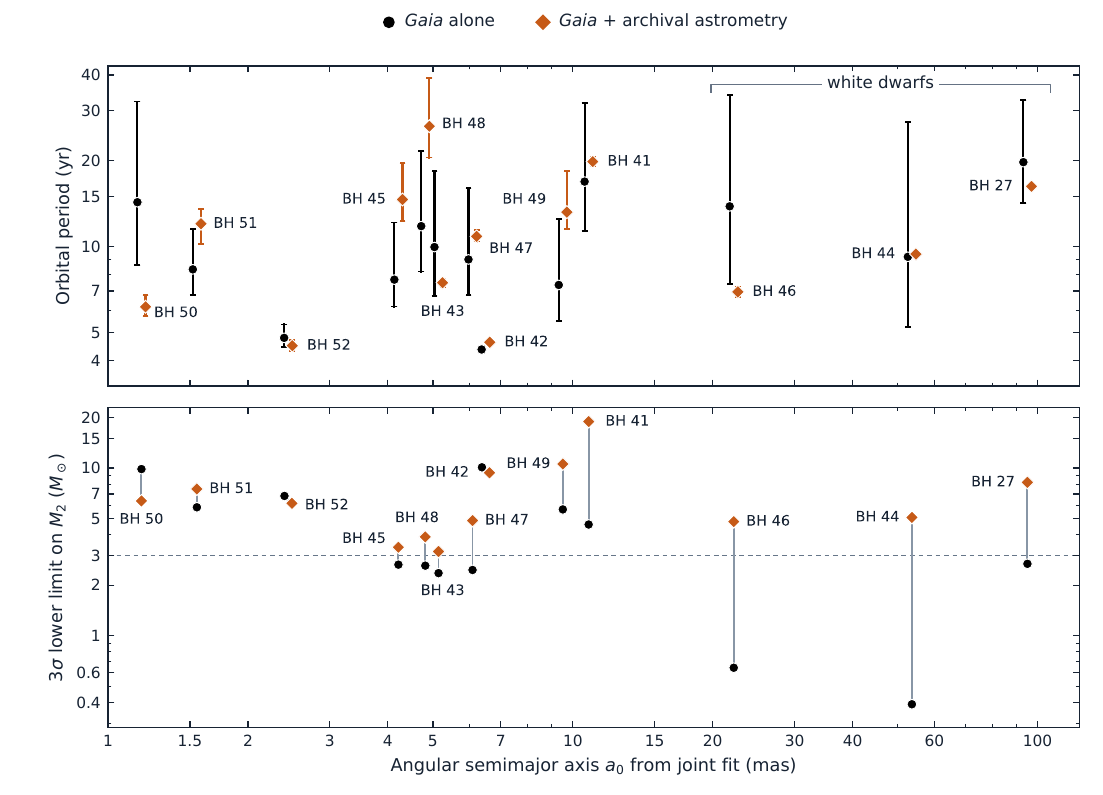}
\caption{Orbital periods (top, medians and central 68\% intervals) and $3\sigma$ lower limits on companion masses (bottom) with and without archival astrometry. The dashed line marks $3\msun$. For clarity, we offset the symbols horizontally from the joint median $a_0$. Both fits for \oI--\oL\ include the photometric distance priors (Section~\ref{sec:photdist}). }
\label{fig:archival}
\end{figure*}

Figure~\ref{fig:archival} shows how the archival astrometry contributes to our constraints on the orbital periods and companion masses. It is most important for the two WDs, which have the largest angular orbits in our sample. For these systems, it shrinks the period uncertainties by a factor of $\approx45$ and raises the $3\sigma$ lower limits on $M_2$ from below $1\msun$ to 5.1 and $4.8\msun$. For the weak-parallax sample, the {\it Gaia} data and distance priors already require massive companions, and the archival data mainly refine the orbital periods.

\section{Astrometry of \oB}
\label{app:4782}

\begin{figure*}
\centering
\includegraphics[width=\textwidth]{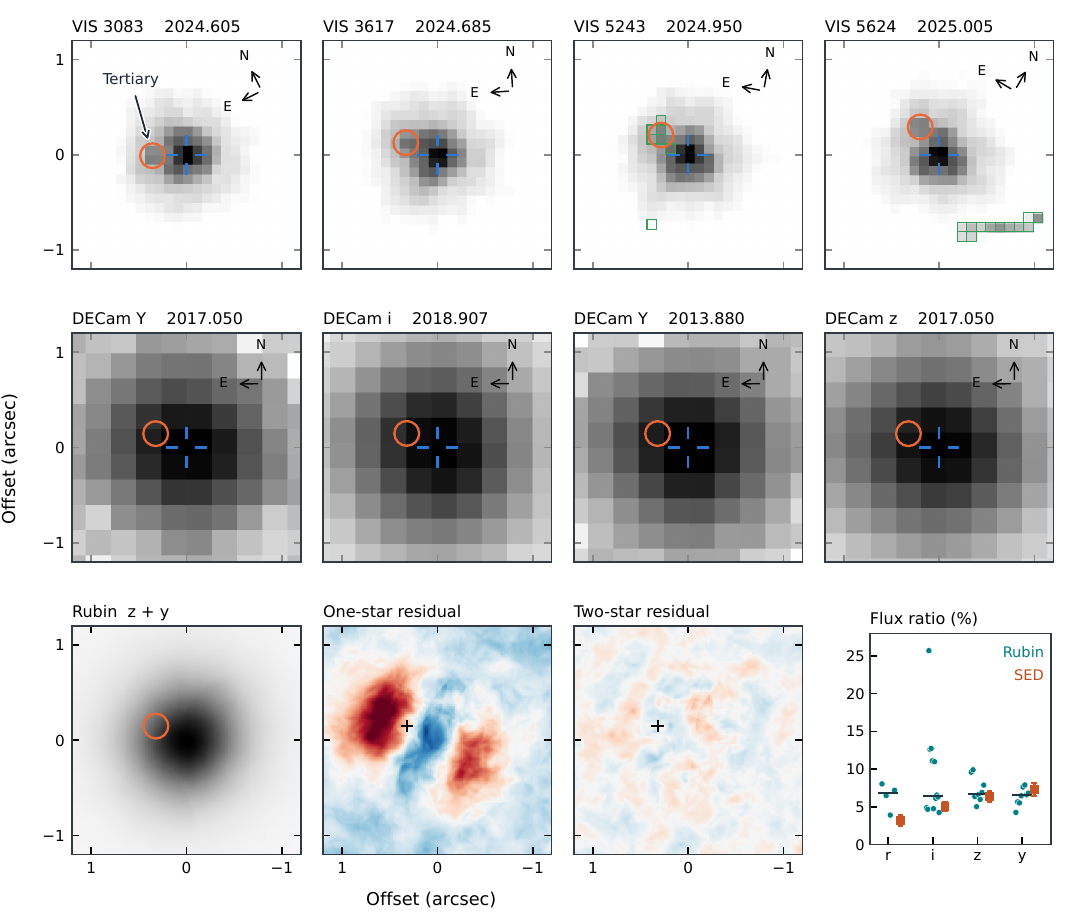}
\caption{Images of \oB\ and its likely tertiary. The top two rows show native pixels in four 89.5\,s {\it Euclid} VIS exposures, which resolve the pair, and in the four DECam images with the best seeing, which do not. Blue crosshairs mark the target, orange circles and black crosses mark the neighbor, and green squares mark pixels flagged as cosmic rays. The bottom row shows the median registered image of 14 Rubin $z$ and $y$ visits and the residuals after fitting one and two stars to each visit. The residuals span $-1.2\%$ to $+1.6\%$ of the peak for one star and $\pm0.5\%$ for two; both panels use the same color scale, from $-1.35\%$ (blue) to $+1.35\%$ (red). The right panel compares the individual Rubin flux ratios (points) and their medians (bars) to the SED predictions (squares).}
\label{fig:stamps4782}
\end{figure*}

\oB\ is blended with a source $0\farcs35$ away in all our data except {\it Euclid} VIS (Figure~\ref{fig:stamps4782}).

\subsection{The 0.35\arcsec\ neighbor and the {\it Gaia} epoch astrometry}
\label{app:4782_neighbor}

The only DR4 source within 5\arcsec\ of \oB{} is DR4 4782697464239167104. It is located at $\boldsymbol{\rho}=(\Delta\alpha^{*},\Delta\delta)=(+320.9,+149.1)$\,mas, i.e., 353.8\,mas away at position angle (PA) $65\fdg1$. It has $G=20.69$, corresponding to a flux ratio of $f_G=0.035$, and no BP/RP photometry. Its DR4 proper motion is within 2\,mas\,yr$^{-1}$ of that of \oB{}. The neighbor is resolved in {\it Euclid} images (Figure~\ref{fig:stamps4782}), and two-source fits yield flux ratios of $0.072\pm0.012$ in VIS and 0.080--0.092 in the NISP bands. Fitting the resolved ratios with BT-Settl models \citep{Allard2012}, we find $T_{\rm eff}=3{,}760\pm200$\,K for the neighbor. With $M_G\approx10.5$, the neighbor is likely an early M dwarf, with a projected separation from \oB\ of $\approx380$\,au.

The DR4 epoch astrometry includes 89 transits. Of these, 48 are flagged as \texttt{blended} (31) or \texttt{multipeak} (17), and these are exactly the transits in which the neighbor received its own window. Our filtering removes them, along with 4 transits that have too few usable CCDs. In the remaining 37 epochs, the neighbor was not detected, but it is located $s=353.8\cos(\psi-65\fdg1)=74$--354\,mas from the target along scan. Any bias it causes will thus depend on the scan angle, $\psi$ \citep[e.g.][]{Shahaf2026}. Although blending does bias the astrometry of the binary, the orbital signal is much stronger. For the 37 epochs, a single-star model has $\chi^2=2{,}537$. Free $3\psi/5\psi$ terms reduce this only to 964, while an orbit reduces it to 41.3.

We predict the centroid shift caused by the neighbor using the detector-dependent line-spread functions of \texttt{gaiamock3plus} (Shariat et al., in prep.), an extension of \texttt{gaiamock} \citep{El-Badry2024}. For each CCD, we project the observed separation onto the scan direction and generate a noiseless image of both stars on the sample grid of the {\it Gaia} \texttt{EPOCH\_IMAGE} window, adopting $f_G=0.035$ and the background measured in that window. We then fit this image with a single star, leaving its flux, centroid, and a constant background free. This yields the predicted bias. We reduce the CCD positions before and after subtracting the bias, applying identical quality cuts. We define the difference between the two transit positions at each epoch as $p_i$, which ranges from $-0.47$ to $+1.75$\,mas. Finally, we fit the astrometric model with an additive term $A p_i$, with one free amplitude $A$ for all 37 transits. If our model of the bias is correct, we expect $A\approx 1$.

Accounting for the neighbor in this way reduces the {\it Gaia}-only $\chi^2$ from 41.3 to 23.7, with 24 remaining degrees of freedom. We find $A=0.99\pm0.21$ from {\it Gaia} alone and $1.24\pm0.13$ in the joint fit. For comparison, free $3\psi$ and $5\psi$ terms reduce the {\it Gaia}-only $\chi^2$ by 18.0, but this requires four parameters. We adopt the CCD model because it predicts the bias from the observed windows with a single free parameter.

\subsection{Archival images}
\label{app:4782_images}

We measure the archival positions of \oB\ largely as described in Appendix~\ref{app:ground}, but we account for the light of both stars in each survey. To do this, we simulate images of the pair, fixing the relative position of the neighbor to the values above and its flux ratio in each band to the prediction of the SED fit, which increases from 0.01 in the bluest bands to 0.07 in the reddest. In the DECam and Rubin images, which do not resolve the pair, the neighbor shifts the measured centroids toward itself by 2--20\,mas, depending on the band. In {\it Euclid} VIS images \citep{Cropper2025}, which do resolve it, the shift is only 1\,mas. We subtract these shifts from the measured positions and include the uncertainties of the flux ratios in the offset priors.

As a check, we also fit two stars to the individual Rubin images with free fluxes (Figure~\ref{fig:stamps4782}). The median flux ratios are 0.068 in $z$ and 0.065 in $y$, similar to the predicted values of 0.064 and 0.073.

\section{Photometry of the white dwarfs}
\label{app:wdphot}

For \oD, the photometric fit (Section~\ref{sec:3018}) includes the VHS $J$ magnitude and yields $\chi^2=6.5$ for nine bands. The extinction is negligible. The estimates of \citet[][hereafter GF21]{GentileFusillo2021}, $T_{\rm eff}=5{,}545$\,K and $M_1=0.63\msun$, are based on a larger parallax and a redder color from EDR3. These two differences have opposite effects on the mass, so our value of $0.66\pm0.07\msun$ is similar. The models of \citet{Bedard2020} yield $0.71\pm0.08$ and $0.61\pm0.08\msun$ for hydrogen and helium atmospheres. These changes in $M_1$ affect the median companion mass by about 1\% or less.

\oF\ is listed as WDJ054112.49$-$103101.97 in GF21, with a probability of $P_{\rm WD}=0.984$ of being a WD. Our mass of $0.50\pm0.07\msun$ is below the GF21 estimate of $0.76\msun$. The orbital parallax is smaller than the single-star parallax, and the PS1 photometry favors a cooler WD. The extinction increases steeply with distance along this sightline, so the photometry allows both a warmer, reddened WD and a cooler one with less reddening.

\section{Photometric distances for the weak-parallax sample}
\label{app:weak}

\begin{figure*}[t]
\centering
\includegraphics[width=\textwidth]{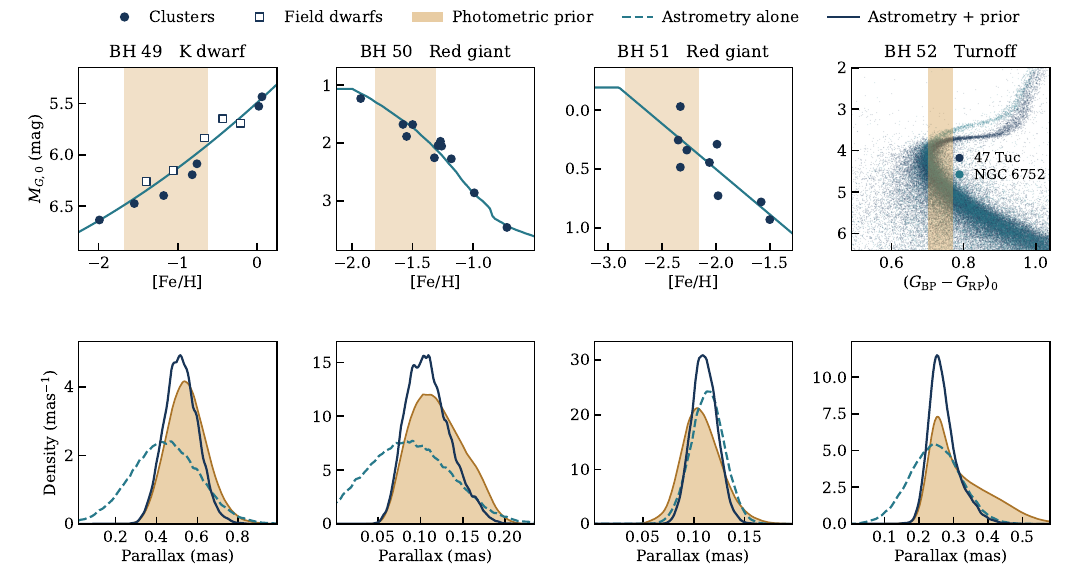}
\caption{Photometric distance priors for the BHs from Search~3. {\it Top:} For \oI--\oK, circles show the absolute magnitude of each cluster sequence at the intrinsic color of the target. Squares show nearby field dwarfs. The shaded bands span the adopted metallicity intervals. Lines show the adopted calibrations. For \oL, the color is consistent with either a main-sequence star or a subgiant, corresponding to different distance ranges. {\it Bottom:} The photometric priors in parallax, compared to the joint astrometric distributions before and after applying them. The photometric priors mainly rule out very small parallaxes.}
\label{fig:distcal}
\end{figure*}

We calibrate absolute magnitudes as a function of metallicity and color using globular clusters of known distance from the sample of \citet{BaumgardtVasiliev2021}. We use the extinction estimates described in Section~\ref{sec:objects} for the targets and calibrators. We summarize constraints for each source  below. The quoted values of $M_{G,0}$ and $d$ are medians and central 68\% intervals before including the astrometric parallax (Table~\ref{tab:distprior}).

\subsection{\oI}
We fit the main sequences of seven clusters and of nearby K dwarfs with DR4 spectroscopic metallicities \citep[GSP-Spec;][]{Palicio2026}. At $(G_{\rm BP}-G_{\rm RP})_0=0.995$, $M_G$ increases from 5.49 at solar metallicity to 6.64 at $\mathrm{[Fe/H]}=-2$. We allow 0.12\,mag of scatter about the relation and adopt $E(B-V)=0.446\pm0.047$ from the map of \citet{Green2019}. At this magnitude, the GSP-Phot metallicities of cluster K dwarfs depend only weakly on the true metallicity. We therefore use the metallicity distribution of DR4 stars on retrograde orbits, like \oI, weighted by the GSP-Phot likelihood calibrated on the clusters. This yields $\mathrm{[Fe/H]}=-1.2^{+0.6}_{-0.5}$, $M_{G,0}=6.3^{+0.4}_{-0.5}$, and $d=1.8^{+0.4}_{-0.3}$\,kpc.

\subsection{\oJ\ and \oK}
For \oJ, SDSS $u-g$ at fixed $g-i$ and cluster-calibrated BP/RP metallicities give $\mathrm{[Fe/H]}=-1.56\pm0.25$. We use 11 clusters to correct the MIST giant-branch color as a function of absolute magnitude and metallicity. We weight the corrected sequence by the 12\,Gyr luminosity function, allowing 0.0175\,mag of color scatter and $E(B-V)=0.113\pm0.016$. We infer $M_{G,0}=2.1\pm0.6$ and $d=8.5^{+2.8}_{-2.0}$\,kpc.

For \oK, the BP/RP estimates of \citet{Andrae2023} and GSP-Phot are $-2.84$ and $-2.15$, respectively. We adopt $\mathrm{[Fe/H]}=-2.50\pm0.34$ and $E(B-V)=0.045\pm0.012$. At the intrinsic color of \oK, nine metal-poor clusters yield $M_G=0.27+0.77(\mathrm{[Fe/H]}+2.3)$, with 0.16\,mag scatter. We hold the relation fixed below $\mathrm{[Fe/H]}=-2.9$ and include a 5.4\% contribution from asymptotic giant branch stars 0.85\,mag brighter, as predicted by MIST. We infer $M_{G,0}=0.2\pm0.4$ and $d=9.4^{+1.9}_{-1.5}$\,kpc.

\subsection{\oL}
We use the observed sequences of 47 Tuc and NGC~6752, shifting their colors to match the turnoff at $\mathrm{[Fe/H]}=-1.10\pm0.25$ inferred from SkyMapper $v-g$ \citep{Onken2024} and the BP/RP spectrum. We allow 15\% uncertainty in the distance-dependent reddening. We weight each possible distance by the volume per unit distance modulus, stellar density, and likelihood of the fitted barycentric proper motion. We adopt relative weights of 0.10, 0.35, and 0.55 for the thick disk, metal-weak thick disk, and halo, respectively, after normalizing their mean densities over 2--5\,kpc. We infer $M_{G,0}=4.1^{+0.8}_{-0.4}$ and $d=3.4^{+0.8}_{-1.0}$\,kpc.

\section{{\it Gaia}-only constraints for the clean candidates from Search 1}
\label{app:clean30}

Table~\ref{tab:clean30} lists {\it Gaia}-only constraints for the 75 clean candidates from Search~1 (Section~\ref{sec:dr4search}). We recomputed the posteriors of all 75 sources using the method described in Section~\ref{sec:sampling}, with a prior that is flat in $1/\Porb$ between 100 and 30,000\,d, conditional draws of the linear parameters, and corrections for the parallax zeropoint with its uncertainty. The resulting $3\sigma$ lower limits on $f_m$ can differ somewhat from those found in our initial search, which used a profile likelihood without the parallax uncertainty and a prior starting near the best-fit period.

For dwarfs ($M_G>3$), we report $M_2$ for an $M_1$ estimated from $M_G$, assuming a main-sequence star and without correcting for extinction (which is uncertain for many of the distant sources). For giants, we report only $f_m$.

\subsection{Main-sequence stars that are not strong candidates}
\label{app:notstrong}
Of the 12 main-sequence stars in Table~\ref{tab:clean30} that passed our inspection of the epoch-level data, six are discussed in Section~\ref{sec:objects}. We summarize our analysis of the other six below.
\begin{enumerate}
\item {\it DR4 4661891269871443328:} DECam astrometry shows motion consistent with membership in the Large Magellanic Cloud and no evidence for the proposed orbit.
\item {\it DR4 4544223936318264448:} the archival data modestly favor the orbit ($\Delta\chi^2=14$), but the inferred companion mass is only $2.3\msun$, with a $3\sigma$ lower limit of $1.1\msun$.
\item {\it DR4 4714336458356510336:} the archival data detect the predicted motion ($\Delta\chi^2=59$), but they imply $M_2=2.1^{+1.0}_{-0.6}\msun$, with a $3\sigma$ lower limit of $0.9\msun$.
\item {\it DR4 4254665109603310848:} the archival positions rule out the long periods allowed by {\it Gaia} alone. The joint fit yields $\Porb=5.0\pm0.1$\,yr and $M_2=2.4^{+0.9}_{-0.6}\msun$.
\item {\it DR4 1289291943235160448:} the {\it Gaia} data imply $M_2=3.1^{+1.5}_{-0.8}\msun$, with a $3\sigma$ lower limit of $1.4\msun$, but the allowed orbits predict archival positions that are too similar to be distinguished with existing data.
\item {\it DR4 525651323558136576:} DR4 contains an orbital solution with the same period. A neighbor $0\farcs66$ away, with 3\% of the primary's flux, falls inside the {\it Gaia} window in 29 of the 99 transits. When we model its pull on the measured positions, the $\chi^2$ of the best-fit orbit falls from 159 to 100, and the companion mass falls from $4.2^{+1.2}_{-0.8}$ to $1.3^{+0.4}_{-0.3}\msun$, with a $3\sigma$ lower limit of $0.7\msun$.
\end{enumerate}
The last five orbits are likely real, but the data do not require the companions to be BHs.

\begin{table*}
\centering
\caption{{\it Gaia}-only constraints for the 75 clean candidates from Search~1, sorted by the $3\sigma$ lower limit on $f_m$. $\Porb$ is the median with 16th and 84th percentiles; $e$ and $f_m$ are medians. The search column lists the $3\sigma$ lower limit on $f_m$ from the search. $M_2$ (median and $3\sigma$ lower limit) assumes a main-sequence $M_1$ and is listed only for dwarfs. $^a$The posterior moves to the half-year alias of the scanning law when we allow periods down to 100\,d.}
\label{tab:clean30}
\footnotesize
\setlength\tabcolsep{0.06cm}
\begin{tabular}{lccccccccccl}
\toprule
 & & & & & & \multicolumn{2}{c}{$f_m$ $3\sigma$ lower limit ($M_\odot$)} & & & \\
source\_id & $G$ & $M_G$ & $\Porb$ (d) & $e$ & $f_m$ ($M_\odot$) & this work & search & $M_2$ ($M_\odot$) & $M_2$, $3\sigma$ & Notes \\
\midrule
6761039974366658176$^a$ & 20.36 & $-$4.6 & 183.1$^{+0.5}_{-0.5}$ & 0.22 & $>10^3$ & -- & 8.38 & -- & -- & likely spurious \\
4056984124515810560$^a$ & 14.18 & 4.5 & 183.52$^{+0.06}_{-0.06}$ & 0.78 & $>10^3$ & -- & 1.17 & -- & -- & likely spurious (blend) \\
4053663221423902720 & 18.44 & 8.6 & 4,090$^{+2{,}348}_{-1{,}273}$ & 0.98 & 958 & 116.58 & 219.78 & 958.8 & 117.6 & likely spurious (blend) \\
5881105319849577472 & 20.76 & 17.0 & 1,518$^{+9}_{-12}$ & 0.63 & 567 & 91.91 & 139.91 & 567.4 & 92.1 & likely spurious \\
4065044124686169984 & 19.23 & 14.3 & 2,477$^{+788}_{-363}$ & 0.94 & 674 & 84.20 & 91.05 & 674.3 & 84.4 & likely spurious \\
5711960127464833536$^a$ & 13.81 & 1.7 & 180$^{+1}_{-1}$ & 0.46 & 221 & 71.81 & 1.67 & -- & -- & likely spurious \\
6071060865638789504 & 17.19 & 5.1 & 1,716$^{+157}_{-80}$ & 0.98 & 476 & 37.43 & 73.88 & 478.0 & 39.2 & likely spurious (blend) \\
420779011145325952 & 17.86 & 6.4 & 1,744$^{+238}_{-97}$ & 0.98 & 598 & 35.32 & 57.94 & 599.8 & 36.8 & likely spurious (blend) \\
238044649670408704 & 17.66 & 7.1 & 2,011$^{+477}_{-226}$ & 0.98 & 533 & 32.46 & 79.52 & 534.5 & 33.7 & likely spurious (blend) \\
4144158418573343744 & 12.87 & 0.7 & 3,614$^{+1{,}355}_{-687}$ & 0.73 & $>10^3$ & 14.92 & 14.44 & -- & -- & giant; BH\,15 \\
4782697464239167232 & 17.06 & 6.9 & 1,475$^{+17}_{-15}$ & 0.78 & 26.6 & 13.18 & 22.79 & 28.0 & 14.4 & \oB\ (\S\ref{sec:4782}) \\
4658195429066251264 & 19.46 & 10.9 & 2,940$^{+2{,}102}_{-876}$ & 0.81 & 46.8 & 9.51 & 26.50 & 47.4 & 10.2 & likely spurious \\
2029532717801739264 & 18.48 & 7.9 & 1,330$^{+132}_{-68}$ & 0.95 & 102 & 7.11 & 13.64 & 103.0 & 8.1 & likely spurious (blend) \\
5209184624353875968 & 16.67 & 3.7 & 1,651$^{+20}_{-20}$ & 0.98 & 112 & 6.41 & 28.27 & 114.5 & 8.3 & likely spurious (blend) \\
5241336646500790400 & 16.51 & 4.1 & 2,115$^{+632}_{-244}$ & 0.81 & 40.1 & 5.92 & 15.69 & 42.2 & 7.7 & likely spurious (blend) \\
2180502325782872960 & 18.39 & 7.8 & 1,681$^{+118}_{-74}$ & 0.94 & 51.4 & 5.33 & 10.70 & 52.6 & 6.4 & likely spurious (blend) \\
2048272416032873344 & 16.87 & 4.2 & 1,311$^{+104}_{-62}$ & 0.92 & 61.5 & 4.95 & 13.59 & 63.6 & 6.6 & likely spurious (blend) \\
2032013246111868544 & 18.45 & 7.8 & 1,229$^{+74}_{-50}$ & 0.96 & 70.2 & 4.95 & 14.62 & 71.4 & 5.9 & likely spurious (blend) \\
2030003068291372416 & 19.91 & 11.4 & 1,211$^{+107}_{-33}$ & 0.95 & 71 & 4.66 & 8.73 & 71.6 & 5.1 & likely spurious (blend) \\
2011446095119052160 & 14.53 & 1.1 & 2,316$^{+1{,}198}_{-440}$ & 0.97 & 40.3 & 4.57 & 6.34 & -- & -- & likely spurious (variability) \\
2047745853031656064 & 17.67 & 5.9 & 1,146$^{+25}_{-20}$ & 0.95 & 117 & 4.44 & 5.10 & 118.9 & 5.8 & likely spurious (blend) \\
1872494346786207360 & 19.33 & 9.5 & 7,397$^{+4{,}657}_{-2{,}478}$ & 0.99 & 291 & 4.43 & 42.59 & 292.1 & 5.3 & likely spurious (blend) \\
5337339713959704064 & 16.42 & 3.3 & 1,587$^{+76}_{-45}$ & 0.97 & 58.2 & 3.89 & 5.42 & 60.5 & 5.6 & likely spurious \\
4053747020535962624 & 8.87 & $-$3.1 & 3,379$^{+1{,}661}_{-719}$ & 0.21 & 15 & 3.36 & 3.70 & -- & -- & luminous giant \\
5310318008825264384 & 19.43 & 9.4 & 1,541$^{+1{,}802}_{-225}$ & 0.93 & 52.5 & 3.36 & 7.06 & 53.4 & 4.2 & likely spurious (blend) \\
4570685268486095744 & 16.14 & 4.5 & 6,066$^{+5{,}632}_{-2{,}002}$ & 0.16 & 41.7 & 3.28 & 3.58 & 43.7 & 4.8 & \oA\ (\S\ref{sec:4570}) \\
5297631641799261440 & 17.26 & 6.3 & 10,001$^{+6{,}126}_{-3{,}172}$ & 0.99 & 10.3 & 3.26 & 6.34 & 11.7 & 4.5 & likely spurious (blend) \\
4661891269871443328 & 21.04 & 14.2 & 2,866$^{+1{,}691}_{-699}$ & 0.61 & 17.5 & 3.26 & 6.97 & 17.7 & 3.5 & spurious (DECam) \\
5853116770338187392 & 14.28 & 2.8 & 1,994$^{+29}_{-27}$ & 0.95 & 5.66 & 3.17 & 3.76 & -- & -- & giant; BH\,40 \\
4069903454848609024 & 11.19 & $-$1.5 & 1,227$^{+55}_{-40}$ & 0.34 & 9.14 & 3.08 & 8.08 & -- & -- & likely spurious \\
5766681442483347072 & 18.62 & 8.6 & 2,754$^{+1{,}500}_{-627}$ & 0.96 & 33 & 2.61 & 3.43 & 34.1 & 3.5 & likely spurious (early visits) \\
2032037847662375296 & 18.06 & 7.0 & 1,258$^{+168}_{-57}$ & 0.91 & 22.6 & 2.23 & 5.95 & 23.9 & 3.3 & likely spurious (blend) \\
5869345321391933824 & 17.45 & 5.9 & 1,207$^{+23}_{-17}$ & 0.85 & 14.1 & 2.05 & 3.17 & 15.5 & 3.2 & likely spurious (blend) \\
2032516586238111360 & 19.66 & 10.3 & 1,145$^{+27}_{-24}$ & 0.67 & 10.6 & 1.98 & 4.94 & 11.3 & 2.6 & likely spurious (blend) \\
5833332810877875840 & 20.10 & 12.6 & 3,780$^{+3{,}033}_{-1{,}517}$ & 0.87 & 7.26 & 1.92 & 4.14 & 7.6 & 2.2 & likely spurious (blend) \\
5547914985469643904 & 14.57 & 1.5 & 2,752$^{+952}_{-471}$ & 0.92 & 8.09 & 1.87 & 9.03 & -- & -- & giant; RVs vary \\
2013448099637948672 & 8.01 & $-$4.5 & 1,998$^{+156}_{-82}$ & 0.04 & 3.11 & 1.70 & 2.34 & -- & -- & luminous giant \\
4658019988324743424 & 19.33 & 9.4 & 2,314$^{+723}_{-353}$ & 0.96 & 25 & 1.61 & 4.03 & 26.0 & 2.3 & likely spurious (blend) \\
\bottomrule
\end{tabular}
\end{table*}

\begin{table*}
\centering
{\footnotesize T{\scriptsize ABLE}~\ref{tab:clean30} --- \textit{Continued}}\\[4pt]
\footnotesize
\setlength\tabcolsep{0.06cm}
\begin{tabular}{lccccccccccl}
\toprule
 & & & & & & \multicolumn{2}{c}{$f_m$ $3\sigma$ lower limit ($M_\odot$)} & & & \\
source\_id & $G$ & $M_G$ & $\Porb$ (d) & $e$ & $f_m$ ($M_\odot$) & this work & search & $M_2$ ($M_\odot$) & $M_2$, $3\sigma$ & Notes \\
\midrule
1373474607902965248 & 16.61 & 3.6 & 4,461$^{+3{,}467}_{-1{,}558}$ & 0.70 & 15.9 & 1.59 & 3.28 & 17.9 & 3.0 & \oH\ (\S\ref{sec:1373}) \\
2005917956830221952 & 19.19 & 9.1 & 1,625$^{+149}_{-89}$ & 0.93 & 17.7 & 1.55 & 3.75 & 18.7 & 2.3 & likely spurious (blend) \\
5857049207984262528 & 18.69 & 9.2 & 4,161$^{+3{,}239}_{-1{,}339}$ & 0.85 & 21.6 & 1.52 & 2.33 & 22.6 & 2.3 & likely spurious \\
1825519537883374080 & 11.20 & $-$2.0 & 8,250$^{+9{,}757}_{-4{,}073}$ & 0.39 & $>10^3$ & 1.44 & 1.38 & -- & -- & giant; RVs vary \\
5870605945870226048 & 17.27 & 5.2 & 1,727$^{+394}_{-195}$ & 0.98 & 70.4 & 1.42 & 3.13 & 72.3 & 2.5 & likely spurious (blend) \\
5614271989676116352 & 18.24 & 6.9 & 3,418$^{+2{,}401}_{-942}$ & 0.56 & 12.6 & 1.39 & 3.54 & 13.9 & 2.3 & \oG\ (\S\ref{sec:5614}) \\
422047164669845632 & 16.90 & 4.6 & 2,547$^{+1{,}010}_{-480}$ & 0.94 & 12.6 & 1.31 & 3.01 & 14.4 & 2.5 & likely spurious (blend) \\
5717548807626661632 & 16.11 & 4.2 & 2,892$^{+1{,}934}_{-594}$ & 0.23 & 3.82 & 1.31 & 2.05 & 5.4 & 2.6 & \oE\ (\S\ref{sec:5717}) \\
4092744876905097984 & 17.30 & 6.2 & 3,685$^{+2{,}425}_{-1{,}090}$ & 0.84 & 6.93 & 1.29 & 2.65 & 8.3 & 2.3 & likely spurious \\
6707338108488995456 & 16.07 & 4.7 & 1,992$^{+310}_{-160}$ & 0.95 & 21.5 & 1.29 & 1.85 & 23.3 & 2.4 & likely spurious (one transit) \\
2283891946759932032 & 17.94 & 7.3 & 3,625$^{+2{,}962}_{-1{,}150}$ & 0.65 & 15.4 & 1.22 & 1.79 & 16.6 & 2.1 & \oC\ (\S\ref{sec:2283}) \\
6030790049673073920 & 13.70 & $-$0.4 & 4,434$^{+3{,}784}_{-1{,}556}$ & 0.74 & 396 & 1.17 & 5.89 & -- & -- & giant; RVs vary \\
5255045082580350080 & 8.20 & $-$5.3 & 2,293$^{+276}_{-269}$ & 0.09 & 2.55 & 1.12 & 2.01 & -- & -- & luminous giant \\
5258904024778875392 & 12.05 & $-$1.6 & 3,045$^{+903}_{-483}$ & 0.44 & 2.23 & 1.06 & 1.95 & -- & -- & luminous giant \\
5332316762590973184 & 17.94 & 6.7 & 2,557$^{+1{,}874}_{-716}$ & 0.87 & 7.34 & 1.06 & 1.66 & 8.6 & 1.9 & likely spurious (blend) \\
525651323558136576 & 17.15 & 5.9 & 1,704$^{+161}_{-93}$ & 0.68 & 2.64 & 1.06 & 1.52 & 3.9 & 2.0 & real orbit; $M_2\approx1.3$ \\
4323384143990187136 & 10.92 & $-$2.3 & 2,984$^{+1{,}630}_{-666}$ & 0.42 & 2.64 & 1.04 & 2.04 & -- & -- & giant; RVs vary \\
6076587797028042240 & 16.92 & 4.6 & 1,205$^{+30}_{-22}$ & 0.93 & 20.5 & 1.03 & 1.67 & 22.3 & 2.1 & likely spurious \\
5516826805282956544 & 18.27 & 7.0 & 2,987$^{+1{,}840}_{-927}$ & 0.80 & 9.39 & 0.96 & 1.65 & 10.7 & 1.8 & likely spurious \\
4060423843624457728 & 13.31 & 0.3 & 1,462$^{+30}_{-26}$ & 0.10 & 2.07 & 0.93 & 1.72 & -- & -- & luminous giant \\
4254665109603310848 & 16.96 & 5.5 & 5,310$^{+7{,}212}_{-2{,}429}$ & 0.52 & $>10^3$ & 0.89 & 1.34 & -- & 1.8 & real orbit; $M_2\approx2.4$ \\
5853508707503656704 & 17.14 & 4.7 & 3,699$^{+3{,}110}_{-1{,}183}$ & 0.78 & 4.35 & 0.86 & 3.04 & 5.9 & 1.9 & likely spurious \\
5943103516318983040 & 14.14 & 1.4 & 1,873$^{+218}_{-143}$ & 0.93 & 7.26 & 0.81 & 1.05 & -- & -- & giant; uncertain orbit \\
5524867675550497792 & 13.75 & 0.2 & 1,107$^{+9}_{-9}$ & 0.22 & 1.83 & 0.78 & 1.58 & -- & -- & luminous giant \\
5865315748741603712 & 13.29 & $-$0.2 & 3,743$^{+1{,}374}_{-689}$ & 0.45 & 1.96 & 0.78 & 1.24 & -- & -- & luminous giant \\
5327030555499756288 & 14.67 & 2.7 & 1,106$^{+9}_{-9}$ & 0.39 & 1.46 & 0.73 & 1.24 & -- & -- & luminous giant \\
5942958896210420736 & 14.26 & 0.6 & 2,254$^{+867}_{-379}$ & 0.64 & 2.82 & 0.70 & 1.52 & -- & -- & giant; RVs vary \\
4309799883966875776 & 14.16 & 1.0 & 2,411$^{+997}_{-388}$ & 0.63 & 1.93 & 0.69 & 1.34 & -- & -- & luminous giant \\
2020004315682197632 & 14.65 & 0.6 & 2,947$^{+1{,}053}_{-536}$ & 0.57 & 2.25 & 0.64 & 1.79 & -- & -- & luminous giant \\
1289291943235160448 & 17.71 & 5.9 & 3,307$^{+1{,}707}_{-817}$ & 0.78 & 1.95 & 0.61 & 1.58 & 3.1 & 1.4 & real orbit; $M_2\approx3.1$ \\
4043698691147025408 & 17.74 & 7.0 & 1,902$^{+1{,}312}_{-379}$ & 0.09 & 2.95 & 0.58 & 1.19 & 4.1 & 1.3 & likely spurious (blend) \\
5861413994301751424 & 16.06 & 3.1 & 1,308$^{+28}_{-27}$ & 0.27 & 1.84 & 0.57 & 1.32 & 3.4 & 1.7 & likely spurious \\
4062255767357683072 & 16.02 & 3.7 & 3,119$^{+1{,}670}_{-783}$ & 0.88 & 2.12 & 0.48 & 1.62 & 3.6 & 1.5 & likely spurious \\
4714336458356510336 & 19.25 & 9.5 & 2,517$^{+1{,}527}_{-496}$ & 0.23 & 1.73 & 0.48 & 1.14 & 2.5 & 1.0 & orbit confirmed; $M_2\approx2.1$ \\
4544223936318264448 & 17.86 & 6.8 & 2,880$^{+1{,}482}_{-656}$ & 0.62 & 1.52 & 0.43 & 1.17 & 2.5 & 1.1 & orbit supported; $M_2\approx2.3$ \\
5974778419124576384 & 14.96 & 1.7 & 1,415$^{+79}_{-42}$ & 0.35 & 1.23 & 0.39 & 2.32 & -- & -- & giant; RVs vary \\
5868477291329230720 & 15.97 & 2.9 & 1,913$^{+425}_{-190}$ & 0.14 & 0.707 & 0.19 & 1.10 & -- & -- & likely spurious \\
\bottomrule
\end{tabular}
\end{table*}

\section{Archival tests of the nearby candidates}
\label{app:nearbycat}

Here we describe how we used archival astrometry to test the nearby candidates selected in Section~\ref{sec:nearby}. For many of them, {\it Gaia} allows both a short-period orbit with a massive companion and a long-period orbit with a low-mass one. These orbits predict different positions in images taken years before or after the DR4 observing window, so archival positions can often distinguish between them. For the candidates that are not ruled out by DR4 epoch RVs, we first compared the {\it Gaia} orbits to positions from a few large astrometric catalogs. We then individually analyzed the sources for which these tests were inconclusive.

\subsection{Test with catalog positions}
We applied this test to the 684 nearby candidates that either lack sufficient DR4 RVs or for which the RVs still allow a BH (Section~\ref{sec:nearby}). For each source, we used 1,000 posterior draws to predict the offset from the reference point of the epoch astrometry (Equation~\ref{eq:ground_model}), without the offset and chromatic terms, with the parallax corrected for the zeropoint. We took the reference point from the \texttt{all\_source\_astrometry} catalog.

We used astrometry from four catalogs, where it was available for each source: 2MASS point sources (1997--2001), SDSS DR17 detections with one point per imaging run and at most six runs (2000--2008, ${\rm Dec}>-20^\circ$), PS1 DR2 mean positions ($\sim$2012, ${\rm Dec}>-30^\circ$), and SkyMapper DR4 mean positions (2014--2021, ${\rm Dec}<2^\circ$). To calibrate the frame of each catalog, we matched it to DR4 stars with {\tt ruwe} $<1.4$, which we propagated to the epoch of each detection using their own proper motions and parallaxes. We took the offset of the catalog frame for each candidate to be the median offset of the matched stars within 4\,mag of the target. The uncertainty of the frame offset is 1.25 times the scatter divided by the square root of the number of stars. To this we added in quadrature the catalog uncertainty of the target and a floor of 40, 20, 10, and 20\,mas for 2MASS, SDSS, PS1, and SkyMapper, respectively.

We identified the target as the detection closest to the predicted position of any draw, within $1\farcs5$, and used the epoch of that detection. Since neighbors can bias the catalog positions, we discarded the detection if there was another DR4 source within $1\farcs5$, or one within $2\farcs5$ that is less than 3\,mag fainter than the target. We also discarded detections when there was another catalog detection within $1\farcs5$, or one within $4\arcsec$ that is less than 3\,mag fainter in the same band. The latter cut is necessary because neighbors that are not in DR4, such as background galaxies, can bias astrometry. Finally, we reweighted the draws by $\exp(-\chi^2/2)$ over all catalog points. We report $P(f_m>2\msun)$ and the difference in minimum $\chi^2$ between draws with $f_m>2\msun$ and $f_m\leq2\msun$.

This test is relatively coarse: it does not include color terms, uses mean positions for PS1 and SkyMapper, and relies on only 1,000 draws. Nevertheless, it yields sensible results for the sources that we analyze in more detail elsewhere.

\subsection{Analysis of individual sources}
For the 156 nearby sources undecided on the basis of the catalog tests described above, we added positions from UCAC5 \citep{Zacharias2017}, SPM4 \citep{Girard2011}, CMC15 \citep{Muinos2014}, DENIS \citep{Epchtein1994}, the VISTA Hemisphere Survey \citep{McMahon2013}, the UKIRT Infrared Deep Sky Survey \citep{Lawrence2007}, and scans of photographic plates from the Digitized Sky Survey \citep{Lasker1990, McLean2000}. We tied each catalog to DR4 using stars of similar magnitude. On each plate, we fit the target and all its DR4 neighbors simultaneously, with a median uncertainty of 75--130\,mas. For sources that were still undecided, we measured positions from DECam or ZTF images. In total, plates provide positions for 128 of the 156 sources, DECam for 23, and ZTF for 11. For a few sources that these data did not settle, we added epoch positions from the VVV survey \citep{Minniti2010, Smith2025} and measured positions in individual VST ATLAS \citep{Shanks2015}, PS1, ZTF, and Rubin images. In cases where there is a blended neighboring source, we corrected for its pull on the catalog position using an empirical model similar to that described in Appendix~\ref{app:4782_images}.

We classify 26 {\it Gaia} orbits as likely spurious, for the following reasons:
\begin{enumerate}
\item {\it Background sources:} For 13 sources, the {\it Gaia} epochs are better fit by a single star that is displaced by an unresolved background source, either fixed or moving, than by a Keplerian orbit.  We validated this test using simulations with the epochs and uncertainties of 51 of the sources in Table~\ref{tab:clean30}: it misclassified none of 510 orbits and correctly identified 489 of 510 blends.
\item {\it Implausibly large mass functions:} Six more have a median $f_m>100\msun$. Four of these have another DR4 source within $0\farcs9$.
\item {\it Follow-up images:} DECam images show no orbital motion for DR4 4661891269871443328, and they reveal an unresolved second source for DR4 6054311283485999488. For DR4 2032457659267307264, PS1 images from 2012 place the source $0\farcs2$ from its {\it Gaia} track, at a time when the sampled orbits predict an offset of less than 10\,mas. The observed offset is in the direction of the background source that best fits the {\it Gaia} epochs.
\item {\it Image shape:} The {\it Gaia} images of DR4 5252076469878536576 ($G=20.8$) vary strongly with scan direction, with \texttt{ipd\_gof\_harmonic\_amplitude} $=0.63$. Only about 1\% of sources with similar magnitudes in the same field have such large values, which are expected for blended or extended sources but not for a single star with a dark companion. We therefore do not consider its orbit reliable, even though the BIC prefers it over our models with a background source. The amplitude is similarly large for DR4 5922529141182924544 (0.76), but it is below 0.07 for all of the BHs in our sample except \oB, for which DR4 does not provide a value.
\item {\it Other:} The orbit of DR4 6761039974366658176 moves to the half-year alias of the scanning law (Table~\ref{tab:clean30}; see also \citealt{RamirezDelgado2026}), and the {\it Gaia} images of DR4 709706619400897664 are blended with a $G=9.6$ star $2\farcs3$ away.
\end{enumerate}

\section{BH candidates from other recent work}
\label{app:othercands}

Several other groups have recently searched DR4 data for BH companions: in the sample of stars with $G < 16$ \citep{Mouzykantskii2026, Tenachi2026, Li2026gap}; among hot stars \citep{Liu2026, Janssens2026, Janssens2026b, Wen2026}; among stars with archival ground-based spectra \citep{Zhou2026, Shen2026, Xu2026lamost, Zhao2026}; and coincident with X-ray sources \citep{Li2026xrb}. Table~\ref{tab:othercands} lists 83 objects from these papers that were proposed as BH candidates or have reported companion masses above $3\msun$, excluding systems already discussed by \citet{Mazeh2026} or \citet{El-Badry2026catalog}.\footnote{\citet{Shen2026} report twelve companions above $3\msun$ but provide identifiers for only the two most massive.}

We attempt to determine whether the DR4 data require these companions to be BHs. Where epoch RVs are available, we fit them jointly with the epoch astrometry and leave the $G$-band flux ratio as a free parameter. The RVs trace the primary, while the astrometry traces the photocenter, whose orbit is smaller if the companion is luminous. We then test whether a main-sequence star of the required mass, or a close pair of main-sequence stars, would contribute more light than the data allow. We require these stars to be no more massive than the primary, unless the primary shows signs of having been stripped by binary mass transfer. For candidates without usable RVs, we test whether a main-sequence star or close binary can explain the astrometric orbit alone. For OB stars without a published mass, we adopt $M_1=10\msun$ unless the spectral type suggests a different value.

\begin{table*}[!t]
\centering
\caption{BH candidates from other recent work. $\Porb$ and $M_2$ are the values reported there. ``Luminous companion'' signifies that we detect the companion's light with $>3\sigma$ significance by comparing astrometry and RVs, and ``companion light likely'' that the detection is marginal; ``normal star possible'' means that a normal star can explain the orbit; ``close pair possible'' means that a single normal star cannot, but a close binary of two normal stars can (``likely'' if other data favor this explanation); ``orbit not confirmed'' means that the DR4 data do not support the reported orbit, and ``spurious orbit'' that it is an artifact of the scanning law. The text describes the remaining cases.}
\label{tab:othercands}
\footnotesize
\setlength\tabcolsep{0.15cm}
\begin{tabular}{llrrll}
\toprule
{\it Gaia} DR4 source\_id & Name & $\Porb$ (d) & $M_2$ ($M_\odot$) & Assessment & Ref. \\
\midrule
4072369144058313216 & -- & 3.96 & 11.4 & Convincing BH & 1 \\
4513533478750877184 & -- & 60.3 & 8.8 & Normal star possible; stripped primary & 1 \\
4117171940872075520 & -- & 1,300 & 4.4 & Close pair likely & 1 \\
5598971971826695296 & -- & 13.29 & 23.3 & Likely eclipsing binary (2.05\,d) & 2 \\
4258157472064445568 & -- & 251.9 & 15.5 & Normal star possible & 2 \\
3331965877969012736 & -- & 55.8 & 13.5 & Luminous companion$^a$ & 2 \\
2068142755799441536 & -- & 27.84 & 11.5 & Normal star possible & 2 \\
4266094571682171136 & -- & 82.8 & 10.7 & Unclear; primary likely stripped & 2 \\
2061342138964571136 & -- & 117.0 & 8.9 & Luminous companion & 2 \\
2027710788371686272 & -- & 101.8 & 8.6 & Luminous companion$^a$ & 2 \\
5352078461198163712 & -- & 1.69 & 8.4 & Eclipsing binary & 2 \\
511413129008132096 & -- & 1,015 & 8.4 & Normal star possible & 2 \\
2031742530066752256 & -- & 9.28 & 7.8 & Orbit not confirmed & 2 \\
3033552722779458304 & -- & 1,118 & 7.5 & Luminous companion$^a$ & 2 \\
5864072888331044608 & -- & 17.25 & 7.3 & Orbit not confirmed & 2 \\
5541251257807418368 & -- & 195.5 & 7.1 & Close pair possible; Type~II Cepheid primary & 2 \\
5338119263407643392 & -- & 11.37 & 6.9 & Orbit not confirmed & 2 \\
464432307125045888 & -- & 790.7 & 6.8 & Close pair possible & 2 \\
4044209105142912000 & -- & 320.0 & 6.4 & Close pair possible & 2 \\
2067978546312956288 & -- & 10.50 & 6.3 & Normal star possible & 2 \\
2019921371271341824 & -- & 107.0 & 6.1 & Normal star possible & 2 \\
3113993440139145216 & -- & 772.6 & 6.1 & Normal star possible & 2 \\
5864832479081358592 & HD 116420 & 1,526 & 6.0 & Normal star possible & 2, 3 \\
5547622412293786880 & -- & 446.4 & 5.9 & Normal star possible; Cepheid primary & 2 \\
5541329082619822592 & -- & 68.2 & 5.8 & Normal star possible  & 2 \\
3113203642894208128 & -- & 81.7 & 5.7 & Luminous companion; eclipsing Type~II Cepheid$^a$ & 2 \\
1825588115591405312 & -- & 455.4 & 5.6 & Normal star possible & 2 \\
526430915958431616 & -- & 513.3 & 5.5 & Luminous companion$^a$ & 2 \\
446552289550329984 & -- & 319.1 & 5.2 & Luminous companion$^a$ & 2 \\
4262515764417066496 & -- & 216.9 & 5.2 & Close pair possible & 2 \\
2017649123104170496 & -- & 106.7 & 4.8 & Normal star possible & 2 \\
442258696644633856 & -- & 1,593 & 4.6 & Normal star possible & 2 \\
5329552452925617920 & -- & 18.61 & 4.4 & Eclipsing binary & 2 \\
4104189869561306752 & -- & 74.6 & 4.1 & Normal star possible & 2 \\
5868319648857734144 & -- & 1,603 & 3.8 & Normal star possible & 2 \\
5964912260720942976 & -- & 367.7 & 3.7 & Close pair possible & 2 \\
\bottomrule
\end{tabular}
\end{table*}

\begin{table*}[!t]
\centering
{\footnotesize T{\scriptsize ABLE}~\ref{tab:othercands} --- \textit{Continued}}\\[4pt]
\footnotesize
\setlength\tabcolsep{0.15cm}
\begin{tabular}{llrrll}
\toprule
{\it Gaia} DR4 source\_id & Name & $\Porb$ (d) & $M_2$ ($M_\odot$) & Assessment & Ref. \\
\midrule
2173203359593086080 & -- & 118.2 & 3.6 & Normal star possible & 2 \\
531656619844910720 & -- & 1,313 & 3.6 & Luminous companion (1.06\,d eclipsing binary) & 2 \\
4152320338211583872 & -- & 133.1 & 3.6 & Normal star possible & 2 \\
2012872741514234240 & -- & 34.83 & 3.4 & Luminous companion & 2 \\
5350803852343094016 & -- & 1,472 & 3.1 & Normal star possible & 2 \\
3327648546781005696 & -- & 986.6 & 3.0 & Normal star possible & 2 \\
3343885344226980352 & -- & 471.4 & 3.0 & Close pair possible & 2 \\
3044544918478333824 & BD$-$13 1825 & 1,233 & 27.2 & Normal star possible & 3, 4 \\
4054551729917591680 & TYC 7380-1046-1 & 212.5 & 13.6 & Normal star possible; only 8 RVs & 3, 4 \\
5540702292262107776 & CD$-$38 4168 & 1,639 & 13.3 & Close pair possible & 3, 4 \\
5596083868330026624 & CD$-$31 5365 & 57.9 & 11.3 & Companion light likely & 3, 4 \\
6055508685966304896 & HD 110639 & 313.2 & 11.3 & Companion light likely & 3, 4 \\
5351744480217772160 & HD 90615 & 142.0 & 11.1 & Normal star possible & 3, 4 \\
5862079439334962432 & HD 113606 & 209.0 & 10.6 & Normal star possible & 3, 4 \\
5356014609739393280 & HD 300491 & 71.8 & 9.8 & Normal star possible & 3, 4 \\
2059915969321204736 & HD 190467 & 56.8 & 5.0 & Luminous companion; Be + stripped star$^b$ & 3, 4, 5 \\
5522102060223526528 & LS 1121 & 549.0 & -- & Normal star possible & 3 \\
3430880353484849152 & BD+27 930 & 579.5 & -- & Close pair possible & 3 \\
2030519941852433664 & LS II +30 9 & 315.3 & -- & Normal star possible & 3 \\
5337737286200698496 & SS 223 & 173.4 & -- & Close pair possible & 3 \\
5862687847239217280 & TYC 8996-1016-1 & 147.5 & -- & Close pair possible & 3 \\
5875067798390996224 & CD$-$61 4751 & 145.5 & -- & Normal star possible & 3 \\
5942668762548396672 & HD 328678 & 119.0 & -- & Close pair possible & 3 \\
5328331174685168384 & CD$-$48 4230 & 79.5 & -- & Unclear; Be star & 3 \\
5240104437543186560 & HD 97522 & 66.8 & -- & Normal star possible & 3 \\
5884531947814240128 & WRAY 15-1378 & 59.4 & -- & Close pair possible & 3 \\
2195125078815029632 & -- & 1,431 & 3.6 & Luminous companion & 6 \\
943902218159223296 & -- & 1,464 & 3.6 & Luminous companion & 6 \\
5946946957974864768 & -- & 463.6 & 3.5 & Luminous companion & 6 \\
2003813251046103168 & -- & 1,256 & 3.4 & Luminous companion & 6 \\
4477224649837896320 & -- & 1,215 & 3.3 & Luminous companion & 6 \\
4304248862081046784 & -- & 1,320 & 3.2 & Luminous companion$^b$ & 6 \\
1998956914339387520 & -- & 725.1 & 3.1 & Luminous companion & 6 \\
5423318808838345088 & -- & 3,656 & 3.1 & Close pair possible & 6 \\
1966089556849103104 & -- & 478.7 & 3.1 & Luminous companion & 6 \\
5006952069132684288 & CXO J003738.3$-$334308 & 31.46 & 47.6 & Spurious orbit & 7 \\
5548261400354128768 & V572 Pup & 53.7 & 31.1 & Known pulsar; orbit not confirmed & 7 \\
2083644392294059520 & BD+47 3129 & 1,881 & 6.5 & Normal star possible & 7 \\
1089778926942542592 & UCAC4 779-021043 & 31.45 & 5.3 & Spurious orbit & 7 \\
4055453741774416128 & [ZGV2011] 1 & 404.6 & $>3.5$ & Blended source; orbit not confirmed & 7 \\
3051500287294494976 & -- & 162.5 & 6.2 & Luminous companion$^a$ & 8 \\
270595347813634944 & -- & 1,375 & 4.5 & Close pair possible & 8 \\
255290523910817024 & J050636 & 227.3 & 3.6 & Normal star possible & 9 \\
249599279929183744 & J034116 & 486.6 & 3.4 & Luminous companion & 9 \\
2061686870220386816 & AS 386 & 131.3 & 22.2 & Normal star possible; stripped primary & 10 \\
5880159842877908352 & -- & 63.3 & 4.6 & Possible BH; close pair not excluded & 11 \\
4021764258798413056 & -- & 625.8 & 3.0 & $\Porb=565$\,d and $M_2\approx1.5\msun$ & 12 \\
\bottomrule
\end{tabular}
\begin{minipage}{0.95\textwidth}\vspace{4pt}\footnotesize
$^a$ The companion's light is detected with $<3\sigma$ significance if we do not correct the parallax for the zeropoint.
$^b$ The companion's light was detected by \citet{Rivinius2025} for HD 190467 and by \citet{Zhou2026} for DR4 4304248862081046784.
References: (1) \citet{Tenachi2026}, (2) \citet{Liu2026}, (3) \citet{Janssens2026}, (4) \citet{Janssens2026b}, (5) \citet{Rivinius2025}, (6) \citet{Zhou2026}, (7) \citet{Li2026xrb}, (8) \citet{Shen2026}, (9) \citet{Xu2026lamost}, (10) \citet{Wen2026}, (11) \citet{Li2026gap}, (12) \citet{Zhao2026}.
\end{minipage}
\end{table*}

We find evidence of luminous companions in 22 of the 83 candidates. Three systems are eclipsing binaries. For seven, the DR4 data do not support the reported orbit. In 46 cases, a normal star or a close pair of normal stars can explain the data. Most of these have primaries more massive than $4\msun$, next to which a normal companion of several solar masses is difficult to detect. They could in principle still host BHs, but the current data do not require them.

\looseness=-1 Two of these 46 candidates were reported by \citet{Tenachi2026}. We find DR4 4513533478750877184 to be a hot, $\sim 1 \msun$ stripped star (the observed ellipsoidal variations require the primary to have a low mass) reminiscent of LB-1 and HR\,6819 \citep{Shenar2020, Bodensteiner2020, ElBadryQuataert2021}. DR4 4117171940872075520 is a red giant in a 1,290\,d orbit with a companion that is most simply modeled as a close binary of two normal stars in a 1.1\,d orbit.

Five candidates remain. We find DR4 4072369144058313216 \citep{Tenachi2026} to be a convincing BH binary and include it in Figure~\ref{fig:perioddistance}. It is an F star in a 3.96\,d orbit detectable in {\it Gaia} RVs, light curves, and (weakly) astrometry. DR4 5880159842877908352 could host a $4.6\msun$ BH, but the source is a luminous giant with uncertain extinction, so it is difficult to rule out a luminous inner binary. Given that this would be the lowest-mass BH discovered by {\it Gaia}, and no similar-mass BHs have been found as companions to main-sequence stars, where their nature would be unambiguous, we consider it more likely that the companion is luminous.
DR4 4266094571682171136 has a reported companion mass of $10.7\msun$ for an assumed primary mass of $5.8\msun$. However, its ZTF light curve shows ellipsoidal variability with an amplitude of 0.02\,mag, several times larger than expected for such a primary. The primary is thus likely a stripped star of lower mass, which would reduce the companion mass to about $6\msun$. For the Be star CD$-$48~4230, a normal companion cannot explain the orbit if the primary has a mass of $10\msun$, but that mass is uncertain and the RVs are insufficiently precise to constrain the flux ratio. Finally, for DR4 4021764258798413056 we find a period of 565\,d, shorter than the reported 626\,d, which implies a companion mass of only $\approx1.5\msun$.

DR4 data can also test BH candidates that were proposed before DR4 and are not in Table~\ref{tab:othercands}. G3425 ({\it Gaia} DR4 3425577610762832384) is a red giant in an 880\,d orbit that was proposed to host a $3.6\msun$ BH \citep{Wang2024}. Its {\it Gaia} RVs imply that the giant's orbit has a semimajor axis of 1.9\,au, but the photocenter's orbit is smaller by $20\pm2$\%. This rules out a dark companion ($\Delta\chi^2=100$). For the giant mass of $1.7\msun$ that \citet{Wang2024} find at a distance consistent with the DR4 parallax, the companion has a mass of $2.9\msun$ and contributes about 12\% of the $G$-band light. This is too little for a single normal star but consistent with a close binary of two $\approx1.5\msun$ stars. \citet{Wen2026binaries} inferred a companion mass of $3.5\msun$ from the same astrometry, but their modeling assumed that the companion is dark, which is inconsistent with the observed RVs.

\looseness=-1 2MASS J05215658+4359220 ({\it Gaia} DR4 207628584632757632) is a red giant in an 83\,d orbit that was proposed to host a $3.3\msun$ BH \citep{Thompson2019}. \citet{vandenHeuvel2020} suggested that the companion could instead be a close binary of two $0.9\msun$ stars, while \citet{Bianchi2024} detected excess UV flux with {\it HST} and attributed it to a single subgiant of $1.1$--$1.6\msun$. A joint fit of the DR4 epoch data and published RVs implies a companion mass of $1.9\msun$ for a $1\msun$ giant. The astrometry does not distinguish between a dark companion and a close pair of normal stars, which would contribute only $\approx3\%$ of the $G$-band light. However, eight Keck/HIRES spectra obtained between 2020 and 2024 show lines from {\it two} stars with effective temperatures near 6,000\,K, whose mean velocity moves in antiphase with the giant. From the four epochs in which both stars are resolved, we infer a mass of $1.04\pm0.17\msun$ for the giant and $1.94\pm0.15\msun$ for the pair. The companion is thus a close binary of two $\approx1\msun$ stars, which can also explain the UV excess.

LB-1 (DR4 3425096028970503168) was proposed to contain a $\sim70\msun$ BH \citep{Liu2019}, but its spectrum is better explained by a stripped star and a Be star \citep{Shenar2020, ElBadryQuataert2021}. \citet{Wen2026LB1} fit the DR4 astrometry with both dark and luminous companions. Adopting the RV orbit from \citet{Shenar2020}, we find that the photocenter's orbit is smaller than that of the stripped star by $50^{+16}_{-14}$\%. A dark companion is thus disfavored by $\Delta\chi^2=13$, a difference that occurs in only 0.02\% of simulations with a dark companion. The measured value agrees well with the 55\% expected from the mass ratio and flux ratio inferred by \citet{Shenar2020}.

AS 386 is a B[e] star proposed by \citet{Khokhlov2018} to have a BH companion. The system was recently reanalyzed by \citet{Wen2026}, who reported that the orbit implies a $22\,M_\odot$ BH. However, these authors did not correct for the DR4 parallax zeropoint, which matters for this system, and did not allow the flux ratio to vary. We infer a zeropoint-corrected parallax of $0.175\pm0.012$\,mas, which places the system at 5.7\,kpc rather than 8.3\,kpc. This reduces the mass of a dark companion to $13\pm2\msun$ if the mass of the B star is estimated from single-star models, as \citet{Wen2026} did. However, we consider it more likely that the B star is a bloated stripped star of much lower mass, as in LB-1 and HR\,6819. This possibility was also raised by \citet{Miroshnichenko2023}. If the B star has a mass of $2\msun$, a dark companion would have a mass of $6.5\pm0.6\msun$. A normal $7\msun$ main-sequence star fits the DR4 astrometry and the RVs from \citet{Khokhlov2018} equally well. It would contribute only $\approx4\%$ of the $G$-band light and could easily have escaped detection in the spectra. When we leave the companion's light free, the data prefer a luminous companion ($\Delta\chi^2=4$). AS 386 is thus most simply explained as a stripped star with a normal B star companion.

\end{document}